\documentclass[11pt,letterpaper,leqno]{article}
\usepackage[margin=1in]{geometry}

\usepackage{latexsym,amssymb,amsmath,amsbsy,amsopn,amstext,amsthm,bm,amsxtra,color,multicol,calc,ifpdf}
\usepackage{graphicx}
\usepackage{diagbox}  
\usepackage{enumerate}
\usepackage{fancyhdr}
\usepackage{float}
\usepackage{listings}
\usepackage{multirow}
\usepackage{makeidx}
\usepackage{multirow}
\usepackage{booktabs}
\usepackage{ulem}
\usepackage{mathrsfs}
\usepackage[ruled]{algorithm2e}
\usepackage{algpseudocode}
\usepackage{natbib}
\usepackage{url}
\usepackage{enumitem}
\usepackage{hyperref}
\usepackage{tcolorbox}
\tcbuselibrary{skins,breakable}

\usepackage{setspace}
\makeatletter
\newenvironment{frontmatter}{}{\par\medskip}
\newcommand{\runtitle}[1]{\hypersetup{pdftitle={#1}}}
\newenvironment{aug}{%
  \begingroup\centering\setstretch{1}%
  {\LARGE\bfseries\@title\par}\vspace{1.2em}%
}{\par\endgroup\medskip}
\renewcommand{\author}[2][]{#2\textsuperscript{#1}\qquad\ignorespaces}
\newcommand{\fnms}[1]{#1}
\newcommand{\snm}[1]{#1}
\define@key{arxivemail}{label}{\def\arxiv@emaillabel{#1}}
\newcommand{\ead}[2][]{%
  \begingroup\setkeys{arxivemail}{#1}%
  \expandafter\gdef\csname arxiv@email@\arxiv@emaillabel\endcsname{#2}%
  \endgroup}
\newcommand{\address}[2][]{\par\vspace{.55em}{\small\textsuperscript{#1}#2\par}}
\newcommand{\printead}[2][]{,\ \texttt{\csname arxiv@email@#2\endcsname}}
\newif\ifarxiv@firstkeyword
\newif\ifarxiv@firstgroup
\define@key{arxivkeyword}{type}{\def\arxiv@keywordtype{#1}}
\newenvironment{keyword}[1][]{%
  \par\smallskip\noindent\small\arxiv@firstkeywordtrue\arxiv@firstgrouptrue
  \def\arxiv@keywordclass{#1}%
  \ifx\arxiv@keywordclass\@empty\textbf{Keywords: }%
  \else\textbf{MSC 2020 subject classifications: }\fi
}{\par\medskip}
\newcommand{\kwd}[1]{\ifarxiv@firstkeyword\arxiv@firstkeywordfalse\else,\ \fi#1\ignorespaces}
\newcommand{\kwdgroup}[2][]{%
  \ifarxiv@firstgroup\arxiv@firstgroupfalse\else;\ \fi
  \setkeys{arxivkeyword}{#1}%
  \def\arxiv@primary{primary}%
  \ifx\arxiv@keywordtype\arxiv@primary Primary\ \else Secondary\ \fi
  \arxiv@firstkeywordtrue#2}

\makeatother

\DeclareMathOperator*{\argmin}{arg\,min}

\newtheorem{thm}{Theorem}

\newtheorem{prop}{Proposition}
\newtheorem{lemma}{Lemma}
\newtheorem{assump}{Assumption}
\newtheorem{remark}{Remark}

\newenvironment{pf}[1][Proof]{\par\noindent\textit{#1.}\ }{\hfill $\square$\par}

\newenvironment{breakablealgorithm}[1]{%
  \par\refstepcounter{algocf}%
  \begingroup
  \renewcommand{\baselinestretch}{1}\small
  \begin{tcolorbox}[
    enhanced jigsaw,breakable,sharp corners,
    colback=white,colframe=black,colbacktitle=white,coltitle=black,
    leftrule=0pt,rightrule=0pt,toprule=0.6pt,bottomrule=0.6pt,
    titlerule=0.4pt,boxsep=0pt,left=1em,right=0pt,top=4pt,bottom=4pt,
    lefttitle=0pt,righttitle=0pt,toptitle=2pt,bottomtitle=2pt,
    before skip=8pt,after skip=8pt,pad at break=3pt,
    toprule at break=0.6pt,bottomrule at break=0.6pt,
    fonttitle=\normalfont\small,
    title={\textbf{Algorithm~\thealgocf:} #1},
    title after break={\textbf{Algorithm~\thealgocf\ (continued):} #1}]
}{%
  \end{tcolorbox}
  \endgroup
}

\hypersetup{colorlinks=true,citecolor=blue,urlcolor=blue,linkcolor=blue,linktocpage=true}
\begin{document}

\begin{frontmatter}
\title{Scalable Estimation and Inference for Feature-Distributed High-Dimensional Data}
\runtitle{Scalable Estimation and Inference for Feature-Distributed High-Dimensional Data}

\begin{aug}
\author[1]{\fnms{Ziyuan}~\snm{Chen}\ead[label=e1]{chenziyuan@pku.edu.cn}}
\author[2]{\fnms{Wei}~\snm{Zhang}\ead[label=e2]{zhangw\_fd@fudan.edu.cn}}
\address[1]{School of Mathematical Sciences, Peking University\printead[presep={,\ }]{e1}}

\address[2]{School of Management, Department of Statistics and Data Science, Fudan University\printead[presep={,\ }]{e2}}
\end{aug}

\begin{abstract}
Distributed learning is widely used to analyze large-scale data. Most existing methods assume sample-distributed data, where each machine stores a subset of observations with all covariates. In many high-dimensional studies, however, different blocks of features measured on the same $n$ units are collected and stored separately. This feature-distributed setting differs fundamentally from conventional distributed learning because no machine observes a complete covariate vector or has access to the global regression model. We develop a unified framework for estimation and inference in feature-distributed high-dimensional linear regression. The key idea is to shift globally coupled computations from the feature space to the shared sample space. Building on this principle, we construct a distributed lasso algorithm with support restriction and a sample-dimensional debiasing procedure. The proposed methods achieve optimal estimation rates and valid simultaneous testing. Moreover, we establish matching upper and lower bounds on expected total bit communication across $D$ machines, showing that the minimax order is $Dn\log n$ for both estimation and each debiasing score at the required statistical precision. Simulations and a large-scale eQTL analysis illustrate the finite-sample performance and scalability of our framework.
\end{abstract}



\end{frontmatter}

\section{Introduction}
\label{sec:intro}

Large-scale datasets in fields such as biology and finance often cannot be stored or processed on a single machine due to memory limits or distributed data collection. A practical solution is to partition the data across multiple servers. This has motivated an extensive literature on distributed statistical learning, aiming to balance statistical accuracy against communication and memory costs. Distributed methods have been developed for a wide range of problems, including principal component analysis \citep{fan2019distributed}, parametric regression \citep{lee2017communication,dobriban2021distributed} and nonparametric regression \citep{zhu2018distributed}.

Most existing distributed methods assume a sample-distributed architecture, where each machine stores a subset of observations together with all covariates. These methods broadly fall into two classes. The first performs joint estimation through a central server that exchanges iterates, gradients or summary statistics with local machines over multiple rounds \citep{zhou2017convergence,haddadpour2019convergence,jordan2019communication}. The second uses a divide-and-combine strategy, where each machine solves a local subproblem and sends its estimator or statistics to the server for aggregation or refinement \citep{zinkevich2010parallelized,zhang2013communication,zhang2015divide}. For comprehensive reviews, see \cite{peteiro2013survey,verbraeken2020survey} and \cite{zhou2024distributed}. Despite their differences, both classes rely on the same structural property. Every machine observes the complete covariate vector for its local samples, so the global model is preserved on each node.

However, this structural property fails in many high-dimensional applications. When the feature dimension far exceeds the sample size, partitioning by samples does not resolve the memory bottleneck, since a single machine still cannot store or process all features. In practice, feature blocks are also frequently collected and stored on separate servers by design. This arises naturally in multi-omics studies, where distinct feature blocks are measured on the same subjects \citep{worheide2021multi}, and in settings where different data sources hold only subsets of the covariates \citep{her2021automatable}. Feature partitioning also offers extra protection when sensitive attributes cannot be centralized \citep{wan2022sociotechnical}. Although vertically partitioned learning has been studied from applied and privacy perspectives \citep{li2016vertical,khan2025vertical}, the statistical estimation, inference and communication properties of high-dimensional models under feature-distributed storage remain far less understood.

Feature-distributed storage raises a distinct set of challenges. Because no machine observes the full design matrix, none can form the global fitted value, evaluate the complete gradient or fit the full regression model alone. The empirical loss couples all feature blocks, so updating one block changes the residual needed by every other machine. Standard divide-and-combine methods therefore break down, as the global high-dimensional estimator cannot be recovered from independent local fits. Inference is even harder because debiasing usually relies on global feature-dimensional objects. Debiased or desparsified lasso methods remove shrinkage bias using correction directions tied to the precision matrix \citep{zhang2014confidence,javanmard2014confidence,van2014asymptotically}. A popular approach is nodewise lasso, which solves many high-dimensional regressions and typically assumes sparse columns in the precision matrix \citep{meinshausen2006high,van2014asymptotically}. Under feature-distributed storage, such procedures require repeated coordination across machines and may transmit or reconstruct high-dimensional precision vectors or second order matrices. This computational and communication cost grows sharply in simultaneous inference over many coordinates, where both multiple correction directions and the joint distribution of a maximum statistic must be handled \citep{chernozhukov2013gaussian,zhang2017simultaneous}. Because both estimation and inference rely on interactive communication across machines, these challenges also raise the fundamental question of the minimum total bit communication required to attain the desired statistical precision.

In this paper, we study estimation, debiasing and simultaneous inference for high-dimensional linear regression under feature-distributed storage. Our central observation is that feature partitioning splits the covariate coordinates across machines while leaving the sample dimension shared and aligned across all blocks. Globally coupled steps in estimation and inference should therefore be coordinated through sample-dimensional quantities rather than feature-dimensional objects that no single machine observes in full. Guided by this principle, we shift global computation from the feature space to coordination in the sample space. This design fits feature-distributed storage naturally and cuts down both communication and server memory.

Our contributions are threefold. First, we propose a communication efficient distributed lasso algorithm, FDLasso, for feature-distributed high-dimensional data. General distributed and parallel coordinate descent methods \citep{richtarik2014iteration,richtarik2016distributed,richtarik2016parallel} achieve linear convergence only under global strong convexity. We combine parallel coordinate updates with a support size restriction at each iteration. Keeping the entire optimization path sparse allows FDLasso to exploit restricted curvature without global strong convexity. We prove geometric convergence to the global lasso estimator and show that optimal estimation rates are reached within $\mathcal O(\log n)$ communication rounds. Second, we develop a sample-dimensional debiasing and simultaneous testing framework for feature-distributed inference. Penalizing the sum of squared violations of the approximate inverse constraints and solving the exact dual yields sample-dimensional scores without transmitting or assembling feature-dimensional directions at the server. Unlike nodewise lasso, our theory requires neither precision matrix sparsity nor an additional $\ell_1$ norm restriction. Pairing these scores with FDLasso, a residual noise level estimator and a multiplier bootstrap in the sample space provides valid pointwise and simultaneous testing over arbitrary target sets $G$, with guarantees for both size control and power. Targets in $G$ can be processed in parallel or in batches. Under streamed aggregation, each target uses $\mathcal O(n)$ server memory and requires communication independent of $p$ up to logarithmic factors. Third, we establish minimax expected total bit communication bounds for both estimation and debiasing score construction. Finite-bit implementations of FDLasso and the score algorithm attain $\mathcal O(Dn\log n)$ total bit communication using only $\mathcal O(n)$ server working words. These upper bounds hold deterministically on every execution, while matching expected lower bounds hold over the corresponding statistical accuracy classes and machine ranges. The lower bounds allow arbitrary interaction with unrestricted local computation and server memory, while counting both uploads and broadcasts.

The remainder of this paper is organized as follows. Section~\ref{sec:method} introduces the feature-distributed linear model, the FDLasso algorithm, the sample-dimensional debiasing method and the simultaneous testing procedure. Section~\ref{sec:theory} presents our theoretical results, covering algorithmic convergence and estimation rates, pointwise and simultaneous inference guarantees and minimax expected total bit communication bounds. Section~\ref{sec:simulation} reports synthetic and genetic data simulations evaluating statistical accuracy, communication cost and memory usage. Section~\ref{sec:application} applies our procedure to CD4 T-cell eQTL analysis, and Section~\ref{sec:conclusion} concludes. Proofs, additional theoretical details and data processing details are provided in the Supplementary Material.

\section{Methodology}
\label{sec:method}

\subsection{Feature-Distributed Lasso Estimation}
\label{subsec:distributed_lasso}

We consider data $(X,Y)$ under feature-distributed storage across $D$ local machines, where $X\in\mathbb{R}^{n\times p}$ is partitioned by features and the response $Y\in\mathbb{R}^{n}$ is shared. Specifically, the feature index set $\{1,\ldots,p\}$ is partitioned into $D$ disjoint subsets $\mathcal{M}_1,\ldots,\mathcal{M}_D$ with $|\mathcal{M}_d|=p_d$ and $\sum_{d=1}^D p_d=p$. The $d$th machine stores $(X_{\mathcal{M}_d},Y)$, where $X_{\mathcal{M}_d}\in\mathbb{R}^{n\times p_d}$ consists of the columns of $X$ indexed by $\mathcal{M}_d$. We assume the high-dimensional linear model $Y = X\beta^* + \varepsilon$, where $\beta^*\in\mathbb{R}^p$ is the true regression coefficient vector and $\varepsilon\in\mathbb{R}^n$ is a mean-zero noise vector independent of $X$.


Under feature partitioning, the lasso estimator can be written as
\begin{align}
\label{eq:dist_lasso}
\hat{\beta} = (\hat{\beta}_{\mathcal{M}_1}^\top,\ldots,\hat{\beta}_{\mathcal{M}_D}^\top)^\top
=
\underset{\beta_{\mathcal{M}_d}\in\mathbb{R}^{p_d},\,1\le d\le D}{\arg\min}
\left\{
\frac{1}{2n}
\left\|
Y-\sum_{d=1}^D X_{\mathcal{M}_d}\beta_{\mathcal{M}_d}
\right\|_2^2
+
\lambda\sum_{d=1}^D \|\beta_{\mathcal{M}_d}\|_1
\right\},
\end{align}
where $\lambda>0$ is a tuning parameter.
In the standard sample-distributed setting, each machine stores a subset of observations with their complete feature vectors. The empirical loss then decomposes additively across machines for the same global parameter. Local gradients, estimators or summary statistics can be computed separately and aggregated at the central server. This separability fails under feature partitioning. In \eqref{eq:dist_lasso}, no machine can form the fitted value $X\beta=\sum_{d=1}^D X_{\mathcal{M}_d}\beta_{\mathcal{M}_d}$ on its own because it depends on all feature blocks. The gradient for each local block depends on the global residual $Y-X\beta$, so updating one block changes the residual needed by every other machine. Standard divide-and-combine strategies based on local estimation and aggregation therefore do not directly apply.

To handle this coupling, we exploit the shared sample structure across machines. Although the covariates are partitioned, all feature blocks are aligned on the same $n$ observations and share the response vector $Y$. Global coordination can therefore take place in the sample space rather than the feature space. Instead of communicating feature-dimensional objects such as full coefficient vectors or Gram matrices, machines communicate through the sample-dimensional fitted value $X\beta=\sum_{d=1}^D X_{\mathcal M_d}\beta_{\mathcal M_d}$. Given the current residual, each machine computes candidate updates using only its own feature columns and sends a short summary to the server. The server selects a prescribed number of candidates with the largest weighted magnitudes across all machines. Each machine retains its selected coordinates, sets the rest to zero and uploads its updated local fitted contribution $X_{\mathcal M_d}\beta_{\mathcal M_d}$. The server then sums these contributions to form the global fitted value for the next round.

Specifically, let $\hat{\beta}_{\mathcal{M}_d}^{(k)}$ denote the estimator stored on machine $d$ at iteration $k\ge0$, and define the global fitted value
$\hat{Y}^{(k)}=\sum_{d=1}^D X_{\mathcal{M}_d}\hat{\beta}_{\mathcal{M}_d}^{(k)}$.
We initialize $\hat\beta^{(0)}=0$ and $\hat Y^{(0)}=0$, and let $m\in\{1,\ldots,p\}$ be a tuning parameter controlling the support size, typically of order $\min\{p,n/\log p\}$. At iteration $k$, the server broadcasts $\hat Y^{(k)}$ to the local machines. Each machine $d$ computes, for every $j\in\mathcal M_d$,
\begin{align*}
h_j^{(k)}
=
\arg\min_{h\in\mathbb{R}}
\left\{
-\frac{1}{n}X_j^\top\bigl(Y-\hat{Y}^{(k)}\bigr)h
+
\frac{\eta_k \omega_j}{2}h^2
+
\lambda\bigl|\hat{\beta}_j^{(k)}+h\bigr|
\right\},
\end{align*}
where $\omega_j=X_j^\top X_j/n>0$ and $\eta_k>0$ is a stabilizing parameter. The resulting candidate coefficient $b_j^{(k)}=\hat\beta_j^{(k)}+h_j^{(k)}$ takes the soft thresholding form
\begin{align*}
b_j^{(k)}
=\mathcal T\left(
\hat\beta_j^{(k)}+
\frac{X_j^\top(Y-\hat Y^{(k)})}{n\eta_k\omega_j},
\frac{\lambda}{\eta_k\omega_j}
\right),
\qquad
\mathcal T(a,t)=\operatorname{sign}(a)(|a|-t)_+.
\end{align*}
We then apply a global support restriction to these candidates. Let $\hat S_k$ be the set of $m$ coordinates with the largest values of $\sqrt{\omega_j}|b_j^{(k)}|$, breaking ties by the global coordinate index, and set $S_d^{(k)}=\hat S_k\cap\mathcal M_d$. Machine $d$ updates its coefficients by
\begin{align*}
\hat\beta_j^{(k+1)}
=\begin{cases}
b_j^{(k)},&j\in S_d^{(k)},\\
0,&j\in\mathcal M_d\setminus S_d^{(k)}.
\end{cases}
\end{align*}
Thus $\|\hat\beta^{(k+1)}\|_0\le m$. Unlike a fixed screening step, the selected support adapts across iterations. Because candidate updates are recomputed for all $p$ coordinates at every round, previously dropped coordinates can re-enter as the residual evolves. Machine $d$ then sends its updated fitted contribution $\hat Y_d^{(k+1)}=X_{\mathcal M_d}\hat\beta_{\mathcal M_d}^{(k+1)}$ to the server. The server aggregates $\hat Y^{(k+1)}=\sum_{d=1}^D\hat Y_d^{(k+1)}$ and updates the residual for the next iteration. The procedure stops after $K_1$ iterations or, in practice, when the relative change in the coefficients falls below a tolerance $\epsilon$. We denote this procedure by $\mathrm{FDLasso}(\lambda,m,\{\eta_k\}_{k\ge0},\{\omega_j\}_{j=1}^p)$ and its output after $K_1$ iterations by $\hat{\beta}^{(K_1)}$.

We now summarize the communication and memory costs. At iteration $k$, machine $d$ first sends its top $\min(m,p_d)$ weighted candidate magnitudes $\sqrt{\omega_j}|b_j^{(k)}|$ and their indices to the central server. These summaries suffice for global selection because any omitted coordinate already has at least $m$ larger candidates on the same machine. The server merges the summaries and returns the selected indices to each machine. Each machine then uploads its updated fitted contribution $\hat Y_d^{(k+1)}\in\mathbb R^n$, and the server sums them to form and broadcast $\hat Y^{(k+1)}$. Including both uploads and broadcasts, the communication cost per iteration is of order $\mathcal O(Dn+Dm)$, which reduces to $\mathcal O(Dn)$ since $m=\mathcal O(n)$. On the server, storing the current fitted value, the residual and the top $m$ candidates with their indices takes $\mathcal O(Dn)$ memory if all incoming messages are buffered at once. If the server processes and aggregates messages as they arrive, this drops to $\mathcal O(n+m)=\mathcal O(n)$. Meanwhile, the design matrix and coefficient vectors remain distributed across the local machines.

\subsection{Distributed Debiasing for High-Dimensional Inference}
\label{subsec:distributed_debiasing}

Because the $\ell_1$ penalty introduces shrinkage bias, $\hat{\beta}^{(K_1)}$ cannot be used directly for statistical inference and requires debiasing. Classical debiased lasso methods construct $p$-dimensional correction directions, for example via nodewise regression or approximate inverse covariance estimation \citep{javanmard2014confidence,van2014asymptotically}. Under feature-distributed storage, one could implement a distributed nodewise lasso by applying FDLasso to each target covariate $X_j$ regressed on $X_{-j}$. However, this direct extension is costly because each nodewise regression requires coordination across all feature blocks. The cost grows further when many coordinates must be debiased, since each target requires solving a separate coupled high-dimensional regression.

To avoid these repeated feature-dimensional regressions, we reformulate the debiasing step directly for feature-distributed storage. As in FDLasso, coordination is carried out through sample-dimensional quantities shared across machines rather than feature-dimensional objects reconstructed at the server. In FDLasso, those quantities are the fitted value and the residual. For debiasing, the analogous quantity is the fitted score of a correction direction. This motivates a sample-dimensional debiasing procedure.

To make this explicit, consider the usual debiased estimator for coordinate $j$. Given $\hat{\beta}^{(K_1)}$ and a correction direction $m_j\in\mathbb R^p$, the debiased estimator takes the form
\begin{align*}
\hat{\beta}^{d,(K_1)}_{j} = \hat{\beta}^{(K_1)}_{j} + \frac{1}{n}m_j^\top X^\top (Y-X\hat{\beta}^{(K_1)}). 
\end{align*}
A standard way to choose $m_j$ is the approximate inverse approach \citep{javanmard2014confidence}. Writing $\hat\Sigma=X^\top X/n$, this method balances the variance of the correction against its remaining bias via
\begin{align}
\label{eq:approx_inverse_program}
\min_{m_j\in\mathbb R^p}
\quad
m^\top_j \hat\Sigma m_j
\quad
\text{subject to}
\quad
\|\hat\Sigma m_j-e_j\|_\infty
\le \lambda_{\mathrm{deb}},
\end{align}
where $\lambda_{\mathrm{deb}}>0$ is a tolerance level. Under feature-distributed storage, estimating $m_j\in\mathbb R^p$ directly is inconvenient because it requires coordination across feature blocks. Notice, however, that the correction term above depends on $m_j$ only through the fitted score $\theta_j=Xm_j/\sqrt{n}\in\mathbb R^n$ in the sample space. We therefore construct this score directly in the shared sample space, retaining the approximate inverse principle without assembling $m_j$ at the server. Specifically, we apply a quadratic penalty relaxation to the constraint $\|X^\top\theta/\sqrt n-e_j\|_\infty\le\lambda_{\mathrm{deb}}$ and define
\begin{align}
\label{eq:score_objective}
\hat\theta_j
=
\arg\min_{\theta\in\mathbb R^n}
\left\{
\frac{1}{2}\|\theta\|_2^2
+
\frac{\mu_{\mathrm{deb}}}{2}
\sum_{l=1}^p
\biggl(
\left|
\left(
\frac{1}{\sqrt n}X^\top\theta-e_j
\right)_l
\right|
-\lambda_{\mathrm{deb}}
\biggr)_+^2
\right\},
\end{align}
where $\mu_{\mathrm{deb}}>0$ is a tuning parameter. The quadratic term controls the norm of $\theta$ and thus the variance of the debiasing correction. The penalty term sums the squared violations of the approximate inverse constraints across all coordinates. This penalty vanishes when the constraints hold exactly; for finite $\mu_{\mathrm{deb}}$, it keeps any constraint violations small enough for valid inference. The optimization variable $\theta$ is $n$-dimensional, while the feature dimension enters only through the entries of $X^\top\theta/\sqrt{n}-e_j$. Unlike nodewise lasso, this construction does not require sparse columns in the precision matrix and applies under weaker structural conditions.

We solve \eqref{eq:score_objective} through its exact dual. Writing
$A=X/\sqrt n$ and $\gamma=\mu_{\mathrm{deb}}^{-1}$, an equivalent dual
minimization is
\begin{equation*}
\min_{b\in\mathbb R^p}
\left\{\frac12\|Ab\|_2^2-b_j
+\lambda_{\mathrm{deb}}\|b\|_1+\frac{\gamma}{2}\|b\|_2^2\right\}.
\end{equation*}
If $b_j^\dagger$ is its minimizer, then the minimizer of
\eqref{eq:score_objective} is $\hat\theta_j=Ab_j^\dagger$.
In the dual problem, the $\ell_1$ penalty induces soft thresholding on each local coefficient block. Under the
tuning specified below, this keeps the iterates sparse and permits
geometric convergence under restricted curvature. Each machine retains
its own coefficient block, while the server maintains only the
$n$-dimensional fitted score. Thus the dual can be solved without
forming a global Gram matrix or exchanging coefficient vectors.
Algorithm~\ref{alg:distributed_debias_score} gives the resulting
parallel proximal updates, where $\mathcal T(\cdot,a)$ is applied
coordinatewise to vectors.

\begin{algorithm}
\caption{Distributed Debiasing Score via the Exact Dual}
\label{alg:distributed_debias_score}
\LinesNumbered
\textbf{Input}: Target coordinate $j$; local feature blocks
$X_{\mathcal M_d}$, $d=1,\ldots,D$; parameters
$\mu_{\mathrm{deb}},\lambda_{\mathrm{deb}}>0$; step size $\eta_{\mathrm{deb}}>0$;
number of iterations $K_2$.

Set $\gamma=\mu_{\mathrm{deb}}^{-1}$ and
$A_d=X_{\mathcal M_d}/\sqrt n$. Initialize $\theta^{(0)}=0$
at the server and $b_{\mathcal M_d}^{(0)}=0$ at each machine.

\For{$t=0,\ldots,K_2-1$}{
The central server broadcasts $\theta^{(t)}$ to all local machines.

    \For{Machine $d, d=1,\ldots,D$ \textbf{in parallel}}{
        Computes
        $r_{\mathcal M_d}^{(t)}
        =A_d^\top\theta^{(t)}-(e_j)_{\mathcal M_d}$.

        Updates its local coefficient block:
        \[
        b_{\mathcal M_d}^{(t+1)}
        =\mathcal T
        \left((1-\eta_{\mathrm{deb}}\gamma)b_{\mathcal M_d}^{(t)}
              -\eta_{\mathrm{deb}} r_{\mathcal M_d}^{(t)},\,
              \eta_{\mathrm{deb}}\lambda_{\mathrm{deb}}\right).
        \]
        Forms
        $u_d^{(t+1)}=A_db_{\mathcal M_d}^{(t+1)}\in\mathbb R^n$
        and sends it to the central server.
    }
    The central server aggregates
    $\theta^{(t+1)}=\sum_{d=1}^D u_d^{(t+1)}$.
}
\textbf{Output}: $\hat{\theta}^{(K_2)}_j=\theta^{(K_2)}$.
\end{algorithm}

At each iteration $t$, the server broadcasts $\theta^{(t)}\in\mathbb R^n$ to all local machines, and each machine returns one $n$-dimensional vector $u_d^{(t+1)}$. Counting both uploads and broadcasts, each iteration transmits $2Dn$ scalars, which is of order $\mathcal O(Dn)$. The server stores only the current score vector and aggregates the incoming contributions. This requires $\mathcal O(Dn)$ server memory if all local messages are buffered at once, and $\mathcal O(n)$ if the server aggregates them as they arrive. Both the coefficient blocks and their local deviations stay on the machines, and no global support selection messages are needed.

\begin{remark}
An alternative is to solve the exact dual of the constrained problem in \eqref{eq:approx_inverse_program}. Scaling its objective by $1/2$ yields the equivalent minimization
\begin{align*}
\min_{a\in\mathbb R^p}
\left\{
\frac12 a^\top\hat\Sigma a-a_j
+\lambda_{\mathrm{deb}}\|a\|_1
\right\}.
\end{align*}
This objective can be minimized with the sparse updates of FDLasso. However, that approach requires extra exchanges of candidate scores and indices for global support selection. By contrast, Algorithm~\ref{alg:distributed_debias_score} applies soft thresholding locally and keeps all coefficient blocks on their own machines. Each iteration exchanges only the $n$-dimensional score and local fitted contributions, avoiding support selection overhead while maintaining $\mathcal O(n)$ server memory.
\end{remark}

\subsection{Distributed Simultaneous Testing}
\label{subsec:distributed_testing}

Let $G\subset\{1,\ldots,p\}$ denote a target set of coordinates. We consider testing the hypothesis
\begin{align*}
H_{0,G}:\ \beta_j^*=\tilde\beta_j,\quad j\in G .
\end{align*}
The case $|G|=1$ reduces to testing a single coefficient, whereas larger sets $G$ allow simultaneous testing over multiple coordinates. For each $j\in G$, we apply Algorithm~\ref{alg:distributed_debias_score} to obtain the score estimator $\hat{\theta}_j^{(K_2)}$. Pairing this score with the FDLasso estimator $\hat{\beta}^{(K_1)}$ gives the debiased estimator
\begin{align}
\label{eq:debiased_distributed_estimator}
\hat{\beta}^{d,(K_1,K_2)}_j  = \hat{\beta}_j^{(K_1)} + \frac{1}{\sqrt n} \hat{\theta}_j^{(K_2)\top}\left(Y-X\hat{\beta}^{(K_1)}\right). 
\end{align}
To test $H_{0,G}$ simultaneously across $G$, we form the maximum statistic
\begin{align}
\label{eq:max_stat}
T_G
=
\sup_{j\in G}
\frac{
\sqrt n\,\left|\hat{\beta}^{d,(K_1,K_2)}_j-\tilde\beta_j\right|
}{
\|\hat{\theta}^{(K_2)}_j\|_2
}.
\end{align}

To calibrate the distribution of $T_G$, we use a multiplier bootstrap in the sample space. Let $\kappa\sim N(0,I_n)$ be independent of the data and define
\begin{align}
\label{eq:bootstrap_max_statistic}
Z_G
=
\sup_{j\in G}
\frac{
\left|\hat{\theta}^{(K_2)\top}_j\kappa\right|
}{
\|\hat{\theta}^{(K_2)}_j\|_2
}.
\end{align}
Let $c_G(\alpha)$ denote the conditional $(1-\alpha)$ quantile of $Z_G$ given the data. Given a noise level estimator $\hat\sigma$, the level-$\alpha$ test rejects $H_{0,G}$ whenever $T_G>\hat\sigma c_G(\alpha)$. Because $Z_G$ depends only on $\{\hat{\theta}^{(K_2)}_j:j\in G\}$ and $\kappa$, bootstrap calibration uses only $n$-dimensional inner products and needs no further access to the feature blocks.

When $|G|$ is large, estimating a separate debiasing score for every $j\in G$ can be demanding. Because these score computations separate across $j\in G$, target coordinates can be processed in parallel or in batches. For each coordinate, local machines compute the needed inner products on their own feature blocks, while the server updates and stores only the sample-dimensional score vector. Once the scores are obtained, evaluating both $T_G$ and the bootstrap statistics uses only inner products and norms in the sample space. Storing all score vectors at once takes $\mathcal O(n|G|)$ server memory. Processing target coordinates in batches of size at most $b$ lowers this to $\mathcal O(nb)$, since each batch of scores can be discarded once the running maxima for $T_G$ and the bootstrap draws are updated.

It remains to estimate the noise level $\sigma_\varepsilon$. Because FDLasso already maintains the global fitted value and residual at the server, the residual norm requires no extra feature-dimensional communication. We estimate $\sigma_\varepsilon$ via a scaled lasso outer iteration that updates the noise level and the $\ell_1$ penalty together. Starting from an initial estimate $\hat\sigma^{(0)}$, we set $\lambda^{(r)}=\lambda_0\hat\sigma^{(r)}$ at outer iteration $r$, with $\lambda_0$ fixed across iterations. In theory, we take $\lambda_0=A_0\sqrt{\log p/n}$ for a sufficiently large constant $A_0$; in practice, the constant can be chosen by cross validation. We then run FDLasso with penalty $\lambda^{(r)}$ for $K_1$ iterations to obtain $\hat{\beta}^{(r,K_1)}$ and update
\begin{align*}
\hat\sigma^{(r+1)}
=
\frac{1}{\sqrt n}
\left\|Y-X\hat{\beta}^{(r,K_1)}\right\|_2 .
\end{align*}
A constant number of outer updates suffices to maintain both the estimation rates and inferential validity; see Section~S2 of the Supplementary Material for details. Specifically, this holds whether we initialize from a preliminary FDLasso residual or from a fixed positive constant. The updated estimate satisfies $|\hat\sigma-\sigma_\varepsilon|=O_p(n^{-1/2}+s\log p/n)$, while the coefficients retain the same $\ell_1$ and $\ell_2$ rates. Because each residual norm is already available at the server, this calibration preserves the communication order and memory cost of FDLasso.

\section{Theoretical Results}
\label{sec:theory}
\subsection{Estimation Guarantees for FDLasso}
\label{subsec:theory_estimation}

We first establish algorithmic and estimation error bounds for FDLasso. Recall that $\hat\beta$ denotes the global lasso estimator in \eqref{eq:dist_lasso}, and $\hat{\beta}^{(k)}$ denotes the iterate produced by
$$\mathrm{FDLasso}(\lambda,m,\{\eta_k\}_{k\ge0},\{\omega_j\}_{j=1}^p)$$ 
after $k$ iterations.

\begin{assump}
\label{assum:model assumption}
(Model assumption)

\begin{itemize}
    \item[a.] The dimension $p\ge2$ satisfies $\log p\le n^{1-\delta}$ for some fixed $\delta\in(0,1)$. Let $s = \|\beta^*\|_0$. The true parameter $\beta^*$ satisfies $s=o(n/\log p)$, and $\|\beta^*\|_{\infty}$ is bounded.
    \item[b.] The rows $x_1,\ldots,x_n$ of $X$ are independent mean-zero random vectors with common covariance matrix $\Sigma=\mathbb E(x_i x_i^\top)$. Moreover, the rows $x_i$ are uniformly sub-Gaussian. Specifically, there exists a fixed constant $D_1>0$ such that for every $u\in\mathbb R^p$ with $\|u\|_2=1$ and all $t\ge0$,
    $$\mathbb{P}(|u^\top x_i|\ge t) \le 2\exp(-t^2/D_1^2).$$
    \item[c.] The noise vector $\varepsilon = (\varepsilon_1,\ldots,\varepsilon_n)^\top\in \mathbb{R}^n$ is independent of $X$ and consists of independent mean-zero sub-exponential random variables with common variance $\sigma^2_\varepsilon$ satisfying $0<c_\varepsilon\le\sigma^2_\varepsilon\le C_\varepsilon<\infty$ for fixed constants $c_\varepsilon,C_\varepsilon$. There exists a fixed constant $D_2>0$ such that for all $t\ge0$,
    $$\mathbb{P}(|\varepsilon_i|\ge t)\le 2\exp(-t/D_2).$$
    \item[d.]  The eigenvalues of $\Sigma$ are uniformly bounded away from zero and infinity. That is, there exist constants $0<c_\Sigma<C_\Sigma<\infty$ such that
    $$c_\Sigma
    \le
    \rho_{\min}(\Sigma)
    \le
    \rho_{\max}(\Sigma)
    \le
    C_\Sigma. $$
\end{itemize}
\end{assump}

The conditions in Assumption~\ref{assum:model assumption} are standard for high-dimensional linear models with random design. Restricted eigenvalue conditions are often used to ensure sufficient curvature of the empirical loss. For instance, with $\mathcal I=\operatorname{supp}(\beta^*)$, a standard version over a cone requires
\begin{align*}
\min_{\delta\in\Delta}
\frac{\delta^\top\hat{\Sigma}\delta}{\|\delta\|_2^2}
\ge \mu,
\quad
\Delta
=
\left\{
\delta:\ 
3\|\delta_{\mathcal I}\|_1
\ge
\|\delta_{\mathcal I^c}\|_1
\right\},
\end{align*}
for some constant $\mu>0$. Under random design, we do not need to impose such a condition separately. Instead, Assumptions~\ref{assum:model assumption}.b and \ref{assum:model assumption}.d imply that, with high probability, $\hat{\Sigma}$ satisfies the tolerance form of the restricted eigenvalue condition, with fixed constants $\mu,c_1>0$,
\begin{align*}
    \alpha^\top\hat{\Sigma}\alpha
    \ge
    \mu\|\alpha\|_2^2
    -
    c_1\|\alpha\|_1^2\frac{\log p}{n},
    \quad
    \alpha\in\mathbb R^p .
\end{align*}
This bound follows from standard restricted strong convexity arguments for sub-Gaussian designs \citep{raskutti2011minimax,loh2015regularized}. We rely on this high probability event throughout our estimation analysis.

\begin{assump}
\label{assum:algorithm assumption}
(Algorithmic setup)

\begin{itemize}
    \item[a.] The initial value is $\hat\beta^{(0)}=0$, and the tuning parameter satisfies $\lambda = A\sqrt{\log p/n}$ for a sufficiently large fixed constant $A > 0$.
    \item[b.] The support budget is $m = \min\left\{p,\left\lfloor c_mn/\log p \right\rfloor\right\}$ for a sufficiently small fixed constant $c_m > 0$.
\end{itemize}
\end{assump}

Assumption~\ref{assum:algorithm assumption}.a sets the lasso penalty at its standard order. In particular, for standardized covariates with $\Sigma_{jj}=1$, any fixed $A>2\sqrt2\sigma_{\varepsilon}$ suffices for our convergence analysis. Starting from zero gives a sparse initial point without needing a preliminary estimator. However, zero initialization is not essential. The same argument applies to any initial value with at most $m$ nonzero entries that satisfies the same initial error bound. Starting closer to the global lasso solution can further reduce the number of iterations needed for statistical accuracy.

The choice of $m$ in Assumption~\ref{assum:algorithm assumption}.b keeps the FDLasso updates in a regime where the empirical loss has uniformly controlled curvature. Under Assumptions~\ref{assum:model assumption}.b and \ref{assum:model assumption}.d, all principal submatrices of $\hat\Sigma$ of size at most a small constant multiple of $n/\log p$ have eigenvalues uniformly bounded away from zero and infinity with high probability. Because each iterate has at most $m$ nonzero entries, any two successive iterates together involve at most $2m$ coordinates. Choosing $c_m$ sufficiently small therefore brings these sparse updates under the same eigenvalue bounds. The lower bound provides the curvature needed for geometric contraction, while the upper bound ensures that parallel updates remain stable under a suitable stabilizing parameter. Thus the support restriction yields convergence guarantees even when the full empirical loss is not strongly convex. Writing $W=\operatorname{diag}(\omega_1,\ldots,\omega_p)$ and $\|v\|_W=(v^\top Wv)^{1/2}$, we obtain the following theorem for FDLasso.

\begin{thm}
\label{thm:fdlasso_rate}
Suppose Assumptions~\ref{assum:model assumption} and \ref{assum:algorithm assumption} hold. Let $C'>c'>0$ be fixed constants with $c'$ sufficiently large, and suppose $c'\le\eta_k\le C'$ for all $k\ge0$. Then with probability at least $1-Cp^{-c}-C\exp(-cn^{1/3})$, the global lasso solution is unique and simultaneously for all $k\ge0$,
\begin{align*}
\|\hat\beta^{(k)}-\hat\beta\|_W
\le \rho^k\|\hat\beta\|_W,
\qquad
F(\hat\beta^{(k+1)})-F(\hat\beta)
\le Cs\rho^{2k},
\end{align*}
where $\rho\in(0,1)$ is a fixed contraction factor and $F$ denotes the objective function in \eqref{eq:dist_lasso}. Moreover, if
\begin{align*}
K_1\ge C_1\left\{1+\log\left(\frac{n}{\log p}\right)\right\},
\end{align*}
then
\begin{align*}
\|\hat{\beta}^{(K_1)}-\beta^*\|_2
&\lesssim \sqrt{\frac{s\log p}{n}},
\qquad
\|\hat{\beta}^{(K_1)}-\beta^*\|_1
\lesssim s\sqrt{\frac{\log p}{n}}.
\end{align*}
The constants $c', C', c, C, C_1,\rho$ are independent of $n,p,s,D$ and the iteration budget $K_1$.
\end{thm}

Theorem~\ref{thm:fdlasso_rate} shows how sparsity accelerates optimization in feature-distributed lasso. By keeping every iterate sparse, FDLasso achieves geometric contraction toward the global lasso solution without requiring global strong convexity. As a result, it attains the standard lasso estimation rates within $\mathcal O(\log n)$ iterations, even when the sparsity $s$ grows with $n$. Recall that each iteration uses $\mathcal O(Dn)$ communication and $\mathcal O(n)$ server memory under streamed aggregation. FDLasso therefore reaches optimal lasso estimation rates with $\mathcal O(Dn\log n)$ communicated values.

For comparison, existing theory for distributed and parallel coordinate descent \citep{richtarik2014iteration,richtarik2016distributed,richtarik2016parallel} gives geometric convergence only under global strong convexity. For merely convex objectives, it yields an $\mathcal O(1/k)$ rate for the objective gap after $k$ iterations. High-dimensional lasso falls into this latter regime because the empirical loss is not globally strongly convex when $p\gg n$. Here the initial objective gap is of order $\mathcal O(s)$, while a gap of order $s\log p/n$ is needed to preserve the lasso statistical rates. General convex bounds therefore require $\mathcal O(n/\log p)$ iterations, up to factors depending on the sampling and parallelization scheme.


\subsection{Debiasing and Testing Guarantees}
\label{subsec:theory_inference_testing}

We next establish theoretical guarantees for inference using the proposed sample-dimensional debiasing procedure. Our analysis directly covers the implementable debiased estimator \eqref{eq:debiased_distributed_estimator} and simultaneous test. These are built from the FDLasso iterate $\hat\beta^{(K_1)}$, the distributed score vectors $\hat\theta_j^{(K_2)}$ and the noise level estimator $\hat\sigma$ from Section~\ref{subsec:distributed_testing}. Theorem~\ref{thm:fdlasso_rate} already controls the estimation error of $\hat\beta^{(K_1)}$. Below, we specify the tuning parameters for Algorithm~\ref{alg:distributed_debias_score} needed to derive the limiting distributions and test validity.



\begin{assump}
\label{assum:debiased_algorithm}
(Score algorithm setup)
Choose
\[
\lambda_{\mathrm{deb}}
=C_\lambda\sqrt{\frac{\log p}{n}},\qquad
\mu_{\mathrm{deb}}=C_{\mu}\sqrt n,
\]
where $C_\lambda>0$ is a sufficiently large fixed constant and $C_\mu>0$ is a fixed constant. Algorithm~\ref{alg:distributed_debias_score} runs with these parameters and a sufficiently small fixed step size $\eta_{\mathrm{deb}}>0$, initializing all local coefficient blocks at zero.
\end{assump}

Assumption~\ref{assum:debiased_algorithm} sets the threshold $\lambda_{\mathrm{deb}}$ to the same order as the lasso penalty. We take $\mu_{\mathrm{deb}}=C_{\mu}\sqrt n$ for theoretical convenience; the same statistical rates hold for any deterministic positive penalty satisfying $\mu_{\mathrm{deb}}^{-1}=\mathcal O(\lambda_{\mathrm{deb}})$.

The following theorem establishes the approximation accuracy and stability of the distributed score vectors from Algorithm~\ref{alg:distributed_debias_score}, together with the pointwise asymptotic normality of $\hat\beta_j^{d,(K_1,K_2)}$. Here $\hat{\sigma}$ is the noise level estimator obtained from the scaled lasso calibration in Section~\ref{subsec:distributed_testing}.

\begin{thm}
\label{thm:pointwise_normality}
Suppose Assumption~\ref{assum:debiased_algorithm} and the conditions of Theorem~\ref{thm:fdlasso_rate} hold. For a fixed coordinate $j$, assume further that $s\log p=o(\sqrt n)$ and choose
\[
K_2\ge C_\theta\log n,
\]
where $C_\theta$ is a sufficiently large fixed constant.
Write $\Omega=\Sigma^{-1}$. Then the score iterate satisfies
\begin{align*}
\left\|\frac{X^\top\hat\theta_j^{(K_2)}}{\sqrt n}-e_j\right\|_\infty = O_p\!\left(\sqrt{\frac{\log p}{n}}\right), \quad 
\|\hat\theta_j^{(K_2)}\|_2^2 \le \Omega_{jj}+O_p(n^{-1/2}),
\end{align*}
and $\|\hat\theta_j^{(K_2)}\|_\infty = O_p\!\left(\sqrt{\log n/n}\right)$. Consequently, the debiased estimator in
\eqref{eq:debiased_distributed_estimator} satisfies
\[
\sup_{x\in\mathbb R}\left|
\mathbb{P}\left\{
\frac{\sqrt n(\hat\beta_j^{d,(K_1,K_2)}-\beta_j^*)}
{\hat\sigma\|\hat\theta_j^{(K_2)}\|_2}\le x
\Bigm|X\right\}-\Phi(x)\right|
\longrightarrow_p0, 
\]
where $\Phi$ denotes the standard normal distribution function.
\end{thm}

Theorem~\ref{thm:pointwise_normality} establishes valid pointwise inference after $K_2\asymp\log n$ score iterations. The debiased error decomposes into a leading noise term and a remainder of order $O_p(s\log p/\sqrt n)$, which vanishes under the stated sparsity condition. The upper bound on $\|\hat\theta_j^{(K_2)}\|_2^2$ shows that the computed score does not inflate the asymptotic variance above the oracle level $\sigma_\varepsilon^2\Omega_{jj}$. Combined with the nondegeneracy of $\|\hat\theta_j^{(K_2)}\|_2$, the $\ell_\infty$ bound ensures that no single observation dominates the score, which yields the conditional normal approximation. Its uniform counterpart over $G$ is used for simultaneous inference in Theorem~\ref{thm:simultaneous_size_power}. Unlike nodewise lasso, which typically requires sparse columns in $\Omega$, our sample-dimensional score needs neither sparsity nor an additional $\ell_1$ norm bound on $\Omega$.

For each target coordinate, $K_2\asymp\log n$ score iterations transmit $\mathcal O(Dn\log n)$ scalars and use $\mathcal O(n)$ server memory under streamed aggregation. For a target set $G$ of bounded size, the same assumptions give a joint Gaussian approximation. The next theorem extends this result to a growing target set $G$, where calibrating the maximum statistic must account for dependence across coordinates.

\begin{thm}
\label{thm:simultaneous_size_power}
Suppose Assumption~\ref{assum:debiased_algorithm} and the conditions of Theorem~\ref{thm:fdlasso_rate} hold. For a fixed target set $G$, assume further that $s\log p\sqrt{1 + \log(|G|)}=o(\sqrt n)$ and $\log^6(n|G|)=o(n)$, and choose
\[
K_2\ge C_\theta\log n,
\]
where $C_\theta$ is a sufficiently large fixed constant. Let $T_G$ be the maximum statistic in \eqref{eq:max_stat}, and let $c_G(\alpha)$ be the conditional $(1-\alpha)$ quantile of $Z_G$ in \eqref{eq:bootstrap_max_statistic}. Under $H_{0,G}$,
\[
\sup_{\alpha\in(0,1)}
\left|\mathbb{P}\left(T_G>\hat\sigma c_G(\alpha)\mid X\right)-\alpha\right|
\longrightarrow_p0.
\]
Furthermore, suppose $|G|\to\infty$ and define
\[
\mathcal U_G(A)=
\left\{\beta^*:\max_{j\in G}|\beta_j^*-\tilde\beta_j|
\ge A\sqrt{\frac{1 + \log(|G|)}{n}}\right\},
\]
intersected with the model parameter class. For every fixed $\delta'>0$ and $\alpha\in(0,1)$,
\[
\inf_{\beta^*\in\mathcal U_G(\sqrt{2C_3}\sigma_\varepsilon+\delta')}
\mathbb{P}\left(T_G>\hat\sigma c_G(\alpha)\mid X\right)
\longrightarrow_p1.
\]
Here $C_3>0$ is a fixed constant, independent of $n,p,s,D$ and $K_2$, such that $\max_{j\in G}\|\hat\theta_j^{(K_2)}\|_2^2\le C_3$ with probability tending to one.
\end{thm}

Theorem~\ref{thm:simultaneous_size_power} provides both size and power guarantees for the distributed simultaneous test. The first result shows that the bootstrap critical value controls the Type I error uniformly over $\alpha\in(0,1)$. The second shows that the power tends to one whenever the largest signal over $G$ is at least $(\sqrt{2C_3}\sigma_\varepsilon+\delta')\sqrt{(1+\log(|G|))/n}$ for any fixed $\delta'>0$. This rate matches standard high-dimensional simultaneous inference based on Gaussian approximation and the multiplier bootstrap.

\subsection{Minimax Expected Total Bit Communication Complexity}
\label{subsec:communication_bit_optimality}


We next study the minimum total communication needed to reach the statistical precision established above. Specifically, finite-bit implementations of FDLasso and Algorithm~\ref{alg:distributed_debias_score} both attain the minimax expected communication order $Dn\log n$ over their respective ranges of $D$. Distributed estimation under communication constraints is often studied through minimax comparisons over protocol classes with fixed bit budgets \citep{zhang2013information,braverman2016communication}. Here we take the dual view in the feature-distributed setting. We allow arbitrary randomized and interactive protocols, fix the required statistical accuracy and minimize expected total communication. Communication is measured by the expected total number of bits sent between the server and the local machines, counting both directions and each recipient's copy of a broadcast. All messages are counted, including preprocessing and output assembly, while local computation and memory are unrestricted at every node.

We first consider estimation over the model class $\mathcal P_{\rm E}$ defined by Assumption~\ref{assum:model assumption}. A communication protocol $\mathcal A$ outputs an estimator $\widetilde\beta$, which we require to attain the $\ell_2$ and $\ell_1$ rates of Theorem~\ref{thm:fdlasso_rate} with high probability. Rate bounds alone, however, do not distinguish an estimator whose sampling variability matches the oracle benchmark from one that achieves the same rates with large variance inflation. This distinction matters whenever coefficient precision is important, whether for direct estimation or for downstream inference. We therefore also compare the marginal variance of each selected coordinate against the benchmark $\sigma_\varepsilon^2\Omega_{jj}/n$. Writing $s_+=\max\{1,s\}$, we define the joint accuracy event
\begin{equation*}
\mathcal E_{\rm E}
=\left\{
\begin{aligned}
\|\widetilde\beta-\beta^*\|_2 \le K_0\sqrt{\frac{s\log p}{n}}, \quad \|\widetilde\beta-\beta^*\|_1\le K_0s\sqrt{\frac{\log p}{n}},\\
\sum_{j\in\operatorname{supp}(\widetilde\beta)}
\bigl(n\operatorname{Var}(\widetilde\beta_j)
      -\sigma_\varepsilon^2\Omega_{jj}\bigr)_+
&\le K_vs_+\left(\frac{s_+\log p}{n}\right)^{1/3}
\end{aligned}
\right\},
\end{equation*}
where $K_0,K_v>0$ are sufficiently large fixed constants. Taking the positive part coordinatewise prevents variance reduction in one selected coordinate from cancelling inflation in another, while allowing variances below the benchmark. Because $s_+\log p/n\to0$, this condition keeps the total positive variance excess negligible relative to $s_+$.

Fix a failure probability $\nu\in(0,1/8)$. Along every sequence of distributions $P_n\in\mathcal P_{\rm E}$ and every corresponding sequence of nonempty partitions $\mathcal M$ with $2\le D\le p$, we require
\begin{equation*}
\limsup_{n\to\infty}
\mathbb{P}
       (\mathcal E_{\rm E}^{\,c})\le\nu.
\end{equation*}
Thus all three accuracy bounds hold jointly with a common asymptotic failure probability across $\mathcal P_{\rm E}$. Let $\mathcal C_{\rm E}$ denote the class of protocols that obey the communication model above, produce estimators with finite second moments and satisfy this bound along every such sequence without knowing $s$ or the true support.

Let $\ell_{\mathcal A}(I,u)$ denote the total number of bits transmitted on input $I$ under protocol randomness $u$. For $\mathcal A\in\mathcal C_{\rm E}$, define its worst-case expected communication by
\begin{equation*}
B_{\rm E}(\mathcal A;n,p,D,\mathcal M)
=\sup_{P\in\mathcal P_{\rm E}}\mathbb E_{P,\mathcal A}
  \ell_{\mathcal A}((X,Y,\mathcal M),u).
\end{equation*}
The following theorem shows that a finite-bit version of FDLasso belongs to $\mathcal C_{\rm E}$ and achieves the minimax expected communication order.

\begin{thm}[Minimax communication optimality of FDLasso]
\label{thm:minimax-est-bits}
There exists a finite-bit implementation $\mathcal A_{\rm F}\in\mathcal C_{\rm E}$ of FDLasso such that for every $2\le D\le p$ and every nonempty $D$-block partition $\mathcal M$,
\begin{equation*}
 B_{\rm E}(\mathcal A_{\rm F};n,p,D,\mathcal M)
 \le CDn\log n.
\end{equation*}
For every sequence of dimensions and nonempty partitions with $2\le D\le p$ and $D\log p=o(n)$, the minimax expected communication cost satisfies
\begin{equation*}
\inf_{\mathcal A\in\mathcal C_{\rm E}}
  \liminf_{n\to\infty}
  \frac{B_{\rm E}(\mathcal A;n,p,D,\mathcal M)}{Dn\log n}
  \ge c.
\end{equation*}
The constants $0<c<C<\infty$ depend only on the accuracy constants $\nu,K_0,K_v$ and the fixed constants in Assumption~\ref{assum:model assumption}. Consequently, the finite-bit FDLasso algorithm attains the minimax expected total communication order $\Theta(Dn\log n)$ over this range, where $\Theta$ denotes matching upper and lower bounds up to fixed positive multiplicative constants.
\end{thm}

Over the matching range $D\log p=o(n)$, Theorem~\ref{thm:minimax-est-bits} shows that no change to the local solver or interaction scheme can improve the communication order of FDLasso without sacrificing statistical precision. Moreover, although the theorem is stated in expectation, the upper bound for $\mathcal A_{\rm F}$ holds deterministically on every input and every realization of the protocol randomness. The lower bound allows unrestricted server memory and free independent public randomness, whereas FDLasso attains the same order using only $\mathcal O(n)$ server words of $\mathcal O(\log(np))$ bits each. Beyond $D\log p=o(n)$, when features are spread across many machines, a protocol can spend part of its budget screening machines and limit later rounds to the retained blocks. That can cut down repeated communication, so the $Dn\log n$ lower bound need not persist for larger $D$.

We next study the communication complexity of computing the debiasing score from Section~\ref{subsec:theory_inference_testing}. Let $\mathcal P_{\rm S}$ be the class of design distributions satisfying Assumptions~\ref{assum:model assumption}.b and \ref{assum:model assumption}.d together with the dimension condition in Assumption~\ref{assum:model assumption}.a, with the same fixed constants. For a public target $j$, a score protocol observes only $X$ with no response available at any node. The server initially holds no data and must reconstruct the full vector $\widetilde\theta_j\in\mathbb R^n$.

The required accuracy follows directly from the role of the score in inference. Define the score accuracy event
\begin{equation*}
\mathcal E_{\rm S}(j)
=\left\{
\left\|\frac{X^\top\widetilde\theta_j}{\sqrt{n}}-e_j\right\|_\infty
 \le L_c\sqrt{\frac{\log p}{n}},
\|\widetilde\theta_j\|_2^2
 \le\Omega_{jj}+L_vn^{-1/2},
\|\widetilde\theta_j\|_\infty
 \le L_r\sqrt{\frac{\log n}{n}}
\right\},
\end{equation*}
for sufficiently large fixed constants $L_c,L_v,L_r>0$. These are precisely the three score properties used in Theorems~\ref{thm:pointwise_normality} and \ref{thm:simultaneous_size_power}. The calibration bound controls the debiasing remainder alongside the first stage estimation error. The upper bound on $\|\widetilde\theta_j\|_2^2$ rules out asymptotic variance inflation above the oracle level. Finally, the $\ell_\infty$ bound prevents any single observation from dominating the score and supplies the entrywise control needed for Gaussian approximation.

With the same failure probability $\nu$, let $\mathcal C_{\rm S}$ denote the class of protocols obeying the communication model above such that
\begin{equation*}
 \limsup_{n\to\infty}
 \mathbb{P}
       (\mathcal E_{\rm S}(j)^{\,c})\le\nu
\end{equation*}
along every sequence of design distributions $P_n\in\mathcal P_{\rm S}$, every sequence of public targets $j\le p$ and every corresponding sequence of nonempty partitions with $2\le D\le p$. For $\mathcal A\in\mathcal C_{\rm S}$, define its worst-case expected communication by
\begin{equation*}
B_{\rm S}(\mathcal A;n,p,D,\mathcal M,j)
=\sup_{P\in\mathcal P_{\rm S}}\mathbb E_{P,\mathcal A}
  \ell_{\mathcal A}((X,\mathcal M,j),u).
\end{equation*}
The following theorem shows that a finite-bit implementation of Algorithm~\ref{alg:distributed_debias_score} belongs to $\mathcal C_{\rm S}$ and attains the minimax expected communication order.

\begin{thm}[Minimax communication optimality of the score algorithm]
\label{thm:minimax-score-bits}
There exists a finite-bit implementation $\mathcal A_{\rm S}\in\mathcal C_{\rm S}$ of Algorithm~\ref{alg:distributed_debias_score} such that for every $2\le D\le p$, every nonempty $D$-block partition $\mathcal M$ and every public target $j$,
\begin{equation*}
 B_{\rm S}(\mathcal A_{\rm S};n,p,D,\mathcal M,j)
 \le CDn\log n.
\end{equation*}
For any fixed $\eta\in(0,1)$, there exists $c = c(\eta)>0$ such that for every sequence of dimensions, public targets and nonempty partitions satisfying
\begin{equation*}
 2\le D\le p,\qquad D\log p\le n^{1-\eta},
\end{equation*}
the minimax expected communication cost satisfies
\begin{equation*}
\inf_{\mathcal A\in\mathcal C_{\rm S}}
  \liminf_{n\to\infty}
  \frac{B_{\rm S}(\mathcal A;n,p,D,\mathcal M,j)}{Dn\log n}
  \ge c.
\end{equation*}
The constants $0<c<C<\infty$ depend only on $\delta,\nu,L_c,L_v,L_r$ and the design tail and eigenvalue bounds in Assumptions~\ref{assum:model assumption}.b and \ref{assum:model assumption}.d. Consequently, the proposed score algorithm attains the minimax expected total communication order $\Theta(Dn\log n)$ over this range.
\end{thm}

Theorem~\ref{thm:minimax-score-bits} shows that the $Dn\log n$ communication order is intrinsic to the required score precision rather than specific to Algorithm~\ref{alg:distributed_debias_score}. The lower bound covers all randomized and interactive protocols that observe only the distributed design and achieve $\mathcal E_{\rm S}(j)$ for even a single target. Competing protocols face no server memory limit and receive free independent public randomness. By contrast, our finite-bit algorithm meets the $CDn\log n$ bit bound on every execution using only $\mathcal O(n)$ server words of $\mathcal O(\log(np))$ bits per target.

Although score construction uses only $X$, the accuracy event $\mathcal E_{\rm S}(j)$ directly matches the three score guarantees needed for Theorems~\ref{thm:pointwise_normality} and \ref{thm:simultaneous_size_power}. In the inference regime $s\log p=o(\sqrt n)$, taking $\eta=1/2$ gives matching bounds whenever $D\le\min\{p,\lfloor\sqrt n/\log p\rfloor\}$. Under finer partitions beyond this range, an initial screening stage using only $X$ can restrict later refinement to a subset of blocks. The lower bound therefore does not force communication to scale with all $D$ machines.

\section{Simulation Studies}
\label{sec:simulation}

In this section, we evaluate the finite-sample performance and scalability of the proposed distributed procedure. The synthetic experiments examine convergence to non-distributed benchmarks, communication and memory costs and testing performance on large datasets. We also conduct a simulation based on real genetic data to compare signal detection accuracy against competing methods.

For the convergence and communication experiments, we use a common fixed lasso penalty and the known noise level. In the large-scale experiments and the real data application, we estimate both $\beta^*$ and $\sigma_\varepsilon$ using FDLasso with a scaled lasso outer loop and the default tuning parameters of \cite{sun2013sparse}. All tests are run at significance level $0.05$.

\subsection{Synthetic Data Experiments}
\label{subsec:synthetic}
Throughout the synthetic experiments, data are generated from the linear model $Y = X\beta^* + \varepsilon$, where the rows of $X$ are independent draws from $N_p(0,\Sigma)$. We fix the sparsity at $s=5$, sample the active set uniformly at random from $\{1,\ldots,p\}$ and assign signs independently from $\{-1,1\}$. Unless stated otherwise, all results are averaged over $1000$ replications.

We first compare our distributed procedures with their non-distributed counterparts as the communication budget grows. We set $n=200$, $p=1000$, $D=5$, $\Sigma=I_p$ and $|\beta_j^*|=c\sqrt{\log p/n}$ with $c=2$ on the active set. The support budget is $m=\lfloor n/\log p\rfloor=28$, and the errors follow $N(0,1)$.

We measure approximation accuracy by $\|\hat\beta^{(K_1)}-\hat\beta\|_2$ and $\|\hat\theta_j^{(K_2)}-\hat\theta_j\|_2$. Here $\hat\beta$ is the non-distributed lasso solution from {\tt glmnet} with the same penalty, and $\hat\theta_j$ is the non-distributed solution of the same dual score problem, both solved to numerical convergence. To assess downstream inference, we compare the distributed and non-distributed $95\%$ confidence intervals (CIs) via the Jaccard index $|I_1\cap I_2|/|I_1\cup I_2|$. For this comparison, we vary the initial estimation budget over $K_1\in\{10,15,20,50,100\}$ and track agreement as a function of the $K_2$ debiasing rounds.

\begin{figure}[htbp]
\centering
\includegraphics[width=\textwidth]{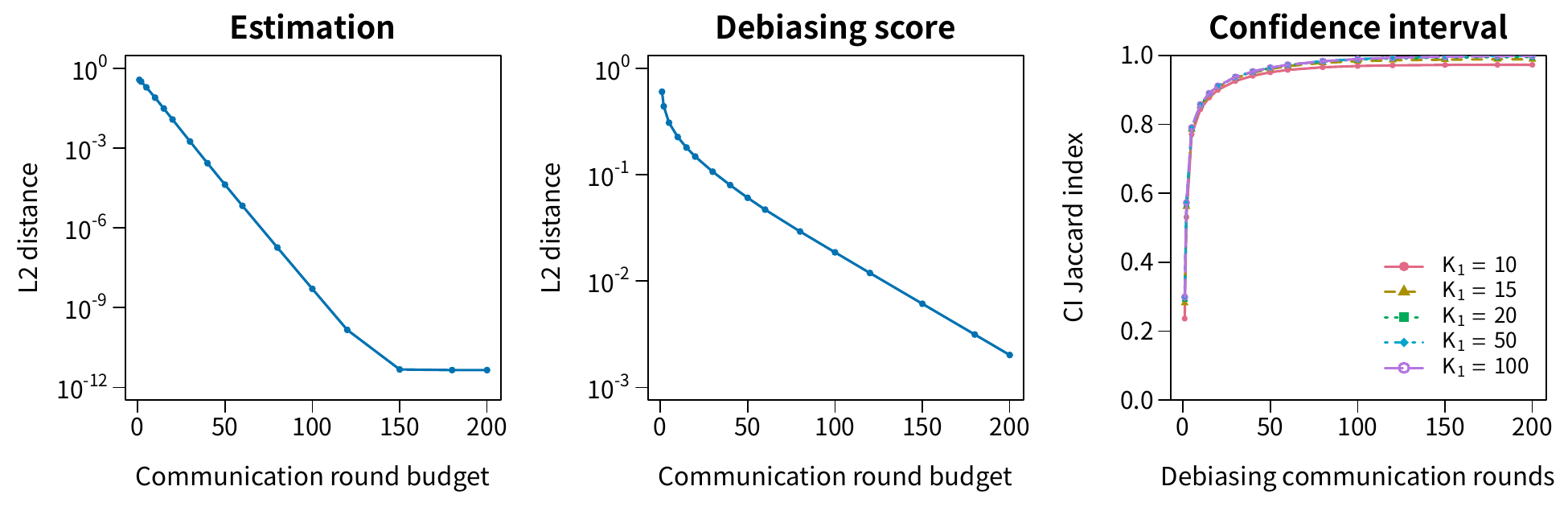}
\caption{Comparison of distributed and non-distributed estimation and inference under the identity design. The left and middle panels show the $\ell_2$ distances to the non-distributed lasso and debiasing score, respectively, on logarithmic vertical scales. The right panel shows the mean CI Jaccard index for different initial estimation budgets $K_1$, with each initial estimate held fixed as $K_2$ varies. The horizontal axes count communication rounds, with only debiasing rounds counted for the CI comparison.}
\label{fig:convergence_comparison}
\end{figure}

Figure~\ref{fig:convergence_comparison} shows that both approximation errors drop rapidly. Their nearly linear decay on the logarithmic vertical scale reflects geometric convergence, with each round reducing the error by a roughly constant factor. The eventual plateau in the estimation curve reflects the numerical tolerance of the reference solution. We use $n^{-1/2}$ as an accuracy benchmark. An $\ell_2$ error of order $n^{-1/2}$ preserves the lasso $\ell_2$ rate, and for the score it preserves the calibration, variance and $\ell_\infty$ bounds in Theorem~\ref{thm:pointwise_normality}. Among the evaluated budgets, the mean estimation distance falls below $n^{-1/2}$ at $K_1=15$, and the score distance crosses this threshold at $K_2=50$. The CI curves confirm that this fast convergence translates into accurate inference. Across all choices of $K_1$, the mean Jaccard index exceeds $0.95$ after $50$ debiasing rounds and reaches about $0.99$ after $100$ rounds for $K_1\ge20$. The near overlap of these curves shows that even a modest initial estimation budget produces CIs very close to the non-distributed benchmark.

\begin{figure}[htbp]
\centering
\includegraphics[width=\textwidth]{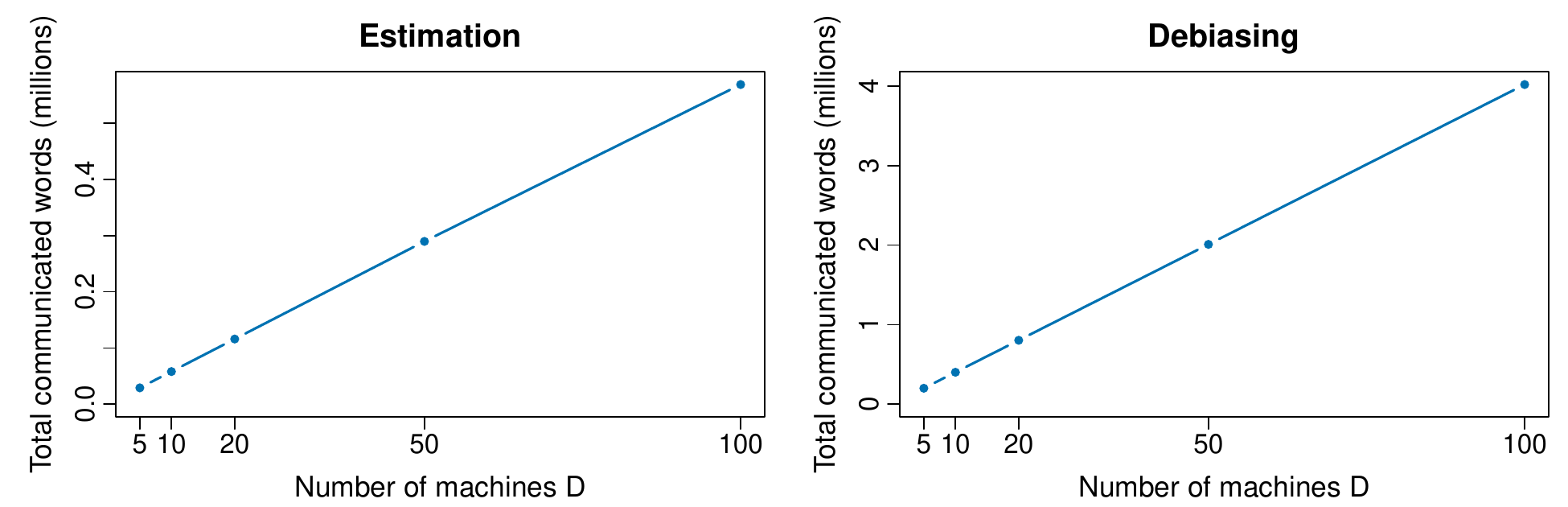}
\caption{Total communication required to approximate the non-distributed estimator and debiasing score to the same prescribed accuracy across different numbers of machines.}
\label{fig:communication_comparison}
\end{figure}

We next study how the communication needed to reach a fixed approximation accuracy scales with the number of machines $D\in\{5,10,20,50,100\}$. We set the $\ell_2$ distance thresholds to $0.05\sqrt{s\log p/n}$ for estimation and $0.05\sqrt{\Omega_{jj}}$ for score construction. Figure~\ref{fig:communication_comparison} reports the total number of transmitted values and coordinate indices (including uploads and broadcasts) at the first evaluated round budget meeting each threshold. Estimation costs are averaged over five replications, while score costs use one fixed design and target.

For both procedures, total communication grows approximately linearly with $D$. Meanwhile, the mean number of rounds needed to reach the thresholds stays nearly flat across all values of $D$. The linear growth therefore comes from involving more machines in each round rather than requiring more iterations. This matches our $\mathcal O(Dn)$ communication bound per round and confirms that splitting the features across more machines does not slow down convergence.

\begin{figure}[htbp]
\centering
\includegraphics[width=\textwidth]{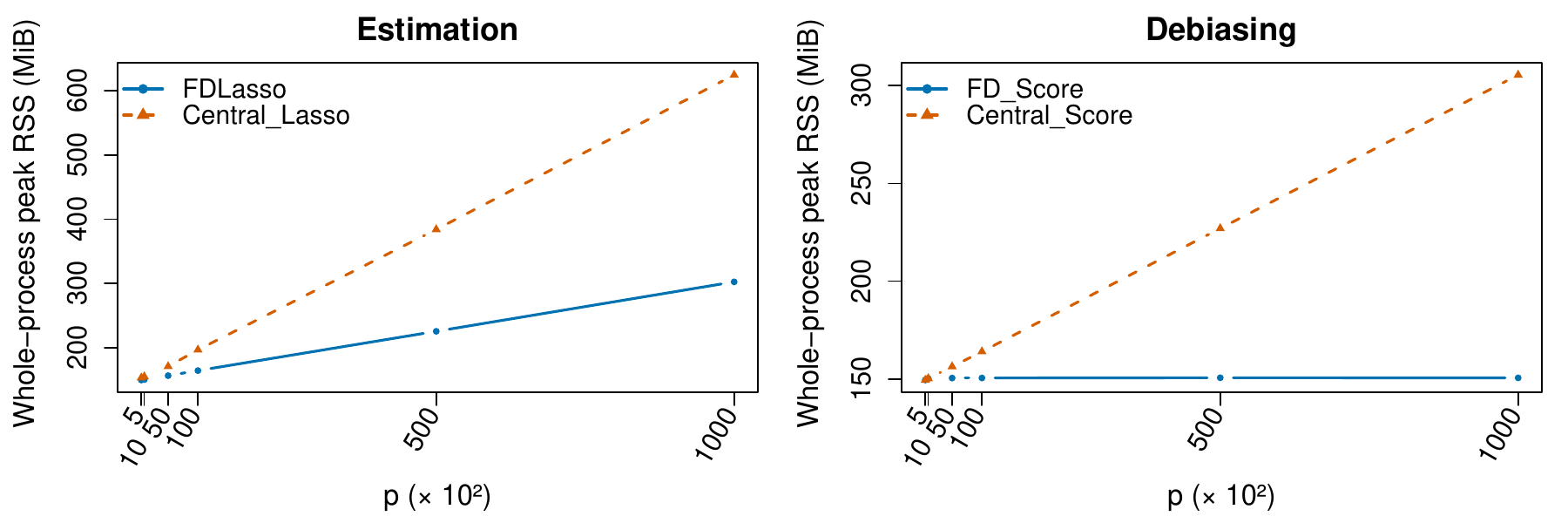}
\caption{Memory usage of distributed and non-distributed estimation and debiasing score construction. The curves report peak resident memory of the entire process, with distributed machines simulated locally.}
\label{fig:memory_comparison}
\end{figure}

We next evaluate memory scalability by fixing $n=200$ and varying $p$ from $500$ to $100000$. To keep the local problem size fixed across settings, we set $D=p/500$. Figure~\ref{fig:memory_comparison} compares the memory usage of the distributed and non-distributed implementations for both estimation and score construction.

Memory usage grows rapidly with $p$ for the non-distributed implementations, whereas the distributed versions substantially reduce this burden. For distributed score construction, memory stays nearly constant as $p$ increases. FDLasso also grows much more slowly than the non-distributed lasso, with only modest overhead from its global support selection step as $D=p/500$ increases. These savings make feature-distributed computation practical when the full design matrix is too large for a single machine, as in the large-scale experiments below.

We now evaluate testing performance in large-scale settings where non-distributed methods are impractical. As a baseline, we also implement a distributed nodewise lasso using FDLasso for each nodewise regression. We set $n=2000$ and $p=100000$, with signal strength $|\beta_j^*| = c\sqrt{\log p/n}$ for values of $c$ tailored to each design. We consider three covariance structures, namely the identity $\Sigma=I_p$, Toeplitz $\Sigma_{j,k}=0.9^{|j-k|}$ and polynomial decay $\Sigma_{j,k}=(1+|j-k|)^{-1/4}$. These cover independent covariates, strong local correlation and slowly decaying global dependence.

To check robustness against non-Gaussian noise, we generate errors from $N(0,1)$, the heavy-tailed distribution $t(4)/\sqrt{2}$ and the skewed distribution $\Gamma(4,1)/2-2$. Note that $t(4)/\sqrt{2}$ falls outside the sub-exponential noise condition assumed in our theory. Table~\ref{tab:high_dim_validation} reports the empirical sizes and powers. Our distributed debiasing test maintains nominal size across all covariance structures and error distributions. Its power rises steadily with $c$ and approaches one in every setting. Compared with distributed nodewise lasso, it performs similarly under the identity design and achieves substantially higher power under the Toeplitz design, especially at moderate signal strengths.

\begin{table}[htbp]
\setlength{\abovecaptionskip}{0.1cm}
\caption{Empirical sizes and powers of the distributed tests in large-scale settings.}
\label{tab:high_dim_validation}
\setlength{\tabcolsep}{4mm}
\renewcommand\arraystretch{1}
\centering
\begin{tabular}{ccccccc}
\toprule
& \multicolumn{2}{c}{$N(0, 1)$} 
& \multicolumn{2}{c}{$t(4)/\sqrt{2}$} 
& \multicolumn{2}{c}{$\Gamma(4,1)/2-2$}\\
\cmidrule(r){2-3} 
\cmidrule(r){4-5} 
\cmidrule(r){6-7} 
$c$ 
& Proposed & Nodewise 
& Proposed & Nodewise 
& Proposed & Nodewise \\
\midrule
\multicolumn{7}{c}{Identity}\\
0.0 & 0.046 & 0.034 & 0.056 & 0.048 & 0.042 & 0.042 \\
0.9 & 0.165 & 0.130 & 0.135 & 0.125 & 0.135 & 0.125 \\
1.1 & 0.465 & 0.420 & 0.380 & 0.350 & 0.385 & 0.355 \\
1.3 & 0.770 & 0.755 & 0.725 & 0.730 & 0.725 & 0.700 \\
1.5 & 0.965 & 0.965 & 0.935 & 0.935 & 0.975 & 0.955 \\
\midrule
\multicolumn{7}{c}{Toeplitz}\\
0.0 & 0.054 & 0.054 & 0.040 & 0.042 & 0.058 & 0.050 \\
1.0 & 0.060 & 0.065 & 0.055 & 0.050 & 0.065 & 0.035 \\
1.5 & 0.240 & 0.120 & 0.225 & 0.120 & 0.275 & 0.110 \\
2.0 & 0.780 & 0.410 & 0.755 & 0.415 & 0.835 & 0.435 \\
2.5 & 1.000 & 0.865 & 0.995 & 0.850 & 1.000 & 0.885 \\
\midrule
\multicolumn{7}{c}{Polynomial}\\
0.0 & 0.056 & -     & 0.060 & -     & 0.050 & - \\
1.0 & 0.075 & -     & 0.105 & -     & 0.050 & - \\
1.5 & 0.395 & -     & 0.490 & -     & 0.325 & - \\
2.0 & 0.940 & -     & 0.940 & -     & 0.935 & - \\
2.5 & 0.995 & -     & 0.990 & -     & 1.000 & - \\
\bottomrule
\end{tabular}
\end{table}

Under the polynomial decay design, distributed nodewise lasso frequently failed to converge within the iteration limit, so Table~\ref{tab:high_dim_validation} reports only the proposed method in that block. Our method maintains accurate size control and reaches high power once the signal is moderate, even under this slowly decaying dependence structure and non-Gaussian errors.

\subsection{Genetic Data Based Simulation}
\label{subsec:genetic_simulation}

We next conduct a simulation using real genotype data. Genetic association studies involve massive numbers of variants, so genotype matrices are often stored across multiple nodes due to memory limits, data scale or institutional data sharing constraints. This makes genetic association analysis a natural setting for our feature-distributed procedure.

We use the genotype matrix from Section~\ref{sec:application} as the design matrix $X$ and generate responses from $Y=X\beta^*+\varepsilon$ with independent $N(0,1)$ errors. To construct the signal, we randomly select a genomic region of $200$ variants and designate $10\%$ of them as causal. Each causal variant $j$ is assigned magnitude $|\beta_j^*| = c|\log_{10}(\mathrm{MAF}_j)|$, where $\mathrm{MAF}_j$ denotes its minor allele frequency, with $c \in \{0, 0.1, 0.2, 0.3, 0.4, 0.5\}$. The signs of the nonzero coefficients are drawn independently from $\{-1,1\}$.

Table~\ref{tab:genetic_simulation} compares our procedure with distributed nodewise lasso and the marginal score test of \cite{wu2010powerful}, a standard method in genetic association studies. Beyond global testing, we evaluate causal variant localization using the true positive rate (TPR) and false discovery rate (FDR). For the proposed method, a variant is declared significant if its standardized debiased statistic exceeds the global critical value $\hat\sigma c_G(\alpha)$.

\begin{table}[htbp]
\setlength{\abovecaptionskip}{0.1cm}
\caption{Testing and detection performance of the proposed procedure, distributed nodewise lasso and the marginal test in the genetic data simulation.}
\label{tab:genetic_simulation}
\setlength{\tabcolsep}{6mm}
\renewcommand\arraystretch{1}
\centering
\begin{tabular}{lcccccc}
\toprule
$c$ & 0.0 & 0.1 & 0.2 & 0.3 & 0.4 & 0.5 \\
\midrule
\multicolumn{7}{c}{Power}\\
Proposed & 0.048 & 0.300 & 1.000 & 1.000 & 1.000 & 1.000 \\
Nodewise & 0.032 & 0.090 & 0.790 & 1.000 & 1.000 & 1.000 \\
Marginal & 0.040 & 0.470 & 1.000 & 1.000 & 1.000 & 1.000 \\
\midrule
\multicolumn{7}{c}{True Positive Rate}\\
Proposed & -     & 0.011 & 0.252 & 0.413 & 0.574 & 0.667 \\
Nodewise & -     & 0.001 & 0.051 & 0.263 & 0.370 & 0.530 \\
Marginal & -     & 0.001 & 0.064 & 0.269 & 0.382 & 0.462 \\
\midrule
\multicolumn{7}{c}{False Discovery Rate}\\
Proposed & -     & 0.080 & 0.084 & 0.148 & 0.129 & 0.159 \\
Nodewise & -     & 0.085 & 0.184 & 0.092 & 0.113 & 0.112 \\
Marginal & -     & 0.465 & 0.877 & 0.728 & 0.692 & 0.668 \\
\bottomrule
\end{tabular}
\end{table}

Under this empirical genotype design, the proposed procedure maintains nominal size at $c=0$ and reaches power one once $c\ge0.2$. In the weak signal regime ($c=0.1, 0.2$), its power is substantially higher than that of distributed nodewise lasso. For variant detection, our method achieves the highest TPR across all nonzero signal levels while keeping the FDR low. This balance is essential in genetic studies, where the goal is not only to detect an association but also to localize causal variants.

The contrast with marginal testing highlights the practical value of joint modeling. Marginal tests are widely used in genetics because they are fast and scalable, whereas centralized high-dimensional regression is often infeasible at biobank scale. However, under correlated genotypes, marginal testing suffers from severe FDR inflation (exceeding $0.65$ for $c\ge0.2$ in Table~\ref{tab:genetic_simulation}). By incorporating multivariate adjustment in a feature-distributed framework, our procedure controls the FDR while preserving the scalability needed for large genetic datasets.


\section{Application to CD4 T-cell eQTL Analysis}
\label{sec:application}

Expression quantitative trait locus (eQTL) analysis studies how genetic variation affects gene expression. By linking variants to nearby or distant gene expression, it identifies regulatory loci and clarifies how genetic differences affect cellular function and disease risk. This is especially informative in immune genomics, where many disease risk variants lie in noncoding regions and act through gene regulation rather than protein sequence.

We apply our feature-distributed inference procedure to CD4 T-cell eQTL analysis using data from the OneK1K project \citep{yazar2022single}. OneK1K combines genotype data with single-cell RNA sequencing of peripheral blood mononuclear cells across 1.27 million cells from 982 donors. In the original study, genetic effects on expression were mapped across 14 immune cell types, yielding 26,597 independent cis-eQTLs.

Before inference, we apply standard quality control to the unimputed genotype and expression data. Variants are filtered by missingness ($< 5\%$), minor allele frequency ($> 10^{-4}$) and Hardy--Weinberg equilibrium $p$-value ($> 10^{-50}$). Pseudobulk expression counts are constructed from the original SCTransform count matrix, normalized to log counts per million (CPM) and filtered to remove genes with low expression across donors; see the Supplementary Material for details.

For each gene, we fit the linear eQTL model $Y = X\alpha + G\beta + \varepsilon$. Here $Y$ is the $\log(\mathrm{CPM})$ expression of the target gene, $X$ contains adjustment covariates (participant sex and age) and $G$ is the high-dimensional genotype matrix. The vector $\beta$ captures genotype effects after covariate adjustment, and we test $H_0:\beta=0$. We test SNP associations across 12,399 genes in the dataset covering 982 individuals and 759,993 SNPs. This problem fits our feature-distributed framework directly. The expression vector and covariates are shared across all machines, while the high-dimensional genotype columns are partitioned across machines.

We partition the genotype features across 55 machines. For each gene, local computations run on each genotype block and combine at the server to produce estimates and test statistics for all SNP--gene pairs. Across all 12,399 genes, the proposed method identifies 1,702 SNP--gene associations, while distributed nodewise lasso identifies 2,110.


To assess the stability and practical magnitude of the discoveries, we examine the initial lasso estimates among the reported associations. Because both expression outcomes and genotypes are standardized, $|\hat\beta^{\rm lasso}|$ directly measures the standardized initial effect size. Table~\ref{tab:eqtl-filter-sensitivity} tracks how the discovery sets change across increasing thresholds on $|\hat\beta^{\rm lasso}|$.

\begin{table}[htbp]
\setlength{\abovecaptionskip}{0.1cm}
\caption{Sensitivity of detected eQTL associations to thresholds on the initial lasso estimate $|\hat\beta^{\rm lasso}|$. Coverage denotes the proportion of nodewise lasso discoveries also identified by the proposed procedure.\label{tab:eqtl-filter-sensitivity}}
\setlength{\tabcolsep}{10mm}
\renewcommand\arraystretch{1}
\centering
\begin{tabular}{lcccc}
\toprule
Threshold & 0.00 & 0.01 & 0.05 & 0.1 \\
\midrule
Proposed & 1702 & 1255 & 270 & 147\\
Nodewise & 2110 & 1073 & 186 & 134\\
\midrule
Coverage & 0.37 & 0.56 & 0.99 & 1.00\\
\bottomrule
\end{tabular}
\end{table}

Table~\ref{tab:eqtl-filter-sensitivity} shows that nodewise discoveries are highly sensitive to the initial lasso magnitude. Even at the mild threshold $0.01$, the number of nodewise discoveries drops sharply (from 2,110 to 1,073), whereas our method retains 1,255 of its 1,702 associations. At threshold $0.05$, the proposed method covers $99\%$ of the remaining nodewise discoveries, and $100\%$ at threshold $0.1$. Many of the extra nodewise discoveries thus have very small initial lasso estimates. Because a debiased estimator adds a correction term to the initial fit, such signals rely heavily on the debiasing step and the nodewise inverse covariance approximation. The extra nodewise findings therefore likely include weak or numerically fragile signals, whereas our procedure retains the stronger associations more stably.

We next inspect representative immune genes identified by the proposed method. Several discoveries recover loci with strong prior support in immune genetics. One example is \textsl{CTLA4} with variant rs3087243. The \textsl{CTLA4} gene encodes an inhibitory receptor that downregulates T-cell activation, and rs3087243 has been repeatedly linked to autoimmune disease risk \citep{ni2014ctla4,hossen2023ctla4}. Another example is \textsl{ERAP2} with variant rs2549794. \textsl{ERAP2} encodes an aminopeptidase in the endoplasmic reticulum involved in antigen processing and adaptive immunity \citep{raja2023erap2}, and rs2549794 is known to regulate \textsl{ERAP2} expression and protein abundance \citep{hamilton2023erap2}.

The procedure also flags several genes relevant to T-cell biology that have received less attention in the eQTL literature, including \textsl{THEMIS}, \textsl{CD6} and \textsl{LAG3}. Specifically, \textsl{THEMIS} plays a role in thymocyte selection and T-cell receptor signaling \citep{prasad2021themis}. \textsl{CD6} encodes a lymphocyte surface receptor that modulates T-cell activation and autoimmune responses \citep{gurrea2025cd6}. Meanwhile, \textsl{LAG3} is an inhibitory immune checkpoint receptor that regulates T-cell activation and immune homeostasis \citep{maruhashi2020lag3}.

Other notable hits point to lymphocyte trafficking and inflammatory signaling. In particular, \textsl{CCR5} and \textsl{CCL5} form a chemokine receptor--ligand pair central to leukocyte recruitment and T-cell migration \citep{aldinucci2020ccl5ccr5}. \textsl{ITGB7} participates in lymphocyte homing through the $\alpha_4\beta_7$ integrin \citep{gorfu2009beta7}, and \textsl{IL32} is an inflammatory gene with reported roles in innate immunity and CD4 T-cell responses \citep{han2021il32}. Together, these discoveries align closely with CD4 T-cell biology while demonstrating that our distributed procedure scales to large eQTL datasets.

\section{Conclusion}
\label{sec:conclusion}

In this paper, we develop a unified framework for high-dimensional linear regression under feature-distributed storage. By coordinating coupled updates in the shared sample space, our approach handles estimation, debiasing and simultaneous testing without assembling feature-dimensional objects at the server. On the theoretical side, FDLasso converges geometrically to the global lasso solution, attains optimal estimation rates in $\mathcal O(\log n)$ rounds and supports valid pointwise and simultaneous inference. Moreover, finite-bit implementations of both FDLasso and the score algorithm attain the minimax expected communication order $Dn\log n$ over their respective regimes. Both simulations and the CD4 T-cell eQTL analysis confirm the statistical accuracy and memory savings of the procedure on large-scale data.

Several directions merit future study. First, when both samples and features are partitioned across machines, the shared sample alignment exploited here no longer holds. Designing scalable coordination in this doubly distributed setting remains open. Second, extending our sample-dimensional debiasing strategy beyond linear regression to generalized linear, semiparametric and structured high-dimensional models is an appealing direction for future work.

\clearpage
\setcounter{thm}{0}
\renewcommand{\thethm}{S\arabic{thm}}
\expandafter\def\csname theHthm\endcsname{supp.\arabic{thm}}
\setcounter{cor}{0}
\renewcommand{\thecor}{S\arabic{cor}}
\expandafter\def\csname theHcor\endcsname{supp.\arabic{cor}}
\setcounter{prop}{0}
\renewcommand{\theprop}{S\arabic{prop}}
\expandafter\def\csname theHprop\endcsname{supp.\arabic{prop}}
\setcounter{lemma}{0}
\renewcommand{\thelemma}{S\arabic{lemma}}
\expandafter\def\csname theHlemma\endcsname{supp.\arabic{lemma}}
\setcounter{assump}{0}
\renewcommand{\theassump}{S\arabic{assump}}
\expandafter\def\csname theHassump\endcsname{supp.\arabic{assump}}
\setcounter{equation}{0}
\renewcommand{\theequation}{S\arabic{equation}}
\expandafter\def\csname theHequation\endcsname{supp.\arabic{equation}}
\setcounter{section}{0}
\renewcommand{\thesection}{S\arabic{section}}
\expandafter\def\csname theHsection\endcsname{supp.\arabic{section}}
\setcounter{table}{0}
\renewcommand{\thetable}{S\arabic{table}}
\expandafter\def\csname theHtable\endcsname{supp.\arabic{table}}
\setcounter{figure}{0}
\renewcommand{\thefigure}{S\arabic{figure}}
\expandafter\def\csname theHfigure\endcsname{supp.\arabic{figure}}
\setcounter{algocf}{0}
\renewcommand{\thealgocf}{S\arabic{algocf}}
\expandafter\def\csname theHalgocf\endcsname{supp.\arabic{algocf}}
\section*{Supplementary Material}
\makeatletter
\def\If{\csname ALG@cmd@\ALG@L @If\endcsname}
\def\Else{\csname ALG@cmd@\ALG@L @Else\endcsname}
\def\For{\csname ALG@cmd@\ALG@L @For\endcsname}
\def\ForAll{\csname ALG@cmd@\ALG@L @ForAll\endcsname}
\def\While{\csname ALG@cmd@\ALG@L @While\endcsname}
\def\Repeat{\csname ALG@cmd@\ALG@L @Repeat\endcsname}
\def\Until{\csname ALG@cmd@\ALG@L @Until\endcsname}
\def\Return{\csname ALG@cmd@\ALG@L @Return\endcsname}
\makeatother

This Supplementary Material contains proofs and technical details for the main paper. Section~\ref{sec:supp_fdlasso} proves the estimation and algorithmic convergence guarantees for FDLasso. Section~\ref{sec:supp_scaled_lasso} establishes theoretical guarantees for the scaled lasso noise calibration. Section~\ref{sec:supp_inference} proves the sample-dimensional debiasing, pointwise normality and simultaneous testing results. Section~\ref{sec:supp_minimax} constructs finite-bit implementations of FDLasso and the score algorithm and establishes matching minimax bounds on expected total bit communication. Finally, Section~\ref{sec:supp_sct_logcpm} details the construction of pseudobulk $\log(\mathrm{CPM})$ expression responses from the original SCTransform count matrix.

Throughout this supplement, we adopt the model, assumptions, estimators and tuning parameters from the main paper. In particular, $\widehat\beta^{(k)}$ denotes the $k$th FDLasso iterate, $\widehat\theta_j^{(k)}$ denotes the $k$th score iterate for target coordinate $j$ and $\widehat\theta_j$ denotes the exact minimizer of the score objective. For brevity, we occasionally write $\beta_k=\widehat\beta^{(k)}$.

\section{Proofs for FDLasso estimation}
\label{sec:supp_fdlasso}
\subsection{Notation and the sparse update}

We first write the FDLasso update in a form that separates the
coordinate proposals from the global support restriction.
We define
\[
 L(\beta)=\frac1{2n}\|Y-X\beta\|_2^2,\qquad
 F_\lambda(\beta)=L(\beta)+\lambda\|\beta\|_1,\qquad
 \widehat\Sigma=X^\top X/n,
\]
and let $\widehat\beta$ be a global minimizer of $F_\lambda$.
Such a minimizer exists because $\lambda>0$ and $F_\lambda$ is
continuous and coercive. When $\lambda$ is fixed, we write $F=F_\lambda$
and $\beta_k=\widehat\beta^{(k)}$, and set $\omega_j=\widehat\Sigma_{jj}$
and $W=\operatorname{diag}(\omega_1,\ldots,\omega_p)$.
The event constructed below ensures that all weights are positive.
Constants denoted by $C$ and $c$ may change from line to line and
depend only on the fixed model and tuning constants.
As in the main paper, $s=\|\beta^*\|_0$ is the true support
size and may equal zero.

For the soft thresholding function
$\mathcal T(a,t)=\operatorname{sign}(a)(|a|-t)_+$, the coordinate
proposal in the main paper is
\begin{equation}\label{eq:closed form of h}
 b_{k,j}=\mathcal T\left(
 \beta_{k,j}-\frac{\nabla_j L(\beta_k)}{\eta_k\omega_j},
 \frac{\lambda}{\eta_k\omega_j}\right).
\end{equation}
Let $\widehat S_k$ be the set of $m$ coordinates with the largest values of
$\sqrt{\omega_j}|b_{k,j}|$, resolving ties by the global coordinate index.
The full new coefficient vector is
\begin{equation}\label{eq:supp_fdlasso_update}
 \beta_{k+1,j}=b_{k,j}\mathbf 1\{j\in\widehat S_k\},
 \qquad \beta_0=0.
\end{equation}
In particular, unselected coefficients are set to zero even if they
were nonzero at the preceding iteration. Thus $\|\beta_k\|_0\le m$
for every $k$, while proposals are computed for all coordinates.

We first construct a common probability event and establish the
error bounds and sparsity of the global lasso solution. We then
show that the weighted support restriction preserves contraction
of the soft thresholding update on sparse coordinate sets. A comparison
of the sparse quadratic surrogate with the global lasso solution
gives the objective accuracy needed for the statistical rates.

\subsection{A common probability event}

We analyze the sparse updates on a single high probability event that controls both empirical curvature and the noise gradient. The following lemma establishes this control uniformly over all coordinate sets encountered by the iterations.

\begin{lemma}
\label{lem:supp_fdlasso_event}
Suppose Assumption~1 holds, and let
\[
 m=\min\{p,\lfloor c_m n/\log p\rfloor\},\qquad
 q=\min\{3m,p\},\qquad
 \delta_0=c_\Sigma/8.
\]
There is a sufficiently small constant $c_m>0$, depending only on
the model constants, for which the following statements hold.
Let $\lambda=A\sqrt{\log p/n}$ with a sufficiently large fixed
$A>0$. Define $\mathcal E_X$ to be the event
\begin{equation*}
 \max_{|J|\le q}
 \| (\widehat\Sigma-\Sigma)_{JJ}\|_{\rm op}\le\delta_0,
 \qquad
 \max_{1\le i\le n,\,1\le j\le p}|X_{ij}|
 \le C_x\sqrt{\log(np)},
\end{equation*}
and define $\mathcal E_g$ to be the event
\begin{equation*}
 \|X^\top\varepsilon/n\|_\infty\le\lambda/2.
\end{equation*}
Then, for all sufficiently large $n$,
$\mathbb{P}(\mathcal E)\ge1-Cp^{-c}-C\exp(-cn^{1/3})$, where
$\mathcal E=\mathcal E_X\cap\mathcal E_g$.
In particular, put
\[
 w_-=c_\Sigma-\delta_0,\qquad
 w_+=C_\Sigma+\delta_0,\qquad
 \kappa=w_-/w_+,\qquad L_W=w_+/w_-.
\]
For $W=\operatorname{diag}(\widehat\Sigma)$ and
$G=W^{-1/2}\widehat\Sigma W^{-1/2}$, the event $\mathcal E_X$ satisfies
\begin{equation}
\label{eq:supp_fdlasso_sparse_spectra}
 w_-\le W_{jj}\le w_+\quad(1\le j\le p),
 \qquad
 \kappa I_{|J|}\preceq G_{JJ}\preceq L_W I_{|J|}
 \quad(|J|\le q).
\end{equation}
For standardized covariates with $\Sigma_{jj}=1$ for all $j$, any
fixed $A>2\sqrt2\sigma_\varepsilon$ suffices. All constants are
independent of $n,p,s,D$ and the iteration budget $K_1$. In this
standardized case, the probability constants may depend on the fixed
positive gap $A^2/8-\sigma_\varepsilon^2$.
\end{lemma}

\begin{pf}[Proof of Lemma~\ref{lem:supp_fdlasso_event}]
For each deterministic unit vector $v$, Assumption~1.b implies
that $(x_i^\top v)^2-\mathbb E(x_i^\top v)^2$ are independent,
centered sub-exponential variables with uniformly bounded scale.
Their Bernstein bound gives
\[
 P\{|v^\top(\widehat\Sigma-\Sigma)v|>t\}
 \le 2\exp\{-c n\min(t^2,t)\},\qquad t>0,
\]
after absorbing the fixed model constants into $c$.
For a fixed set $J$ of size $q$, take a $1/4$-net of its Euclidean
unit sphere with at most $9^q$ points. For a symmetric matrix $M$,
approximating a unit vector by a net point shows that
\[
 \|M\|_{\rm op}\le
 2\max_{v\text{ in the net}}|v^\top Mv|.
\]
Indeed, the two resulting bilinear error terms are bounded in sum
by $\|M\|_{\rm op}/2$. A union bound over the nets and the
$\binom pq$ supports, with $t=\delta_0/2$, therefore yields
\[
 P\left\{
 \max_{|J|\le q}\|(\widehat\Sigma-\Sigma)_{JJ}\|_{\rm op}
 >\delta_0\right\}
 \le 2\exp\{Cq\log(ep)-cn\}.
\]
It is enough to consider supports of size $q$, since every smaller
support is contained in one of them. Also,
$q\log(ep)\le Cc_m n$, including the case $m=p$.
Choosing $c_m$ sufficiently small makes the last probability at
most $2e^{-c'n}$. Since $\log p=o(n)$, this is bounded by
$Cp^{-c}$ for all sufficiently large $n$.

The entrywise tail assumption and another union bound give
\[
 P\left\{\max_{i,j}|X_{ij}|>C_x\sqrt{\log(np)}\right\}
 \le 2np\exp\{-C_x^2\log(np)/D_1^2\}
 \le Cp^{-c}
\]
for sufficiently large fixed $C_x$.
On the sparse covariance event, every principal submatrix of
$\widehat\Sigma$ of size at most $q$ has eigenvalues between
$w_-$ and $w_+$. Its diagonal entries satisfy the same bounds,
so diagonal rescaling proves
\eqref{eq:supp_fdlasso_sparse_spectra}.

We next establish the score bound by conditioning on the noise while
retaining the variance in the leading constant. Write
$v=\max_j\Sigma_{jj}$. Choose a fixed $\xi>0$ such that
\[
 V:=v\sigma_\varepsilon^2+\xi<A^2/8.
\]
Such a choice is possible uniformly over the model class for
sufficiently large fixed $A$, since $v\le C_\Sigma$ and
$\sigma_\varepsilon^2\le C_\varepsilon$. When $v=1$, it is possible
for any fixed $A>2\sqrt2\sigma_\varepsilon$, with a fixed positive
gap as stated in the lemma.

The common sub-Gaussian envelope implies, uniformly over $i,j$,
\[
 \log\mathbb E e^{uX_{ij}}\le Ku^2,\qquad u\in\mathbb R,
\]
for a fixed $K>0$. Moreover, for each fixed $a>0$, there is a
fixed $u_0>0$ such that
\[
 \log\mathbb E e^{uX_{ij}}\le\frac{v+a}{2}u^2,
 \qquad |u|\le u_0.
\]
Indeed, centering and the common tail bound give the uniform expansion
$\mathbb E e^{uX_{ij}}=1+\Sigma_{jj}u^2/2+O(|u|^3)$ near zero,
which yields the second inequality by reducing $u_0$.
Choose sufficiently small fixed $a,b,d>0$ so that
\[
 (v+a)(\sigma_\varepsilon^2+b)+2Kd\le V.
\]
By the common sub-exponential noise envelope, a sufficiently large
fixed $T$ satisfies
\[
 \sup_i\mathbb E\!\left[
 \varepsilon_i^2\mathbf 1\{|\varepsilon_i|>T\}\right]\le d/2.
\]
There is a common noise event $\mathcal H$ on which
\[
 \sum_{i=1}^n\varepsilon_i^2\le n(\sigma_\varepsilon^2+b),
 \qquad
 \sum_{i=1}^n\varepsilon_i^2\mathbf 1\{|\varepsilon_i|>T\}
 \le nd,
\]
and $P(\mathcal H^c)\le C\exp(-cn^{1/3})$.
To verify this probability bound, truncate both sums at
$|\varepsilon_i|\le n^{1/3}$. The probability of any truncation
is at most $2n\exp(-n^{1/3}/D_2)$. Each truncated summand is bounded
by $n^{2/3}$ and has uniformly bounded variance by the common fourth
noise moment. The two expected sums are at most
$n\sigma_\varepsilon^2$ and $nd/2$, respectively. Bernstein's
inequality at deviations $nb$ and $nd/2$ therefore bounds both
failure probabilities by $C\exp(-cn^{1/3})$.

Conditional on $\varepsilon\in\mathcal H$, the rows of $X$ remain
independent and centered. Splitting the sum at the fixed threshold
$T$ gives, for $|t|T\le u_0$,
\begin{align*}
 \log\mathbb E\!\left[e^{tX_j^\top\varepsilon}
                  \mid\varepsilon\right]
 &\le\frac{v+a}{2}t^2
       \sum_{i:|\varepsilon_i|\le T}\varepsilon_i^2
       +Kt^2\sum_{i:|\varepsilon_i|>T}\varepsilon_i^2\\
 &\le\frac{nVt^2}{2}.
\end{align*}
Take $t=\lambda/(2V)$. Since $\log p=o(n)$, this choice satisfies
$tT\le u_0$ for all sufficiently large $n$. Applying the Chernoff
bound to both tails and taking a union bound over the coordinates
on this same noise event yields
\[
 P\{\|X^\top\varepsilon/n\|_\infty>\lambda/2
       \mid\varepsilon\}
 \le 2p\exp\!\left(-\frac{n\lambda^2}{8V}\right)
 =2p^{\,1-A^2/(8V)}.
\]
Because $A^2/(8V)>1$, adding $P(\mathcal H^c)$ gives
\[
 P\{\|X^\top\varepsilon/n\|_\infty>\lambda/2\}
 \le Cp^{-c}+C\exp(-cn^{1/3}).
\]
Any prescribed fixed polynomial power of $p$ in this score bound
can instead be obtained by increasing $A$ using the common model
bounds. Combining the events proves the lemma. The displayed
probability bound is valid also for bounded $p$; in that case it is
not a claim that the score event has probability tending to one.
\end{pf}

\subsection{Lasso error bounds and support size}

On the common event $\mathcal E$, we next bound the estimation error and support size of the global lasso minimizer. We first derive the tolerance form of the restricted eigenvalue bound from sparse covariance control, so no separate restricted eigenvalue assumption is needed.

\begin{lemma}\label{lem:rsc_from_subgaussian}
On $\mathcal E_X$, for every $v\in\mathbb R^p$,
\begin{equation}\label{eq:REC condition}
 v^\top\widehat\Sigma v
 \ge\mu\|v\|_2^2-c_1\frac{\log p}{n}\|v\|_1^2,
\end{equation}
where $\mu,c_1>0$ are fixed. If $m<p$, the more direct bound
\begin{equation}\label{eq:supp_fdlasso_tolerance}
 v^\top\widehat\Sigma v
 \ge(c_\Sigma-2\delta_0)\|v\|_2^2
       -\frac{2\delta_0}{m}\|v\|_1^2
\end{equation}
holds. If $m=p$, the full lower spectral bound
$v^\top\widehat\Sigma v\ge w_-\|v\|_2^2$ holds.
\end{lemma}

\begin{pf}[Proof of Lemma~\ref{lem:rsc_from_subgaussian}]
For $m<p$, order the coordinates of $v$ by decreasing magnitude
and partition them into successive blocks $T_0,T_1,\ldots$ of
size $m$, except possibly the final block. For $a\ge1$,
$\|v_{T_a}\|_2\le\|v_{T_{a-1}}\|_1/\sqrt m$, and therefore
\[
 \sum_{a\ge0}\|v_{T_a}\|_2
 \le\|v\|_2+\frac{\|v\|_1}{\sqrt m}.
\]
The union of two blocks has size at most $\min(2m,p)$.
Consequently, the sparse covariance event bounds each bilinear
term by
\[
 |v_{T_a}^\top(\widehat\Sigma-\Sigma)v_{T_b}|
 \le\delta_0\|v_{T_a}\|_2\|v_{T_b}\|_2.
\]
Summing and using $(a+b)^2\le2a^2+2b^2$ yields
\[
 |v^\top(\widehat\Sigma-\Sigma)v|
 \le2\delta_0\|v\|_2^2+\frac{2\delta_0}{m}\|v\|_1^2,
\]
which proves \eqref{eq:supp_fdlasso_tolerance}.
For sufficiently large $n$, $m\ge c_mn/(2\log p)$ when $m<p$.
Thus \eqref{eq:REC condition} follows with
$\mu=c_\Sigma/2$ and, for example, $c_1=4\delta_0/c_m$.
If $m=p$, the full covariance bound implies the same conclusion.
\end{pf}

Combining the curvature and noise gradient bounds converts an objective gap into estimation and prediction error. We state this bound for approximate minimizers so that it applies both to finite FDLasso iterates and to data dependent penalties.

\begin{thm}\label{thm:estimator with computation error}
Work on $\mathcal E=\mathcal E_X\cap\mathcal E_g$, and suppose
$a_-\sqrt{\log p/n}\le\lambda\le a_+\sqrt{\log p/n}$ for fixed
$0<a_-\le a_+<\infty$, with $a_-$ satisfying the penalty condition
in Lemma~\ref{lem:supp_fdlasso_event}. If $b\in\mathbb R^p$ satisfies
$F_\lambda(b)-F_\lambda(\widehat\beta)\le\epsilon$ with
$0\le\epsilon\le\bar\epsilon$ for a fixed $\bar\epsilon<\infty$,
then, for all sufficiently large $n$,
\begin{align}
 \|b-\beta^*\|_2
 &\le C\sqrt s\lambda+C\sqrt\epsilon,
 \label{eq:supp_fdlasso_approx_l2}\\
 \|b-\beta^*\|_1
 &\le Cs\lambda+C\sqrt{s\epsilon}+2\epsilon/\lambda,
 \label{eq:supp_fdlasso_approx_l1}\\
 \frac1n\|X(b-\beta^*)\|_2^2
 &\le C(s\lambda^2+\epsilon).
 \label{eq:supp_fdlasso_approx_prediction}
\end{align}
The constants are uniform over the stated penalty interval and
over all $b$ satisfying the objective bound.
\end{thm}

\begin{pf}[Proof of Theorem~\ref{thm:estimator with computation error}]
Put $\Delta=b-\beta^*$ and $\mathcal I=\operatorname{supp}(\beta^*)$.
Since $F_\lambda(b)\le F_\lambda(\beta^*)+\epsilon$, expansion of
the squared loss and the score bound give
\begin{align*}
 \frac12\Delta^\top\widehat\Sigma\Delta
 &\le\Delta^\top X^\top\varepsilon/n
      +\lambda(\|\beta^*\|_1-\|b\|_1)+\epsilon\\
 &\le\frac{3\lambda}{2}\|\Delta_{\mathcal I}\|_1
       -\frac{\lambda}{2}\|\Delta_{\mathcal I^c}\|_1+\epsilon.
\end{align*}
In particular,
\begin{align}
 \|\Delta\|_1&\le4\sqrt s\|\Delta\|_2+2\epsilon/\lambda,
 \label{eq:supp_l1_cone_bound}\\
 \Delta^\top\widehat\Sigma\Delta
 &\le3\lambda\sqrt s\|\Delta\|_2+2\epsilon.
 \label{eq:supp_quadratic_upper}
\end{align}
Combining these inequalities with \eqref{eq:REC condition} gives
\[
 \mu\|\Delta\|_2^2
 \le3\lambda\sqrt s\|\Delta\|_2+2\epsilon
       +32c_1\frac{s\log p}{n}\|\Delta\|_2^2
       +8c_1\frac{\log p}{n}\frac{\epsilon^2}{\lambda^2}.
\]
The third term is absorbed into the left side because
$s\log p/n=o(1)$. The last term is at most $C\epsilon$ because
$\lambda\ge a_-\sqrt{\log p/n}$ and $\epsilon\le\bar\epsilon$.
Young's inequality now gives
$\|\Delta\|_2^2\le C(s\lambda^2+\epsilon)$, proving
\eqref{eq:supp_fdlasso_approx_l2}. Substitution into
\eqref{eq:supp_l1_cone_bound} proves
\eqref{eq:supp_fdlasso_approx_l1}. Finally,
\eqref{eq:supp_quadratic_upper} and
$\lambda\sqrt{s\epsilon}\le(s\lambda^2+\epsilon)/2$ prove
\eqref{eq:supp_fdlasso_approx_prediction}.
\end{pf}

Setting the optimization gap to zero recovers the standard lasso rates. We also bound the support size of $\widehat\beta$ so that the contraction proof can compare each sparse iterate with $\widehat\beta$ on a common coordinate set.

\begin{lemma}\label{lem:sparsity of lasso solution}
On $\mathcal E$, the global lasso solution is unique for all
sufficiently large $n$, and
\begin{equation}\label{eq:supp_fdlasso_lasso_rates}
 \|\widehat\beta-\beta^*\|_2\le C\sqrt s\lambda,\qquad
 \|\widehat\beta-\beta^*\|_1\le Cs\lambda,\qquad
 \frac1n\|X(\widehat\beta-\beta^*)\|_2^2\le Cs\lambda^2.
\end{equation}
Moreover, $t:=\|\widehat\beta\|_0\le C_{\mathrm{supp}}s$ for a
fixed $C_{\mathrm{supp}}$, and $\|\widehat\beta\|_W^2\le Cs$.
If $m<p$, then $t/m\to0$ on this event.
\end{lemma}

\begin{pf}[Proof of Lemma~\ref{lem:sparsity of lasso solution}]
If $s=0$, then $Y=\varepsilon$, and the score bound on
$\mathcal E$ gives, for every $b\ne0$,
\[
 F_\lambda(b)-F_\lambda(0)
 =\frac{\|Xb\|_2^2}{2n}-b^\top X^\top\varepsilon/n
       +\lambda\|b\|_1
 \ge\frac{\|Xb\|_2^2}{2n}+\frac\lambda2\|b\|_1>0.
\]
Thus the unique lasso solution is zero, and all assertions follow.
For the rest of this proof suppose $s\ge1$.
The bounds in \eqref{eq:supp_fdlasso_lasso_rates} follow by taking
$\epsilon=0$ in Theorem~\ref{thm:estimator with computation error}.
They hold for every global minimizer. Fix one such minimizer and
write $\Delta=\widehat\beta-\beta^*$. For any subset $J$ of its
support with $|J|\le m$, the lasso KKT equations give
\[
 |(\widehat\Sigma\Delta)_j|
 =|X_j^\top\varepsilon/n-\lambda\operatorname{sign}(\widehat\beta_j)|
 \ge\lambda/2,\qquad j\in J.
\]
By the sparse upper spectral bound,
\begin{align*}
 |J|\lambda^2/4
 &\le\|(\widehat\Sigma\Delta)_J\|_2^2\\
 &\le\lambda_{\max}(\widehat\Sigma_{JJ})
                 \Delta^\top\widehat\Sigma\Delta
 \le Cs\lambda^2.
\end{align*}
When $m<p$, $m/s\to\infty$ by the specified support budget and
$s\log p/n=o(1)$. If $t\ge m$, choosing $|J|=m$ contradicts the
preceding inequality for large $n$. Hence $t<m$, and taking
$J=\operatorname{supp}(\widehat\beta)$ gives $t\le C_{\mathrm{supp}}s$.
When $m=p$, the same choice of $J$ is directly allowed.

Any two global minimizers have the same fitted value; otherwise,
strict convexity of the squared loss in the fitted value and
convexity of the penalty give a smaller objective at their
midpoint. Their difference is supported on at most $\min(2m,p)$
coordinates, where the empirical covariance is positive definite.
Equality of the fitted values therefore implies equality of the
minimizers. Finally, boundedness of $\|\beta^*\|_\infty$,
\eqref{eq:supp_fdlasso_lasso_rates}, $\lambda=o(1)$ and the upper
bound on $W$ imply
\[
 \|\widehat\beta\|_W^2
 \le w_+\{\|\beta^*\|_2+\|\widehat\beta-\beta^*\|_2\}^2
 \le Cs.
\]
\end{pf}

\subsection{Contraction of the sparse iteration}

The support bound above lets us compare each iterate with the lasso minimizer on a coordinate set with controlled curvature. Let $H_m$ keep the $m$ entries of a vector with the largest magnitudes, breaking ties by global index. The following lemma bounds the truncation error of $H_m$ relative to any vector with smaller support.

\begin{lemma}\label{lem:supp_fdlasso_projection}
Suppose $x$ has $t<m$ nonzero coordinates, let $T$ be the set
retained by $H_m(z)$, and put $J=\operatorname{supp}(x)$. Then
\begin{equation*}
 \|H_m(z)-x\|_2
 \le\left(1+\sqrt{\frac{t}{m-t}}\right)
          \|(z-x)_{T\cup J}\|_2.
\end{equation*}
When $m=p$, $H_m$ is the identity and no factor is needed.
\end{lemma}

\begin{pf}[Proof of Lemma~\ref{lem:supp_fdlasso_projection}]
Every selected magnitude is at least every omitted magnitude.
Since $|T\setminus J|\ge m-t$ and $|J\setminus T|\le t$,
\[
 \|z_{J\setminus T}\|_2
 \le\sqrt{\frac{t}{m-t}}\|z_{T\setminus J}\|_2
 =\sqrt{\frac{t}{m-t}}\|(z-x)_{T\setminus J}\|_2.
\]
With zero padding outside the indicated sets,
$H_m(z)-x=(z-x)_{T\cup J}-z_{J\setminus T}$.
The triangle inequality proves the result, including ties and
zero entries.
\end{pf}

On $\mathcal E_X$, every principal submatrix of
$G=W^{-1/2}\widehat\Sigma W^{-1/2}$ with at most $\min(3m,p)$
coordinates has spectrum in $[\kappa,L_W]$. Choose fixed constants
\begin{equation}\label{eq:supp_fdlasso_safe_eta}
 L_W\le\eta_-\le\eta_k\le\eta_+<\infty,
 \qquad \rho=1-\frac{\kappa}{2\eta_+}\in(0,1).
\end{equation}
The constants $c',C'$ in Theorem 1 are chosen to give this safe
range. The sequence $\eta_k$ may depend on the data and preceding
iterates. By Lemma~\ref{lem:sparsity of lasso solution}, when
$m<p$, for all sufficiently large $n$,
\begin{equation}\label{eq:supp_fdlasso_support_ratio}
 m\ge\left(1+\frac{4\eta_+^2}{\kappa^2}\right)t.
\end{equation}
This follows from $s/m\to0$ and does not impose an additional
asymptotic sparsity condition.

Combining the projection and sparse spectral bounds yields the following lemma, which gives a uniform contraction factor valid for data dependent stabilizing parameters in the range \eqref{eq:supp_fdlasso_safe_eta}.

\begin{lemma}\label{lem:supp_fdlasso_contraction}
On $\mathcal E$, under \eqref{eq:supp_fdlasso_safe_eta}, the
iterates satisfy, simultaneously for all $k\ge0$,
\begin{equation}\label{eq:supp_fdlasso_contraction}
 \|\beta_{k+1}-\widehat\beta\|_W
 \le\rho\|\beta_k-\widehat\beta\|_W.
\end{equation}
\end{lemma}

\begin{pf}[Proof of Lemma~\ref{lem:supp_fdlasso_contraction}]
Put $u_k=W^{1/2}\beta_k$, $\widehat u=W^{1/2}\widehat\beta$,
and $Z=XW^{-1/2}$. In these coordinates the full proposal is
\[
 [P_k(u)]_j=\mathcal T\left(
 u_j+\frac{Z_j^\top(Y-Zu)}{n\eta_k},
 \frac{\lambda}{\eta_k\sqrt{\omega_j}}\right),
 \qquad u_{k+1}=H_m(P_k(u_k)).
\]
The lasso KKT equations imply $P_k(\widehat u)=\widehat u$ for
every $k$. Suppose first that $m<p$. Let $T$ be the selected set,
$J=T\cup\operatorname{supp}(\widehat u)$, and
$R=\operatorname{supp}(u_k)\cup J$. For $d=u_k-\widehat u$,
$d$ is supported on $R$ and $|R|\le2m+t\le3m$.
Coordinatewise nonexpansiveness of soft thresholding gives
\begin{align*}
 \|(P_k(u_k)-\widehat u)_J\|_2
 &\le\|\{(I-G/\eta_k)d\}_J\|_2\\
 &\le\|(I_R-G_{RR}/\eta_k)d_R\|_2
 \le(1-\kappa/\eta_k)\|d\|_2.
\end{align*}
The last bound uses the spectrum of $G_{RR}$ and $\eta_k\ge L_W$.
The covariance event is uniform over all these coordinate sets,
including the sets selected from the data at each iteration.
By \eqref{eq:supp_fdlasso_support_ratio},
$\alpha:=\sqrt{t/(m-t)}\le\kappa/(2\eta_+)\le\kappa/(2\eta_k)$.
Lemma~\ref{lem:supp_fdlasso_projection} therefore yields
\begin{align*}
 \|u_{k+1}-\widehat u\|_2
 &\le(1+\alpha)(1-\kappa/\eta_k)\|u_k-\widehat u\|_2\\
 &\le(1-\kappa/(2\eta_k))\|u_k-\widehat u\|_2
 \le\rho\|u_k-\widehat u\|_2.
\end{align*}
For $t=0$ take $\alpha=0$. When $m=p$, the projection is the
identity and the same argument applies with the full matrix $G$,
giving the factor $1-\kappa/\eta_k\le\rho$ directly.
\end{pf}

\subsection{Objective accuracy and proof of Theorem 1}

Norm contraction controls the distance to $\widehat\beta$. To obtain the statistical rates, we also bound the objective gap.
Define the sparse quadratic surrogate at iteration $k$ by
\[
 Q_k(z)=L(\beta_k)+\nabla L(\beta_k)^\top(z-\beta_k)
             +\frac{\eta_k}{2}\|z-\beta_k\|_W^2+\lambda\|z\|_1.
\]
Ranking coordinates by weighted magnitude coincides with ranking them by their coordinatewise decrease in $Q_k$. The following lemma records the resulting minimization and objective gap bounds.

\begin{lemma}\label{lem:supp_fdlasso_surrogate}
The update $\beta_{k+1}$ minimizes $Q_k(z)$ over $\|z\|_0\le m$.
On $\mathcal E$, it follows that
\begin{align}
 F(\beta_{k+1})&\le F(\beta_k),
 \label{eq:supp_fdlasso_descent}\\
 F(\beta_{k+1})-F(\widehat\beta)
 &\le\frac{\eta_+}{2}\|\beta_k-\widehat\beta\|_W^2.
 \label{eq:supp_fdlasso_gap}
\end{align}
\end{lemma}

\begin{pf}[Proof of Lemma~\ref{lem:supp_fdlasso_surrogate}]
Completing the square separates $Q_k$ into coordinate functions
\[
 q_j(z_j)=\frac{\eta_k\omega_j}{2}(z_j-a_j)^2+\lambda|z_j|,
 \qquad
 a_j=\beta_{k,j}-\frac{\nabla_jL(\beta_k)}{\eta_k\omega_j},
\]
up to a constant independent of $z$. Their unconstrained
minimizers are $b_{k,j}$ in \eqref{eq:closed form of h}, and
\[
 q_j(0)-q_j(b_{k,j})=\frac{\eta_k\omega_j}{2}b_{k,j}^2.
\]
Selecting the $m$ largest improvements is precisely the weighted
support restriction in \eqref{eq:supp_fdlasso_update}. Zero
improvements do not affect the minimization identity.

The difference $\beta_{k+1}-\beta_k$ has at most $\min(2m,p)$
nonzero coordinates. The sparse upper spectral bound and
$\eta_k\ge L_W$ imply $F(\beta_{k+1})\le Q_k(\beta_{k+1})$.
Since $\beta_k$ is feasible and $Q_k(\beta_k)=F(\beta_k)$,
comparison with $\beta_k$ proves \eqref{eq:supp_fdlasso_descent}.
The global lasso solution is feasible as well. Comparison with
$\widehat\beta$ and the quadratic expansion of $L$ give
\begin{align*}
 F(\beta_{k+1})-F(\widehat\beta)
 &\le Q_k(\widehat\beta)-F(\widehat\beta)\\
 &=\frac12(\beta_k-\widehat\beta)^\top
                  (\eta_kW-\widehat\Sigma)(\beta_k-\widehat\beta)\\
 &\le\frac{\eta_+}{2}\|\beta_k-\widehat\beta\|_W^2,
\end{align*}
where the last step uses positive semidefiniteness of
$\widehat\Sigma$. This proves \eqref{eq:supp_fdlasso_gap}.
\end{pf}

We now combine the contraction, the surrogate bound and the oracle
inequality to complete the proof of Theorem 1.

\begin{pf}[Proof of Theorem 1]
Choose $c_m$ sufficiently small for
Lemma~\ref{lem:supp_fdlasso_event}, the penalty multiplier
as permitted by that lemma, and the stabilizing
constants as in \eqref{eq:supp_fdlasso_safe_eta}. Work on the
single event $\mathcal E$, whose probability is at least
$1-Cp^{-c}-C\exp(-cn^{1/3})$. All subsequent conclusions are deterministic on this
event, so no union bound over iterations is needed.
When $s=0$, the preceding lemma gives $\widehat\beta=0$.
Since $\|X^\top\varepsilon/n\|_\infty\le\lambda/2$, every
soft thresholded proposal from zero is zero. Hence $\beta_k=0$
for all $k$, proving all the asserted bounds in this case.
It remains to consider $s\ge1$.
Lemma~\ref{lem:sparsity of lasso solution} gives uniqueness and
$\|\widehat\beta\|_W^2\le Cs$. Since $\beta_0=0$, iteration of
\eqref{eq:supp_fdlasso_contraction} yields
\[
 \|\beta_k-\widehat\beta\|_W\le\rho^k\|\widehat\beta\|_W.
\]
Combining this inequality with \eqref{eq:supp_fdlasso_gap} gives
\[
 0\le F(\beta_{k+1})-F(\widehat\beta)
 \le\frac{\eta_+}{2}\rho^{2k}\|\widehat\beta\|_W^2
 \le Cs\rho^{2k},
\]
as claimed.

Choose $C_1$ sufficiently large that
\[
 K_1\ge C_1\{1+\log(n/\log p)\}
 \quad\Longrightarrow\quad
 \rho^{2(K_1-1)}\le C\frac{\log p}{n}.
\]
The objective gap at $K_1$ is then at most $Cs\lambda^2=o(1)$.
Applying Theorem~\ref{thm:estimator with computation error} with
this gap proves
\[
 \|\beta_{K_1}-\beta^*\|_2\le C\sqrt s\lambda,\qquad
 \|\beta_{K_1}-\beta^*\|_1\le Cs\lambda,\qquad
 \frac1n\|X(\beta_{K_1}-\beta^*)\|_2^2\le Cs\lambda^2.
\]
These are the stated estimation rates and the prediction bound
used below. The argument allows $s$ to increase with $n$, since
the factor $s$ in the initial squared distance cancels with the
factor $s$ in the required objective precision. For another
$m$-sparse initialization, the same proof replaces
$\|\widehat\beta\|_W$ by $\|\beta_0-\widehat\beta\|_W$.

Finally, local candidate summaries and selected index messages use $\mathcal O(Dm)$ words, while aggregating and broadcasting the updated fitted contributions uses $\mathcal O(Dn)$ words. Because $m=\mathcal O(n)$, each iteration takes $\mathcal O(Dn)$ words and reaching the stated accuracy takes $\mathcal O(Dn\log n)$ words. Streaming the summaries through a list of the $m$ largest scores and accumulating fitted contributions in an $n$-vector uses $\mathcal O(n+m)=\mathcal O(n)$ server memory, whereas buffering all local messages at once uses $\mathcal O(Dn)$ memory. The design blocks and coefficient vectors remain on their local machines.
\end{pf}

\section{Scaled lasso calibration}
\label{sec:supp_scaled_lasso}

The estimation proof in Section~\ref{sec:supp_fdlasso} assumes a fixed penalty, whereas the calibration procedure updates the penalty using the current residual scale. We first extend the FDLasso bounds uniformly over a fixed penalty interval so they apply to every outer iterate simultaneously. Define
\[
\lambda_n=\sqrt{\frac{\log p}{n}},\qquad
\Lambda_n=[\underline c_\lambda\lambda_n,
             \overline c_\lambda\lambda_n],
\]
where $0<\underline c_\lambda<\overline c_\lambda<\infty$ are
fixed and $\underline c_\lambda$ is sufficiently large. For every
$\lambda\in\Lambda_n$, let $\hat\beta^{(k)}(\lambda)$ denote the
FDLasso iterate initialized at zero, with the support budget and the
stabilizing parameters specified in Theorem 1. Ties in the support
restriction are resolved by the global coordinate index.

The following lemma uses the same curvature and noise gradient event for every penalty in $\Lambda_n$, so selecting a penalty from earlier iterates incurs no extra failure probability.

\begin{lemma}
\label{lem:uniform_fdlasso_prediction}
Under the conditions of Theorem 1, there is a constant $C_1$ such that,
if
\[
K_1\ge C_1\left\{1+\log\left(\frac n{\log p}\right)\right\},
\]
then, with probability at least
$1-Cp^{-c}-C\exp(-cn^{1/3})$, simultaneously for all
$\lambda\in\Lambda_n$ and $k\ge K_1$,
\begin{align*}
\|\hat\beta^{(k)}(\lambda)-\beta^*\|_1
&\le Cs\lambda,\\
\|\hat\beta^{(k)}(\lambda)-\beta^*\|_2
&\le C\sqrt{s}\lambda,\\
\frac{\|X\{\hat\beta^{(k)}(\lambda)-\beta^*\}\|_2}{\sqrt n}
&\le C\sqrt{s}\lambda.
\end{align*}
Here $s=\|\beta^*\|_0$, and the constants are uniform over the fixed
multiplier interval.
\end{lemma}

\begin{pf}[Proof of Lemma~\ref{lem:uniform_fdlasso_prediction}]
Use the common covariance and noise-score event in the proof of
Theorem 1. The event depends on $X$ and $\varepsilon$, and does not
depend on the penalty. In particular, with
$g_n=X^\top\varepsilon/n$, the choice of
$\underline c_\lambda$ ensures
\[
\|g_n\|_\infty\le\frac{\underline c_\lambda\lambda_n}{2}
\le\frac\lambda2,\qquad \lambda\in\Lambda_n.
\]
The lasso oracle bounds, the support bound for its solution, and the
deterministic contraction argument therefore hold throughout
$\Lambda_n$ with the same constants. Let $F_\lambda$ and
$\hat\beta(\lambda)$ denote the corresponding objective and its
minimizer. The zero initialization and the bounded coordinates of
$\beta^*$ give
$\|\hat\beta(\lambda)\|_W^2\le Cs$ uniformly over this interval.
Consequently, the objective bound from the proof of Theorem 1 gives
\[
F_\lambda\{\hat\beta^{(k)}(\lambda)\}
       -F_\lambda\{\hat\beta(\lambda)\}
\le Cs\rho^{2(k-1)}
\le Cs\lambda_n^2\le Cs\lambda^2,\qquad k\ge K_1,
\]
after increasing $C_1$ if necessary. Applying
Theorem~\ref{thm:estimator with computation error} with this objective
gap proves all three assertions. If $s=0$, the same score event makes
the lasso solution and every zero-initialized FDLasso iterate equal to
zero, so the displayed bounds remain valid with their zero right sides.
All these conclusions are deterministic on the same event for every
$\lambda\in\Lambda_n$ and $k\ge K_1$. Hence no additional failure
probability is incurred by selecting penalties or iteration indices
using the data.
\end{pf}

These uniform bounds let us analyze the residual scale produced by each finite FDLasso fit. Specifically, let $\hat\beta^{\mathrm{pre}}$ be an FDLasso fit whose penalty and iteration budget satisfy Theorem 1, and set
\[
\hat\sigma^{(0)}
 =\frac{\|Y-X\hat\beta^{\mathrm{pre}}\|_2}{\sqrt n}.
\]
If this residual norm is zero, we set $\hat\sigma^{(0)}=1$; on the high probability events below, this fallback is not triggered for large $n$. The preliminary fit $\hat\beta^{\mathrm{pre}}$ can simply be the first stage estimate already computed for inference. For $r=0,1,\ldots$, define
\begin{align*}
\lambda^{(r)}&=\lambda_0\hat\sigma^{(r)},\qquad
\lambda_0=A_0\sqrt{\frac{\log p}{n}},\\
\hat\beta^{(r,K_1)}
&=\hat\beta^{(K_1)}\bigl(\lambda^{(r)}\bigr),\\
\hat\sigma^{(r+1)}
&=\frac{\|Y-X\hat\beta^{(r,K_1)}\|_2}{\sqrt n}.
\end{align*}
The multiplier $A_0$ is fixed across outer iterations, and each inner run uses the finite iteration budget $K_1$ above without requiring an exact lasso solution. Alternatively, one may initialize at a fixed constant $a>0$, in which case $A_0$ is chosen sufficiently large depending on $a$ and the model constants.

It remains to show that the residual updates keep all penalties inside $\Lambda_n$. The following proposition establishes this stability and shows that a single outer update already attains the accuracy needed for estimation and inference.

\begin{prop}
\label{prop:scaled_lasso_calibration}
Under the conditions of Lemma~\ref{lem:uniform_fdlasso_prediction},
set $L_n=\min\{\log p,n^{1/3}\}$.
For either of the two initializations above, $A_0$ and the fixed
multiplier interval can be chosen so that, with probability at least
$1-Cp^{-c}-C\exp(-cn^{1/3})$,
\begin{align}
\label{eq:supp_sigma_stability}
0<c_\sigma\le\hat\sigma^{(r)}\le C_\sigma<\infty,
\qquad r\ge0,
\end{align}
and
\begin{align}
\label{eq:supp_sigma_rate}
\sup_{r\ge1}|\hat\sigma^{(r)}-\sigma_\varepsilon|
\le C\left\{
\sqrt{\frac{L_n}{n}}+
\frac{L_n^2}{n}+\frac{s\log p}{n}
\right\}.
\end{align}
Moreover,
\[
\sup_{r\ge1}|\hat\sigma^{(r)}-\sigma_\varepsilon|
=O_p\left(n^{-1/2}+\frac{s\log p}{n}\right)=o_p(1).
\]
With the residual initialization, both bounds also include $r=0$.
All inner estimates satisfy the bounds of
Lemma~\ref{lem:uniform_fdlasso_prediction} on the same event.
For bounded $p$, their coefficient and prediction norm errors are
uniformly $O_p(n^{-1/2})$, including when $s=0$.
Thus the noise estimate may be taken at any measurable, almost surely finite index $\hat r\ge1$ without a deterministic upper bound. Similarly, the first stage estimate may be chosen separately among the initial and inner fits, without requiring the two outputs to be consecutive.

In particular, the pair $(\hat\beta^{(0,K_1)},\hat\sigma^{(1)})$
attains these statistical rates after a single outer update.
Thus a constant number of FDLasso runs suffices, including the
preliminary fit when residual initialization is used.
Under $s\log p=o(\sqrt n)$, the scale error is $O_p(n^{-1/2})$.
\end{prop}

\begin{pf}[Proof of Proposition~\ref{prop:scaled_lasso_calibration}]
We first control the empirical noise variance. Put
$V_i=\varepsilon_i^2-\sigma_\varepsilon^2$. The uniform
sub-exponential tail bound implies, for every integer $r\ge2$,
\[
E|V_i|^r\le K^r(r!)^2
\]
for a fixed $K$. Independence and centering remove from the expansion
of $E(\sum_iV_i)^{2q}$ all terms in which an index appears exactly
once. Grouping the remaining terms according to their number $a$ of
distinct indices gives, for every integer $q\ge1$,
\begin{align*}
E\left|\sum_{i=1}^nV_i\right|^{2q}
&\le K^{2q}(2q)!
 \sum_{a=1}^{\min(q,n)}\binom na
 \sum_{\substack{r_1+\cdots+r_a=2q\\r_1,\ldots,r_a\ge2}}
       \prod_{j=1}^a r_j!\\
&\le (CK)^{2q}q^{4q+2}
       \sum_{a=1}^q\frac{(n/q^2)^a}{a!}.
\end{align*}
For the second inequality, use
$\prod_jr_j!\le2^{a-1}(2q-2a+2)!$, the bound $2^{2q}$ on
the number of compositions, and $\binom na\le n^a/a!$.
If $n/q^2\le q$, the last sum is at most $e^q$; otherwise its
terms increase up to $a=q$, and it is at most
$q\{en/q^3\}^q$. Taking $2q$th roots in the two cases yields
\[
\left\|\frac1n\sum_{i=1}^nV_i\right\|_{2q}
\le C\left(\sqrt{\frac qn}+\frac{q^2}{n}\right).
\]
Choose $q$ to be a sufficiently large fixed multiple of
$L_n=\min\{\log p,n^{1/3}\}$, rounded up. Markov's inequality gives,
with probability at least $1-C\exp(-cL_n)$,
\begin{equation}
\label{eq:supp_noise_norm}
\left|\frac{\|\varepsilon\|_2^2}{n}
                   -\sigma_\varepsilon^2\right|
\le C\left\{\sqrt{\frac{L_n}{n}}
                   +\frac{L_n^2}{n}\right\}=:a_n.
\end{equation}
Since $\exp(-cL_n)\le p^{-c}+\exp(-cn^{1/3})$, this has the common
failure bound used above. The lower noise-variance bound implies the
same bound, up to a fixed constant, for
$|\|\varepsilon\|_2/\sqrt n-\sigma_\varepsilon|$.
Moreover, $L_n\le n^{1/3}$ gives $a_n=O(n^{-1/3})=o(1)$.

The initial fit satisfies the same uniform prediction bound as the
inner fits. Its residual scale therefore differs from
$\sigma_\varepsilon$ by at most $Ca_n+C\sqrt{s\log p/n}=o(1)$
on the common event. Choose a fixed interval
$I=[c_\sigma,C_\sigma]$ whose interior contains
$[\sqrt{c_\varepsilon},\sqrt{C_\varepsilon}]$, and also contains
$a$ when using the fixed initialization. The residual initialization
then lies in $I$ on that event for all sufficiently large $n$,
so no separate initialization hypothesis is needed.
Choose $A_0$ sufficiently large and the penalty interval sufficiently
wide that
\[
[A_0c_\sigma,A_0C_\sigma]
\subset[\underline c_\lambda,\overline c_\lambda],
\]
and also include the initial fit's fixed penalty multiplier in this
interval. Intersect the event in \eqref{eq:supp_noise_norm} with the
single event in Lemma~\ref{lem:uniform_fdlasso_prediction}.
Their intersection has probability at least
$1-Cp^{-c}-C\exp(-cn^{1/3})$.

If $\hat\sigma^{(r)}\in I$, then $\lambda^{(r)}\in\Lambda_n$.
The reverse triangle inequality and the uniform prediction bound give
\begin{align*}
|\hat\sigma^{(r+1)}-\sigma_\varepsilon|
&\le
\left|\frac{\|\varepsilon\|_2}{\sqrt n}
                     -\sigma_\varepsilon\right|
 +\frac{\|X\{\hat\beta^{(r,K_1)}-\beta^*\}\|_2}{\sqrt n}
\\
&\le Ca_n+CA_0C_\sigma\sqrt{\frac{s\log p}{n}}=o(1).
\end{align*}
The last bound does not depend on $r$ and is eventually smaller than
the fixed distance from
$[\sqrt{c_\varepsilon},\sqrt{C_\varepsilon}]$ to the boundary of $I$.
Thus every update maps $I$ into itself on this one event. Induction
over all nonnegative integers proves \eqref{eq:supp_sigma_stability}
without any union bound or prescribed outer horizon.

For the sharper rate, put
$\Delta_r=\hat\beta^{(r,K_1)}-\beta^*$. The exact identity
\begin{equation}
\label{eq:supp_scaled_residual_square}
(\hat\sigma^{(r+1)})^2-\sigma_\varepsilon^2
=\frac{\|\varepsilon\|_2^2}{n}-\sigma_\varepsilon^2
 -2\Delta_r^\top g_n+\frac{\|X\Delta_r\|_2^2}{n}
\end{equation}
and the uniform first-stage bounds imply
\[
|\Delta_r^\top g_n|\le Cs\frac{\log p}{n},
\qquad
\frac{\|X\Delta_r\|_2^2}{n}\le Cs\frac{\log p}{n},
\qquad r\ge0.
\]
These statements also hold for the initial fit. Division by
$\hat\sigma^{(r+1)}+\sigma_\varepsilon
\ge\sqrt{c_\varepsilon}$ proves \eqref{eq:supp_sigma_rate}.
When $p\to\infty$, the common events have probability tending to one.
The uniform fourth moment bound also gives
\[
E\left\{\frac1n\sum_{i=1}^nV_i\right\}^2\le\frac Cn.
\]
The same residual-square identity, uniformly over the entire
collection of fits, therefore proves the stated $O_p$ scale rate.

For bounded $p$, a single probability-order event replaces the
fixed-level noise-score event. Eventually $m=p$, the eigenvalues
of $\hat\Sigma=X^\top X/n$ are bounded away from zero and infinity
with probability tending to one, and
$\|g_n\|_\infty=O_p(n^{-1/2})$. Lasso optimality gives
\[
\hat\beta(\lambda)-\beta^*
=\hat\Sigma^{-1}\{g_n-\lambda u_\lambda\},
\qquad \|u_\lambda\|_\infty\le1,
\qquad \lambda\in\Lambda_n.
\]
Consequently, the coefficient and prediction-norm errors are uniformly
$O_p(n^{-1/2})$ over $\Lambda_n$. The full-support contraction and the
stated $K_1$ give the same uniform bounds for every inner iterate with
$k\ge K_1$. In particular, there is one random bound $Z_n=o_p(1)$
for the prediction-norm errors of all these fits and the initial fit.
On the event
\[
\left|\frac{\|\varepsilon\|_2}{\sqrt n}
                       -\sigma_\varepsilon\right|+Z_n
 <\operatorname{dist}
   ([\sqrt{c_\varepsilon},\sqrt{C_\varepsilon}],\partial I),
\]
which has probability tending to one, the same interval invariance
argument applies simultaneously to every outer update. The initial
residual lies in $I$ on this event; the fixed initialization lies there
by construction. Uniformly over all these fits, the last two terms in
\eqref{eq:supp_scaled_residual_square} are $O_p(n^{-1})$.
This proves the uniform scale rate also for bounded $p$ and $s=0$.

Taking $r=1$ in the uniform scale bound gives
$|\hat\sigma^{(1)}-\sigma_\varepsilon|
=O_p(n^{-1/2}+s\log p/n)$.
The first inner fit $\hat\beta^{(0,K_1)}$ satisfies the uniform
coefficient bounds in Lemma~\ref{lem:uniform_fdlasso_prediction}.
Hence one outer update, consisting of one FDLasso run with the stated
finite iteration budget and its residual-scale update, already
attains the claimed statistical precision. Residual initialization
uses at most one preliminary FDLasso fit, which can be the first-stage
estimate already available for inference. Finally,
$s\log p=o(\sqrt n)$ gives $s\log p/n=o(n^{-1/2})$ and therefore
the asserted $O_p(n^{-1/2})$ scale rate.

All rate bounds hold simultaneously for the initial fit, every inner
fit, and every indicated scale. They therefore survive arbitrary
measurable selections of finite indices, without a requirement that
the chosen first-stage estimate and scale be a neighboring pair.
Under the common coupling $Y_\beta=X\beta+\varepsilon$, the covariance,
noise-score, and noise-energy events do not depend on $\beta$.
The coefficient and sparsity bounds enter only through the common
model bounds used in Theorem 1. Hence the same argument is uniform
over the alternative class in Theorem 3, including its residual
initialization, without an additional initialization assumption.
\end{pf}

\section{Proofs for sample-dimensional debiasing and simultaneous testing}
\label{sec:supp_inference}

The preceding sections establish the first stage estimation and noise scale bounds. We now analyze the distributed scores and combine them with conditional Gaussian approximations to prove Theorems 2 and 3.

Write $A=X/\sqrt n$, $H=\log p$ and $\lambda=\lambda_{\mathrm{deb}}$.
Throughout this section $n,p\ge2$; replacing $H$ by $1+H$ changes
only fixed constants. For a target $j$, the score objective and its
gradient are
\begin{align}
 J_j(\theta)&=\frac12\|\theta\|_2^2+
       \frac1{2\gamma}\|\mathcal T(A^\top\theta-e_j,\lambda)\|_2^2,\\
\label{eq:supp_sum_score_gradient}
 \nabla J_j(\theta)&=\theta+
       \gamma^{-1}A\mathcal T(A^\top\theta-e_j,\lambda),
\end{align}
where $\mathcal T(\cdot,\lambda)$ is the soft thresholding map from Section~S1 applied coordinatewise and
$\gamma=\mu_{\mathrm{deb}}^{-1}=C_\mu^{-1}n^{-1/2}$, where
$C_\mu>0$ is fixed. The constants and sample size thresholds below
may depend on $C_\mu$. The exact dual, written as a minimization, is
\begin{equation*}
 D_j(b)=\frac12\|Ab\|_2^2-e_j^\top b+
                  \lambda\|b\|_1+\frac{\gamma}{2}\|b\|_2^2.
\end{equation*}
Both objectives have unique minimizers, denoted by
$\theta_j^\dagger$ and $b_j^\dagger$. The optimality conditions give
\begin{equation}
\label{eq:supp_score_dual_identity}
 \theta_j^\dagger=Ab_j^\dagger,\qquad
 \mathcal T(A^\top\theta_j^\dagger-e_j,\lambda)=-\gamma b_j^\dagger.
\end{equation}
Indeed, the second identity follows from the subgradient condition
for $D_j$, and it makes the gradient in
\eqref{eq:supp_sum_score_gradient} vanish at $Ab_j^\dagger$.
Algorithm~1 implements the proximal iteration
\begin{equation}
\label{eq:supp_sum_score_iteration}
 b_j^{(t+1)}
 =\mathcal T\{(1-\alpha\gamma)b_j^{(t)}
                    -\alpha(A^\top A b_j^{(t)}-e_j),\,\alpha\lambda\},
 \qquad \theta_j^{(t)}=Ab_j^{(t)},\qquad b_j^{(0)}=0.
\end{equation}
The parameters $\lambda,\gamma,\alpha$ remain fixed throughout the
iterations. We first establish the score bounds and then prove
the pointwise and simultaneous inference results.

\subsection{Properties of the exact score iteration}

Inference requires calibration, norm and entrywise bounds for the scores returned after finitely many iterations. We begin with a common design event supporting both optimization and row deletion arguments. For $1\le i\le n$, let $A^{(-i)}$ denote $A$ with row $i$ removed (retaining the normalization $\sqrt n$), and set $A^{(0)}=A$. The following lemma combines sparse spectral bounds with bounded comparison scores across $A$ and every $A^{(-i)}$, allowing the entrywise bound below to share the same constants and event.

\begin{lemma}
\label{lem:supp_score_design}
Under Assumption 1 of the main paper, there exist positive constants
$c_0,\kappa,h_0,B$ for which the following bounds hold. Set
$q_n=\min\{p,\lfloor c_0n/H\rfloor\}$. With probability tending
to one,
\begin{equation}
\label{eq:supp_score_sparse_spectrum}
 \kappa\|b\|_2^2\le\|\mathsf A b\|_2^2\le h_0\|b\|_2^2,
 \qquad \|b\|_0\le q_n,
\end{equation}
simultaneously for $\mathsf A=A,A^{(-1)},\ldots,A^{(-n)}$.
If $C_0\sqrt{H/n}\le\lambda_{\mathrm{deb}}\le1/2$ for a
sufficiently large fixed $C_0$, then, on an event with probability tending to one,
each such design and every $j\in G$ admit a vector $z_j(\mathsf A)$
satisfying
\begin{equation}
\label{eq:supp_score_comparator}
 \|\mathsf A^\top z_j(\mathsf A)-e_j\|_\infty
       \le\lambda_{\mathrm{deb}},
 \qquad \|z_j(\mathsf A)\|_2\le B.
\end{equation}
Both conclusions hold on a common event.
\end{lemma}

\begin{pf}[Proof of Lemma~\ref{lem:supp_score_design}]
For a fixed unit vector $b$, Assumption 1.b gives
$\|(x_i^\top b)^2\|_{\psi_1}\le C D_1^2$. Put
$\gamma_{\mathsf A}=1$ for the complete design and
$\gamma_{\mathsf A}=1-1/n$ for a deleted-row design. Then
$\mathbb E\|\mathsf A b\|_2^2=\gamma_{\mathsf A}b^\top\Sigma b$,
and Bernstein's inequality gives, for any $t>0$,
\[
 P\left\{\left|\|\mathsf A b\|_2^2
        -\gamma_{\mathsf A}b^\top\Sigma b\right|>t\right\}
 \le 2\exp\{-cn\min(t^2,t)\}.
\]
For each $J\subset\{1,\ldots,p\}$ with $|J|=q_n$, take a
$1/4$-net $\mathcal N_J$ of the unit sphere in $\mathbb R^J$
with $|\mathcal N_J|\le9^{q_n}$. If
$M_{\mathsf A,J}=\mathsf A_J^\top\mathsf A_J
-\gamma_{\mathsf A}\Sigma_{JJ}$, the net approximation gives
\[
 \|M_{\mathsf A,J}\|_{\mathrm{op}}
 \le 2\max_{b\in\mathcal N_J}|b^\top M_{\mathsf A,J}b|.
\]
Consequently, for the fixed choice $\delta_0=c_\Sigma/8$,
\begin{align*}
 &P\left\{\max_{\mathsf A}\max_{|J|=q_n}
          \|M_{\mathsf A,J}\|_{\mathrm{op}}>2\delta_0\right\}\\
 &\quad\le 2(n+1){p\choose q_n}9^{q_n}\exp(-c_{\delta_0}n)\\
 &\quad\le 2(n+1)\exp\{q_n(1+\log(p/q_n))
                         +q_n\log9-c_{\delta_0}n\}
 \le Cn\exp(-cn),
\end{align*}
where the last inequality follows by choosing $c_0$ sufficiently
small and using $q_nH\le c_0n$. Every smaller support can be
extended to one of size $q_n$. On the complementary event, for
$n\ge2$,
\[
 \frac{c_\Sigma}{4}\|b\|_2^2
 \le \|\mathsf A b\|_2^2
 \le \left(C_\Sigma+\frac{c_\Sigma}{4}\right)\|b\|_2^2,
 \qquad \|b\|_0\le q_n.
\]
This proves \eqref{eq:supp_score_sparse_spectrum}, including the
case $q_n=p$.

If $q_n=p$, choose
\[
 z_j(\mathsf A)=\mathsf A(\mathsf A^\top\mathsf A)^{-1}e_j.
\]
The residual in \eqref{eq:supp_score_comparator} is zero, and
\[
 \|z_j(\mathsf A)\|_2^2
 =e_j^\top(\mathsf A^\top\mathsf A)^{-1}e_j
 \le\kappa^{-1}.
\]
This case includes all bounded sequences of dimensions.

If $q_n<p$, then eventually $p>\sqrt n$; otherwise
$pH\le\sqrt n\{1+(\log n)/2\}=o(n)$ contradicts
$p>\lfloor c_0n/H\rfloor$. Put $\Omega=\Sigma^{-1}$ and choose
$z_j(\mathsf A)=\mathsf A\Omega e_j$. Since
$\|\Omega e_j\|_2\le c_\Sigma^{-1}$, Assumption 1.b gives
\[
 \|x_{ik}(x_i^\top\Omega e_j)\|_{\psi_1}
 \le C\|x_{ik}\|_{\psi_2}\|x_i^\top\Omega e_j\|_{\psi_2}
 \le C,
 \qquad
 \mathbb E\{x_{ik}(x_i^\top\Omega e_j)\}=\mathbf1\{k=j\}.
\]
The expectation of $\mathsf A^\top\mathsf A\Omega e_j$ is
$\gamma_{\mathsf A}e_j$, whose distance from $e_j$ is at most
$1/n$. Since $1/n\le\lambda_{\mathrm{deb}}/2$ eventually,
Bernstein's inequality and a union bound give
\begin{align*}
 &P\left\{\max_{\mathsf A,j}
   \|\mathsf A^\top\mathsf A\Omega e_j-e_j\|_\infty
       >\lambda_{\mathrm{deb}}\right\}\\
 &\quad\le P\left\{\max_{\mathsf A,j}
   \|\mathsf A^\top\mathsf A\Omega e_j
          -\gamma_{\mathsf A}e_j\|_\infty
       >\lambda_{\mathrm{deb}}/2\right\}\\
 &\quad\le Cnp^2\exp(-cn\lambda_{\mathrm{deb}}^2)
 \le Cp^{4-cC_0^2}=o(1),
\end{align*}
where the last line uses $n<p^2$ and a sufficiently large $C_0$.
Furthermore,
\[
 \mathbb E(x_i^\top\Omega e_j)^2=\Omega_{jj}
       \le c_\Sigma^{-1},\qquad
 \|(x_i^\top\Omega e_j)^2\|_{\psi_1}\le C.
\]
Another application of Bernstein's inequality therefore yields
\[
 P\left\{\max_{1\le j\le p}
      \frac1n\sum_{i=1}^n(x_i^\top\Omega e_j)^2
                       >c_\Sigma^{-1}+1\right\}
 \le 2p\exp(-cn)=o(1),
\]
because $H=o(n)$. Deleting a row cannot increase this sum, so
the same bound controls all the comparison norms. Taking
$B^2\ge\max\{\kappa^{-1},c_\Sigma^{-1}+1\}$ and intersecting
the preceding events proves \eqref{eq:supp_score_comparator}.
\end{pf}

With this design event in place, the following lemma controls the proximal iterations and establishes the calibration, variance upper bound, entrywise bound and nondegeneracy needed for inference.

\begin{lemma}
\label{lem:supp_score_properties}
Suppose Assumptions~1 and 3 hold. Let
$K_*=\lceil C_\theta\log n\rceil$, where $C_\theta$ is sufficiently
large. Uniformly over $j\in G$ and all $K\ge K_*$,
\begin{align}
\label{eq:supp_score_residual}
 \|A^\top\theta_j^{(K)}-e_j\|_\infty
 &\le \lambda+Cn^{-1/2},\\
\label{eq:supp_score_norm}
 \max_{j\in G}(\|\theta_j^{(K)}\|_2^2-\Omega_{jj})_+
 &=o_p(n^{-1/2}),\qquad p\to\infty,\\
\label{eq:supp_score_rows}
 \max_{j\in G}\|\theta_j^{(K)}\|_\infty
 &=O_p\left(\sqrt{\frac{\log(n|G|)}n}\right).
\end{align}
The first bound holds on an event of probability tending to one.
For bounded $p$, the right side of \eqref{eq:supp_score_norm} is
$O_p(n^{-1/2})$. Moreover, for a fixed $c>0$,
\[
 \mathbb{P}\left\{\inf_{K\ge K_*}\min_{j\in G}\|\theta_j^{(K)}\|_2\ge c\right\}\longrightarrow1.
\]
\end{lemma}

\begin{pf}[Proof of Lemma~\ref{lem:supp_score_properties}]
First, we establish sparsity and geometric convergence of the dual
iteration. Work on the common event in
Lemma~\ref{lem:supp_score_design}. All arguments in this paragraph
apply to the complete design and every deleted-row design, with the
same tuning parameters. We write $\mathsf A$ for any such design
and suppress its index and the target $j$ where convenient.
Comparison of the primal minimizer with the feasible vector in
\eqref{eq:supp_score_comparator} gives
$\|\theta^\dagger\|_2\le B$.
For all sufficiently large $n$, $\gamma\le1$.
Put $B_b=B/\sqrt\kappa$ and choose
$0<\alpha\le(h_0+1)^{-1}$. If $q_n<p$, let
$m=\lfloor q_n/3\rfloor$. A sufficiently large fixed $C_\lambda$
ensures, for all sufficiently large $n$,
\begin{equation}
\label{eq:supp_score_support_constants}
 m\lambda^2>h_0B^2,\qquad
 \alpha\lambda\sqrt m\ge 2B_b(1+\alpha h_0)+\alpha.
\end{equation}
These are constant requirements because
$m\lambda^2\to(c_0/3)C_\lambda^2$ along this branch.
If $b^\dagger$ had more than $m$ nonzero entries, one could choose
$m$ such entries, excluding $j$, in a set $I$. By
\eqref{eq:supp_score_dual_identity},
$|\mathsf A_k^\top\theta^\dagger|>\lambda$ for $k\in I$, whereas
\[
 m\lambda^2<\|\mathsf A_I^\top\theta^\dagger\|_2^2
       \le h_0\|\theta^\dagger\|_2^2\le h_0B^2.
\]
This contradicts \eqref{eq:supp_score_support_constants}.
Thus $\|b^\dagger\|_0\le m$ and, by the sparse lower spectral bound,
$\|b^\dagger\|_2\le B_b$.

Suppose now that $\|b^{(t)}\|_0\le m$ and
$\|b^{(t)}-b^\dagger\|_2\le B_b$, so $\|b^{(t)}\|_2\le2B_b$.
Write
$u^{(t)}=(1-\alpha\gamma)b^{(t)}
-\alpha\mathsf A^\top\mathsf A b^{(t)}+\alpha e_j$.
For any set $I$ of $m$ coordinates, the union of $I$ and the
current support has size at most $2m$. Since
$0\le1-\alpha\gamma\le1$, the sparse upper spectral bound gives
\[
 \|u_I^{(t)}\|_2
 \le(1+\alpha h_0)\|b^{(t)}\|_2+\alpha
 \le2B_b(1+\alpha h_0)+\alpha
 \le\alpha\lambda\sqrt m.
\]
If $\mathcal T(u^{(t)},\alpha\lambda)$ had at least $m$ nonzero entries,
choosing $I$ among them would contradict this inequality.
The new support is therefore at most $m$. Let $U$ be the union
of the supports of $b^{(t)},b^{(t+1)}$, and $b^\dagger$.
It has size at most $3m\le q_n$. The proximal fixed-point
identity for $b^\dagger$, nonexpansiveness of soft thresholding,
and the spectrum on $U$ yield
\begin{align*}
 \|b^{(t+1)}-b^\dagger\|_2
 &\le\left\|
 \left[I_U-\alpha\{\mathsf A_U^\top\mathsf A_U+\gamma I_U\}\right]
                  (b^{(t)}-b^\dagger)_U\right\|_2\\
 &\le(1-\alpha\kappa)\|b^{(t)}-b^\dagger\|_2.
\end{align*}
Here the first inequality is applied on the union of the two
output supports and then enlarged to $U$.
Starting from zero proves both the support bound and contraction
by induction. If $q_n=p$, the full spectral bounds instead give
$\|b^\dagger\|_2\le B_b$ and the same contraction directly,
without a support restriction. Consequently, in both cases, with
$\rho=1-\alpha\kappa\in(0,1)$,
\begin{equation}
\label{eq:supp_score_dual_contraction}
 \|b_j^{(t)}-b_j^\dagger\|_2\le B_b\rho^t,\qquad
 \|\theta_j^{(t)}-\theta_j^\dagger\|_2\le\sqrt{h_0}B_b\rho^t.
\end{equation}
These inequalities hold simultaneously for every $t\ge0$,
every target, and all the designs under consideration.
Choose $C_\theta$ so that $\rho^{K_*}\le n^{-2}$.

The contraction bound reduces the remaining claims to properties of
the optimizer, with a negligible optimization error at the stated
iteration budget.

Next, \eqref{eq:supp_score_dual_identity} and
$\|b_j^\dagger\|_2\le B_b$ imply
\[
 \|A^\top\theta_j^\dagger-e_j\|_\infty
 \le\lambda+\gamma B_b
 =\lambda+\frac{B_b}{C_\mu\sqrt n}.
\]
Each column of $A$ has norm at most $\sqrt{h_0}$. Adding the
optimization error from \eqref{eq:supp_score_dual_contraction}
proves \eqref{eq:supp_score_residual}. This also gives a lower norm bound without any precision $\ell_1$ condition. Indeed, uniformly over $j\in G$ and $K\ge K_*$,
\[
 1-\lambda-Cn^{-1/2}
 \le |A_j^\top\theta_j^{(K)}|
 \le \sqrt{h_0}\|\theta_j^{(K)}\|_2.
\]
Since $\lambda=o(1)$, the lower bound holds with $c=1/(2\sqrt{h_0})$ for all sufficiently large $n$ on the common design event.

Calibration has also established that the score norm stays away
from zero. We next use optimality to compare its squared norm with
the oracle variance.
For the variance upper bound, first suppose $p\to\infty$.
Put $\omega_j=\Omega e_j$, $z_j=A\omega_j$, and
$c_*=1/C_\Sigma$. Bernstein's inequality, applied to
$x_{ik}(x_i^\top\omega_j)$ and $(x_i^\top\omega_j)^2$, gives
\begin{equation}
\label{eq:supp_score_oracle_margin}
 \max_{j\in G}\|A^\top z_j-e_j\|_\infty\le\lambda/2,\qquad
 \max_{j\in G}|\|z_j\|_2^2-\Omega_{jj}|\le c_*\lambda/16
\end{equation}
with probability at least $1-Cp^{-c}$, for a sufficiently large
$C_\lambda$. The tail constants are uniform because
$\|\omega_j\|_2\le c_\Sigma^{-1}$, and there are at most $p^2$
products in the first maximum. Since $\lambda\le1/2$ eventually,
$\widetilde z_j=(1-\lambda/4)z_j$ satisfies
\[
 \|A^\top\widetilde z_j-e_j\|_\infty
 \le(1-\lambda/4)\lambda/2+\lambda/4
 \le3\lambda/4.
\]
Its hinge penalty is zero. By optimality of $\theta_j^\dagger$,
\begin{equation}
\label{eq:supp_score_optimizer_variance}
 \|\theta_j^\dagger\|_2^2
 \le\|\widetilde z_j\|_2^2
 \le(1-\lambda/4)^2(\Omega_{jj}+c_*\lambda/16)
 \le\Omega_{jj}-c_*\lambda/4.
\end{equation}
The squared-norm perturbation caused by
\eqref{eq:supp_score_dual_contraction} is at most $C n^{-2}$
for all $K\ge K_*$. This proves the one-sided bound
\eqref{eq:supp_score_norm}. If $p$ is bounded, write
$Q=A^\top A$. The dual optimality condition is
$Qb_j^\dagger-e_j+\lambda\xi_j+\gamma b_j^\dagger=0$,
where $\|\xi_j\|_\infty\le1$. Since $Q$ is well conditioned
with probability tending to one, $\lambda,\gamma=O(n^{-1/2})$
and $\|b_j^\dagger\|_2=O_p(1)$ give
$b_j^\dagger=Q^{-1}e_j+O_p(n^{-1/2})$.
Thus $\|\theta_j^\dagger\|_2^2=(Q^{-1})_{jj}
+O_p(n^{-1/2})=\Omega_{jj}+O_p(n^{-1/2})$.
Equation~\eqref{eq:supp_score_dual_contraction} transfers this
bound to all the stated iterates.

The preceding arguments control the total score norm; inference also
requires each observation to have a small weight. A deleted-row
comparison provides this control while retaining independence from
the omitted observation.
We obtain the row bound directly from the exact optimizer.
Let $b_j^{\dagger,(-i)}$ minimize the deleted-row dual, with
the same $\lambda,\gamma$ and normalization $\sqrt n$.
Embed $A^{(-i)}b_j^{\dagger,(-i)}$ in $\mathbb R^n$ by inserting
zero in position $i$, and denote this vector by $\phi_j^{(-i)}$.
The deleted-row optimality conditions give
\[
 \nabla J_j(\phi_j^{(-i)})
 =-\frac{x_i^\top b_j^{\dagger,(-i)}}{\sqrt n}\,e_i^{(n)},
\]
where $e_i^{(n)}$ is the $i$th standard basis vector of $\mathbb R^n$.
The objective $J_j$ is globally $1$-strongly convex, so
\begin{equation}
\label{eq:supp_score_loo_optimizer}
 |\theta_{j,i}^\dagger|
 \le\|\theta_j^\dagger-\phi_j^{(-i)}\|_2
 \le\|\nabla J_j(\phi_j^{(-i)})\|_2
 =\frac{|x_i^\top b_j^{\dagger,(-i)}|}{\sqrt n}.
\end{equation}
On the deleted-design good event,
$\|b_j^{\dagger,(-i)}\|_2\le B_b$. This event and the vector
$b_j^{\dagger,(-i)}$ are measurable with respect to $X_{-i}$.
Conditionally on $X_{-i}$, independence and the sub-Gaussian
assumption therefore give a tail bound $2\exp(-cn u^2)$ for the
last expression exceeding $u$. A union bound over $i$ and $j$,
followed by intersection with the common design event, proves
\[
 \max_{j\in G}\|\theta_j^\dagger\|_\infty
 =O_p\{\sqrt{\log(n|G|)/n}\}.
\]
Adding the uniform $Cn^{-2}$ optimization error proves
\eqref{eq:supp_score_rows}.

\end{pf}

For the inference proofs below, we collect the calibration, nondegeneracy and entrywise bounds in one display. Under Assumptions~1 and 3, Lemma~\ref{lem:supp_score_properties} implies that, uniformly over $K\ge K_*$ and $j\in G$,
\begin{equation}
\label{eq:supp_score_inference_bounds}
\begin{aligned}
 \|A^\top\theta_j^{(K)}-e_j\|_\infty
 &\le C\sqrt{H/n},\qquad
 c\le\|\theta_j^{(K)}\|_2\le C,\\
 \max_{j\in G}\|\theta_j^{(K)}\|_\infty
 &\le C\sqrt{\log(n|G|)/n}
\end{aligned}
\end{equation}
on an event with probability tending to one. The sharper bound in \eqref{eq:supp_score_norm} controls positive variance inflation relative to $\Omega_{jj}$, and the inference arguments below normalize directly by $\|\theta_j^{(K)}\|_2$. For a fixed target coordinate, the entrywise bound simplifies to $O_p(\sqrt{\log n/n})$.

\subsection{Gaussian approximation and anti-concentration}

The score bounds reduce simultaneous inference to the conditional
distribution of a maximum of weighted errors. We next state the
Gaussian approximation and anti-concentration results that control
this maximum and perturbations of its critical values.

The first lemma approximates the leading noise term conditional on
the design. It follows from Theorem~2.1 of
\citet{chernozhukov2022improved}.
\begin{lemma}[Conditional Gaussian approximation]
\label{lem:supp_gaussian_approximation}
Let $z_{ij}$ be measurable functions of $X$, with
$\sum_i z_{ij}^2=1$ for $1\le j\le m$, and put
$b_n=\max_{i,j}|z_{ij}|$. Suppose the errors satisfy Assumption
1.c and are independent of $X$. If
$\kappa_1,\ldots,\kappa_n$ are independent standard Gaussian
variables independent of the data, then, conditionally on $X$,
\begin{align}
\label{eq:supp_conditional_gaussian_approximation}
 &\sup_{t\in\mathbb R}\left|
 \mathbb{P}\left(\max_{j\le m}\left|\sum_i z_{ij}
             \varepsilon_i/\sigma_\varepsilon\right|\le t\mid X\right)
 -\mathbb{P}\left(\max_{j\le m}\left|\sum_i z_{ij}\kappa_i\right|
                  \le t\mid X\right)\right|\\
 &\hspace{35mm}\le C\{b_n^2\log^5(2nm)\}^{1/4}.\notag
\end{align}
The constant depends only on the uniform noise tail and variance
bounds.
\end{lemma}

\begin{pf}[Proof of Lemma~\ref{lem:supp_gaussian_approximation}]
Conditionally on $X$, define
$\xi_{ij}=\sqrt n z_{ij}\varepsilon_i/\sigma_\varepsilon$
and augment each vector $\xi_i$ by its negative, giving $2m$
coordinates. The augmented vectors are independent and centered.
For each coordinate, normalization and the uniform fourth-moment
bound give
\[
 \frac1n\sum_i E(\xi_{ij}^2\mid X)=1,\qquad
 \frac1n\sum_i E(\xi_{ij}^4\mid X)
 \le Cn\sum_i z_{ij}^4\le Cn b_n^2.
\]
Choose $B_n=C_0\sqrt n b_n$, where $C_0$ is a sufficiently large
fixed constant. Since $\sqrt n b_n\ge1$, we have $B_n\ge1$,
and the sub-exponential assumption gives
\[
 E\{\exp(|\xi_{ij}|/B_n)\mid X\}\le2.
\]
These bounds verify Conditions E and M of
\citet{chernozhukov2022improved}, including the upper bound
$CB_n^2$ on the average fourth moment. Apply the rectangle
form of their Theorem~2.1 to the augmented vectors. Its Gaussian
reference has coordinates $\sum_i z_{ij}\kappa_i$ and their
negatives, since the corresponding covariance entries are
$\sum_i z_{ij}z_{ik}$. Substituting $B_n^2/n=C_0^2b_n^2$
and dimension $2m$ proves
\eqref{eq:supp_conditional_gaussian_approximation}.
\end{pf}

To translate this approximation into test validity, we also bound the Gaussian probability near any critical value. The following lemma follows from Theorem~3(i) of \citet{chernozhukov2015comparison}.
\begin{lemma}[Gaussian anti-concentration]
\label{lem:supp_anti_concentration}
If $Z_1,\ldots,Z_m$ are centered jointly Gaussian variables with
unit marginal variances, then, for every $u>0$,
\[
 \sup_{t\in\mathbb R}
 \mathbb{P}\left(\left|\max_{j\le m}|Z_j|-t\right|\le u\right)
 \le Cu\sqrt{\log(em)}.
\]
This bound allows a singular covariance matrix.
\end{lemma}

\begin{pf}[Proof of Lemma~\ref{lem:supp_anti_concentration}]
Apply Theorem 3(i) of \citet{chernozhukov2015comparison} to
$(Z_1,-Z_1,\ldots,Z_m,-Z_m)$. Its expected maximum is at most
$\sqrt{2\log(2m)}$, which gives the stated bound. The result does
not require the augmented covariance matrix to be nonsingular.
\end{pf}

\subsection{Proof of Theorems 2 and 3 of the main paper}
\label{subsec:proof-Thm-2-3}

The score bounds and conditional approximations provide the remaining ingredients for inference. We first collect the first stage and noise scale rates shared by both proofs, and then establish pointwise normality and simultaneous testing in turn.

Write $\ell=\log(e|G|)$ and $J=\log(n|G|)$. Let $\bar\beta$
be the first stage output with its iteration budget as in
Theorem~1. For $p\to\infty$, that theorem and
Lemma~\ref{lem:uniform_fdlasso_prediction} give
\begin{equation}
\label{eq:supp_inference_first_stage_rates}
 \|\bar\beta-\beta^*\|_1=O_p(s\sqrt{H/n}),\qquad
 \frac{\|X(\bar\beta-\beta^*)\|_2^2}{n}=O_p(sH/n).
\end{equation}
For bounded $p$, we use the uniform probability order argument in the proof of Proposition~\ref{prop:scaled_lasso_calibration}. For $\hat\sigma=\|Y-X\bar\beta\|_2/\sqrt n$, the residual identity \eqref{eq:supp_scaled_residual_square} together with the fourth moment and noise score bounds in Section~\ref{sec:supp_scaled_lasso} implies
\begin{equation}
\label{eq:supp_inference_scale_rate}
 |\hat\sigma-\sigma_\varepsilon|
                         =O_p(n^{-1/2}+sH/n).
\end{equation}
For the calibration output, Proposition~\ref{prop:scaled_lasso_calibration} gives \eqref{eq:supp_inference_scale_rate} uniformly over $r\ge1$, and hence at any data dependent, almost surely finite index $\hat r\ge1$. The coefficient estimate $\bar\beta$ may be either the initial first stage output or any calibrated inner output, since the uniform bounds yield \eqref{eq:supp_inference_first_stage_rates} in either case. The coefficient and noise estimates need not come from consecutive outer iterations.

The sparsity condition in Theorem 3,
or the condition in Theorem 2 with $G=\{j\}$, gives
\begin{equation}\label{eq:supp_inference_bias_growth}
 \frac{sH\sqrt\ell}{\sqrt n}\longrightarrow0,
 \qquad
 \frac{sH}{\sqrt n}\longrightarrow0.
\end{equation}
For a bounded target set this reduces to $sH=o(\sqrt n)$. When $p$ is bounded, Section~\ref{sec:supp_scaled_lasso} directly gives the fixed-dimensional rates $\|\bar\beta-\beta^*\|_1=O_p(n^{-1/2})$ and $|\hat\sigma-\sigma_\varepsilon|=O_p(n^{-1/2})$. Applying these two regimes along subsequences covers a general dimension sequence.

With these common rates established, we prove Theorem 2 by separating the leading score noise from the estimation remainder. The entrywise bound yields a conditional central limit theorem, and noise scale consistency justifies studentization.

\begin{pf}[Proof of Theorem 2]
The three score bounds follow from
Lemma~\ref{lem:supp_score_properties} with $G=\{j\}$ and
$K_2\ge K_*$, including the stated distinction between diverging
and bounded dimensions in the variance bound. The score norm is
bounded away from zero by the same lemma. We combine these properties
with the noise conditions in Assumption~1.c and the sparsity condition
$s\log p=o(\sqrt n)$ in Theorem 2 to prove studentized normality.
Put $\theta_j=\theta_j^{(K_2)}$. The debiased
estimator satisfies
\begin{align}
\label{eq:supp_debias_decomposition}
 \sqrt n\{\hat\beta_j^{d,(K_1,K_2)}-\beta_j^*\}
                         &=\theta_j^\top\varepsilon+B_j,\\
\label{eq:supp_debias_remainder}
 B_j&=\sqrt n(A^\top\theta_j-e_j)^\top(\beta^*-\bar\beta).
\end{align}
The score calibration bound,
\eqref{eq:supp_inference_first_stage_rates}, and
\eqref{eq:supp_inference_bias_growth} give
$|B_j|=O_p(sH/\sqrt n)=o_p(1)$ when $p\to\infty$.
For bounded $p$, the fixed-dimensional rate gives
$|B_j|=O_p(n^{-1/2})$. Moreover,
\eqref{eq:supp_score_inference_bounds} gives
$\|\theta_j\|_2\ge c$ with probability tending to one and
\[
 \sum_i z_{ij}^2=1,\qquad
 b_n:=\max_i|z_{ij}|=o_p(1),\qquad
 z_{ij}=\theta_{j,i}/\|\theta_j\|_2.
\]
For each fixed $a>0$, the conditional Lindeberg sum is bounded by
\[
 \sup_i E\left[(\varepsilon_i/\sigma_\varepsilon)^2
       \mathbf1\{|\varepsilon_i/\sigma_\varepsilon|>a/b_n\}\right]
                         \longrightarrow_p0.
\]
The uniform sub-exponential tails and the positive lower noise
variance bound justify this convergence. Therefore
\[
 \sup_x\left|P\left\{\frac{\theta_j^\top\varepsilon}
              {\sigma_\varepsilon\|\theta_j\|_2}\le x
              \mid X\right\}-\Phi(x)\right|
                         \longrightarrow_p0.
\]
Write $W_j=\theta_j^\top\varepsilon/
(\sigma_\varepsilon\|\theta_j\|_2)$,
$R_j=B_j/(\sigma_\varepsilon\|\theta_j\|_2)$, and
$q_n=\hat\sigma/\sigma_\varepsilon$. Equations
\eqref{eq:supp_inference_scale_rate} and
\eqref{eq:supp_debias_remainder} imply
$|R_j|+|q_n-1|=o_p(1)$. Choose deterministic $a_n\downarrow0$
such that this sum exceeds $a_n$ with probability tending to
zero. Its conditional failure probability $r_n(X)$
also tends to zero in probability, by Markov's inequality.
On the complementary event, for $a_n<1/2$,
\[
 x-a_n(|x|+1)\le xq_n-R_j\le x+a_n(|x|+1).
\]
The resulting probability sandwich, together with
$\sup_x|\Phi\{x\pm a(|x|+1)\}-\Phi(x)|\le Ca$, proves
the stated conditional normality of $(W_j+R_j)/q_n$ given $X$.
\end{pf}

For simultaneous inference, the distributional approximation must hold uniformly across critical values. We combine Gaussian approximation with anti-concentration to establish uniform size control, and then use the same remainder and scale bounds to prove power.

\begin{pf}[Proof of Theorem 3]
Choose $C_\theta$ as in Lemma~\ref{lem:supp_score_properties}, so
that \eqref{eq:supp_score_inference_bounds} holds uniformly over $G$.
Put $\theta_j=\theta_j^{(K_2)}$,
$z_{ij}=\theta_{j,i}/\|\theta_j\|_2$, and
\[
 V_G=\max_{j\in G}\left|\sum_i z_{ij}
                              \varepsilon_i/\sigma_\varepsilon\right|,
 \qquad Z_G=\max_{j\in G}\left|\sum_i z_{ij}\kappa_i\right|.
\]
For unbounded $|G|$, \eqref{eq:supp_score_inference_bounds} gives
$b_n^2=\max_{i,j}|z_{ij}|^2=O_p(J/n)$.
Lemma~\ref{lem:supp_gaussian_approximation} and the condition
$J^6=o(n)$ therefore give
\begin{align*}
 \delta_n(X)&:=\sup_x|P(V_G\le x\mid X)-P(Z_G\le x\mid X)|\\
 &=O_p\{(J^6/n)^{1/4}\}\longrightarrow_p0.
\end{align*}
For bounded $|G|$, the assumptions of Theorem~2 suffice, as
$\max_{i,j}|z_{ij}|=o_p(1)$, so the conditional multivariate
Lindeberg theorem gives the same conclusion. If the covariance
matrices do not converge, apply this argument along convergent
subsequences; their unit diagonal and Gaussian anti-concentration
give uniform convergence of the distributions of their maxima.
The Gaussian covariance here is exactly that of the multiplier
statistic in the main paper.

Having identified the multiplier distribution for the leading
term, we next account for the first-stage bias under the null.
Under the null, \eqref{eq:supp_debias_decomposition} gives
\[
 |T_G/\sigma_\varepsilon-V_G|
 \le\max_{j\in G}\frac{|B_j|}
                       {\sigma_\varepsilon\|\theta_j\|_2}
       =o_p(\ell^{-1/2}).
\]
The last relation follows from \eqref{eq:supp_inference_bias_growth}
when $p\to\infty$. For bounded $p$, the fixed-dimensional rate
gives an $O_p(n^{-1/2})$ remainder and $\ell$ is bounded. Choose a
deterministic $a_n=o(\ell^{-1/2})$ for which the conditional
probability $r_{B,n}(X)$ of exceeding this bound tends
to zero in probability. Gaussian anti-concentration then gives
\begin{equation*}
 \Delta_n(X):=
 \sup_x|P(T_G/\sigma_\varepsilon\le x\mid X)
                       -P(Z_G\le x\mid X)|
 \le\delta_n(X)+r_{B,n}(X)
                              +Ca_n\sqrt\ell\longrightarrow_p0.
\end{equation*}
For studentization, \eqref{eq:supp_inference_scale_rate} gives
\begin{equation}
\label{eq:supp_simultaneous_scale}
 J|\hat\sigma/\sigma_\varepsilon-1|=o_p(1).
\end{equation}
Indeed, the sparsity condition in Theorem 3 gives $sH/\sqrt n=o(1)$, so
\[
 J\left(n^{-1/2}+\frac{sH}{n}\right)
 =\frac J{\sqrt n}\left(1+\frac{sH}{\sqrt n}\right)=o(1).
\]
Here $J/\sqrt n\to0$ follows from $J^6=o(n)$ for growing $G$, and from $J=O(\log n)$ for bounded $G$. The variance lower bound in Assumption~1.c then proves \eqref{eq:supp_simultaneous_scale}. Put $a_n'=(n|G|)^{-1}$.
For $\alpha\ge a_n'$, the Gaussian union bound yields
\[
 c_G(\alpha)\le\sqrt{2\log(2|G|/\alpha)}\le C\sqrt J.
\]
Choose $d_n\downarrow0$ so that the conditional probability
$r_{\sigma,n}(X)$ of
$J|\hat\sigma/\sigma_\varepsilon-1|>d_n$ tends to zero in
probability. On its complement, the threshold lies between
$(1-d_n/J)c_G(\alpha)$ and $(1+d_n/J)c_G(\alpha)$.
Conditional Gaussian continuity and
Lemma~\ref{lem:supp_anti_concentration} therefore imply
\begin{align*}
 &\sup_{\alpha\in[a_n',1)}
 \left|P\{T_G>\hat\sigma c_G(\alpha)\mid X\}-\alpha\right|\\
 &\qquad\le\Delta_n(X)
       +r_{\sigma,n}(X)+Cd_n\sqrt{\ell/J}
                                      \longrightarrow_p0.
\end{align*}
For $0<\alpha<a_n'$, monotonicity bounds the rejection
probability by that at $a_n'$, which is $a_n'+o_p(1)$.
This proves the uniform conditional size statement.

It remains to establish uniform power using the same bias and scale
controls.
For power, let $d=\delta'/\sqrt{C_3}$ and choose $j^*$ attaining
$\max_{j\in G}|\beta_j^*-\tilde\beta_j|$. On the uniform
score event $\max_j\|\theta_j\|_2^2\le C_3$, the alternative
condition implies
\[
 \frac{\sqrt n|\beta_{j^*}^*-\tilde\beta_{j^*}|}
      {\|\theta_{j^*}\|_2}
                   \ge(\sqrt2\sigma_\varepsilon+d)\sqrt\ell.
\]
For fixed $\alpha$ and $|G|\to\infty$,
$c_G(\alpha)/\sqrt\ell\le\sqrt2+o(1)$.
Use the common coupling $Y_\beta=X\beta+\varepsilon$ over
the stated alternative class. The first-stage bounds hold
uniformly on the same covariance and noise-score events.
For calibration, initialize with the residual of the corresponding
first-stage output as in Proposition~\ref{prop:scaled_lasso_calibration}.
The same events control these pilot residuals uniformly over the
alternative class; no additional initialization assumption is needed.
For $p\to\infty$, the residual-square identity gives
\[
 \sup_\beta|\hat\sigma_\beta^2-\sigma_\varepsilon^2|
 \le\left|\|\varepsilon\|_2^2/n-\sigma_\varepsilon^2\right|
                                     +CsH/n=o_p(1).
\]
The common-event argument in Proposition~\ref{prop:scaled_lasso_calibration}
preserves these bounds simultaneously over all outer iterations and
all alternatives, including at finite update indices selected using the data. For
bounded $p$, its uniform fixed-dimensional argument instead bounds
the residual correction by $O_p(n^{-1})$, and gives the same consistency.
The score event depends only on $X$. Hence there is a common event
$\mathcal E_n$ with probability tending to one on which,
uniformly over the alternatives,
\[
 \max_j|B_{j,\beta}|/\|\theta_j\|_2\le(d/4)\sqrt\ell,
 \qquad
 \hat\sigma_\beta c_G(\alpha)
           \le(\sqrt2\sigma_\varepsilon+d/4)\sqrt\ell.
\]
On this event the statistic exceeds its critical value by
at least
$d\sqrt\ell/2-|\theta_{j^*}^\top\varepsilon|/
\|\theta_{j^*}\|_2$. Conditional on $X$, the latter
noise term is centered and has variance
$\sigma_\varepsilon^2\le C_\varepsilon$. Thus Chebyshev's
inequality gives
\[
 \sup_{\beta\in\mathcal U_G(\sqrt{2C_3}\sigma_\varepsilon+\delta')}
 P\{T_{G,\beta}\le\hat\sigma_\beta c_G(\alpha)\mid X\}
 \le P(\mathcal E_n^c\mid X)
                           +4C_\varepsilon/(d^2\ell)\longrightarrow_p0.
\]
The first term tends to zero by Markov's inequality and the
second because $|G|\to\infty$, proving the uniform conditional
power statement. Throughout the size and power proof, the Gaussian
reference is the conditional law of the multiplier statistic formed
from the computed scores. These results rely only on their calibration, variance, nondegeneracy and entrywise bounds, without requiring any sparsity or $\ell_1$ condition on the precision matrix.
\end{pf}

\begingroup

\section{Proofs for minimax expected total bit communication complexity}
\label{sec:supp_minimax}

This section proves Theorems 4 and 5 under the communication model and statistical precision requirements of Section~3.3 of the main paper. For estimation, we first construct a finite-bit implementation of FDLasso and establish its variance guarantees. We then derive matching communication lower bounds via reductions to Gaussian inner product estimation and noise projection recovery, completing the proof of Theorem~4 in Section~\ref{subsec:proof-theorem4}. For score construction, we first establish the finite-bit communication upper bound and then derive the lower bound via noise recovery from a noisy sum of distributed Gaussian vectors, completing the proof of Theorem~5 in Section~\ref{subsec:proof-theorem5}.

\subsection{Finite-bit implementation of FDLasso}
\label{s4:estimation-upper}

We first specify the quantization and encoding rule shared by the
finite-bit estimation and score algorithms. For a dyadic
$\varepsilon\in(0,1/4)$, a base spacing $\zeta>0$ and
$z\in\zeta\mathbb Z^n$, put $a=\varepsilon\|z\|_2/\sqrt n$.
If $a<\zeta$, transmit $z$ exactly using the integer labels $z/\zeta$.
Otherwise choose the unique integer $k\ge0$ for which
$\ell=2^k\zeta$ satisfies $a/2<\ell\le a$. For an upload, write
$r_i=z_i/\ell-\lfloor z_i/\ell\rfloor$ and independently set
\[
 Q(z)_i=
 \begin{cases}
 \ell\lceil z_i/\ell\rceil,&\text{with probability }r_i,\\
 \ell\lfloor z_i/\ell\rfloor,&\text{with probability }1-r_i.
 \end{cases}
\]
The random bits are private to the sender and independent across
coordinates, machines and transmissions. We write $Q_d$ for this rule
at machine $d$. For a downlink, $Q_{\mathrm{down}}$ rounds each
coordinate to the nearest $\ell$-grid point, with a fixed tie rule.
In the exact transmission case, both rules return $z$.

A constant size header distinguishes zero, exact and quantized
transmissions. In the quantized case it also encodes $k+1$ by its binary
representation preceded by its bit length in unary. Each integer
coordinate label is encoded by a sign bit followed by its absolute
value in unary. The receiver knows $n$ and $\zeta$, so these labels
determine $Q(z)$ and the end of the message. The quantization scale
can be selected by squared integer comparisons. Since $\ell/\zeta$
is a power of two, the probabilities $r_i$ are dyadic and require only
finitely many private random bits.

For FDLasso, choose the fixed penalty multiplier $A$ and iteration
constant $C_K$ sufficiently large, $c_m$ and a dyadic
$\epsilon\in(0,1/4)$ sufficiently small, and a fixed $\eta$ satisfying
\eqref{eq:supp_fdlasso_safe_eta}. Set
\[
 \lambda=A\sqrt{\log p/n},\qquad
 m=\min\{p,\lfloor c_m n/\log p\rfloor\},\qquad
 d_n=n^{-8},\qquad K=\lceil C_K\log n\rceil,
\]
and use the preceding quantization rule with
\[
 \varepsilon=\epsilon,\qquad
 \zeta=h_0=2^{-\lceil12\log_2n+\log_2D\rceil},
 \qquad \frac{n^{-12}}{2D}<h_0\le\frac{n^{-12}}D.
\]
All these constants are common over the model class and partitions.
The algorithm does not use the true sparsity or support.
Here $\mathcal T$ is the soft thresholding map from Section~S1, and
all coordinate selections use its fixed global index tie rule.

With these choices, Algorithm~\ref{alg:supp-finite-fdlasso} gives the
finite-bit implementation of FDLasso by encoding increments of the local
fitted vectors and aggregating them sequentially at the server.

\begin{breakablealgorithm}{Finite-bit implementation of FDLasso}
\label{alg:supp-finite-fdlasso}
\begin{algorithmic}[1]
\setlength{\itemsep}{2pt}
\Require Local blocks $X_{\mathcal M_d}$, $d=1,\ldots,D$; public response $Y$;
the parameters $\lambda,m,\eta,\epsilon,h_0,d_n,K$ specified above.
\Ensure Coefficient blocks $T_{{\rm bit},\mathcal M_d}$ retained at their owners.
\If{$n<2$, $m=0$ or $\log_2\log_2(4np)>n$}
  \State Return zero coefficient blocks without communication and terminate.
\EndIf
\State Each machine computes $W_{jj}=\|X_j\|_2^2/n$ and
$Z_j=X_j/\sqrt{W_{jj}}$ when $W_{jj}>0$; otherwise set $Z_j=0$.
\State Initialize $w_{d,0}=0$ and $\widehat f_{d,0}=0$ locally;
set $F_0=G_0=0$ at the server and $G_0=0$ at all machines.
\For{$t=0,\ldots,K-1$}
  \State Each machine computes, for its coordinates with $W_{jj}>0$,
  \[
  \begin{aligned}
   v_{t,j}&=\mathcal T\left(
   w_{t,j}+\frac{Z_j^\top(Y-G_t)}{n\eta},
   \frac{\lambda}{\eta\sqrt{W_{jj}}}\right),\\
   \bar v_{t,j}&=\operatorname{clip}_{[-n^2,n^2]}
         \{\operatorname{round}_{d_n}(v_{t,j})\}.
  \end{aligned}
  \]
  \State Set $v_{t,j}=\bar v_{t,j}=0$ when $W_{jj}=0$.
  \State In the fixed public machine order, each machine sends its largest
  $\min(m,|\mathcal M_d|)$ values of $|\bar v_{t,j}|$ and their indices;
  the server retains only the largest $m$ entries received so far.
  \State The server returns the selected indices to their owners.
  \State Each machine sets $w_{t+1,j}=\bar v_{t,j}$ on the selected coordinates
  and zero elsewhere; complete these updates before any fitted-vector upload.
  \State Set $F_{t+1}\leftarrow F_t$ at the server.
  \For{$d=1,\ldots,D$ in the fixed public order}
    \State Machine $d$ computes
    $f^0_{d,t+1}=\operatorname{round}_{h_0}(Z_dw_{d,t+1})$,
    $z_{d,t+1}=f^0_{d,t+1}-\widehat f_{d,t}$ and
    $\Delta_{d,t+1}=Q_d(z_{d,t+1})$ using fresh private bits.
    \State Machine $d$ sends the encoding of $\Delta_{d,t+1}$ and sets
    $\widehat f_{d,t+1}=\widehat f_{d,t}+\Delta_{d,t+1}$;
    the server decodes and adds $\Delta_{d,t+1}$ to $F_{t+1}$.
  \EndFor
  \State The server encodes
  $\Delta_{0,t+1}=Q_{\mathrm{down}}(F_{t+1}-G_t)$
  and sends a copy to each machine.
  \State The server and every machine set $G_{t+1}=G_t+\Delta_{0,t+1}$.
\EndFor
\State Each owner returns, for its coordinates,
\begin{equation}
\label{s4:terminal-estimate}
 T_{{\rm bit},j}=
 \begin{cases}
 \operatorname{round}_{n^{-8}}\!\left[
 \operatorname{clip}_{[-n^2,n^2]}
 \left(w_{K,j}/\sqrt{W_{jj}}\right)\right],&W_{jj}>0,\\
 0,&W_{jj}=0.
 \end{cases}
\end{equation}
\end{algorithmic}
\end{breakablealgorithm}

At iteration $t$, $\widehat f_{d,t}$ is stored only at machine $d$,
while the server maintains $F_t=\sum_d\widehat f_{d,t}$ and $G_t$.
The local coefficients satisfy $w=W^{1/2}\beta$, and
$\|Z_j\|_2=\sqrt n$ for every nonzero column. Local inner products and
normalization use the unrestricted local computation allowed by the
communication model. The final grid includes zero and both clipping
endpoints. Final clipping and rounding add no communication and
control moments when empirical column weights are small. The
dimension checks are eventually inactive on every admissible sequence. The following lemma verifies the error and encoding length properties of the quantization rule used in Algorithm~\ref{alg:supp-finite-fdlasso}.

\begin{lemma}[Relative error quantization and encoding]
\label{s4:relative-codec}
For every $z\in\zeta\mathbb Z^n$, the preceding quantization rule satisfies
\begin{equation}
 \|Q(z)-z\|_2\leq\varepsilon\|z\|_2
 \label{s4:relative-error}
\end{equation}
on every realization. The integer coordinate labels require at most
$C_\varepsilon n$ bits. The flag and scale exponent $k$ require an
additional $\mathcal O(\log(2+k))$ bits. The upload errors have conditional mean
zero and are independent across coordinates and machines, given the
vectors being transmitted. The downlink rule is deterministic, and
all reconstructed vectors remain on $\zeta\mathbb Z^n$.
\end{lemma}

\begin{pf}[Proof of Lemma~\ref{s4:relative-codec}]
In the exact-transmission case, $Q(z)=z$. Otherwise each coordinate
error has magnitude at most $\ell\le\varepsilon\|z\|_2/\sqrt n$,
which proves \eqref{s4:relative-error}. The upload probabilities give
$\mathbb E\{Q(z)_i\mid z\}=z_i$, and the specified independent private
bits give the asserted conditional independence.

Let $q$ be the integer label vector. In the exact-transmission case,
$\|q\|_2=\|z\|_2/\zeta<\sqrt n/\varepsilon$. In the quantized case,
$\ell>a/2$ and the coordinate error bound give
\[
 \|q\|_2=\|Q(z)\|_2/\ell
 \le\|z\|_2/\ell+\sqrt n
 \le(2/\varepsilon+1)\sqrt n.
\]
A sign bit and a unary magnitude code for each coordinate therefore
require at most
\[
 2n+\sum_i|q_i|
 \le2n+\sqrt n\|q\|_2\le C_\varepsilon n
\]
bits. Encoding $k+1$ as specified uses $O(\log(2+k))$ bits, and the
remaining header has constant length. The known number $n$ of
self-delimiting coordinate labels determines the end of the payload.
Finally, $\ell/\zeta$ is an integer, so every reconstructed coordinate
is in $\zeta\mathbb Z$. All stochastic-rounding probabilities are
dyadic, as noted in the construction, and no shared random seed is needed.
\end{pf}

For the analysis below, write $k=\|\beta^*\|_0$, $k_+=\max(1,k)$,
$u_+=k_+\log p/n$ and $\Omega=\Sigma^{-1}$. Resource bounds hold for
every input and private random tape; statistical statements hold along
the admissible model sequences. The following proposition establishes
the total communication bound and the approximation to the exact lasso.

\begin{prop}[Resource bound and approximation to the exact lasso]
\label{s4:finite-estimation-coupling}
For common sufficiently large $A,C_K$ and sufficiently small
$c_m,\epsilon>0$, Algorithm~\ref{alg:supp-finite-fdlasso} terminates on every
input and every private tape and satisfies
\[
 \sup_{X,Y,u}\ell_{\mathcal A_{\rm F}}
       ((X,Y,\mathcal M),u)\le CDn\log n.
\]
Its server uses $\mathcal O(n)$ words of $\mathcal O(\log(np))$ bits. For a measurable
choice $\widehat\beta$ of the exact lasso minimizer on all inputs,
\begin{equation}
\label{s4:finite-estimation-l2}
 \mathbb E\|T_{\rm bit}-\widehat\beta\|_2^2\le Cn^{-8}.
\end{equation}
The $\ell_2$ and $\ell_1$ error bounds of Section~3.3 of the
main paper hold jointly with the prescribed common failure probability
for all sufficiently large $n$.
\end{prop}

\begin{pf}[Proof of Proposition~\ref{s4:finite-estimation-coupling}]
We first count resources without using a statistical event. The
weighted state has at most $m\le Cn$ nonzeros, bounded by $n^2$, so
\[
 \|Z_dw_{d,t}\|_2\le\sqrt n\|w_{d,t}\|_1\le Cn^{7/2}.
\]
The relative-error bound \eqref{s4:relative-error} gives, on every realization,
\[
 \|\widehat f_{d,t+1}\|_2
 \le(1+\epsilon)\|f^0_{d,t+1}\|_2
                       +\epsilon\|\widehat f_{d,t}\|_2.
\]
Thus $\widehat f_{d,t}$ and $z_{d,t+1}$ are bounded by a fixed polynomial in
$n$, uniformly over all iterations. Each partial streamed aggregate
is bounded by $D$ times such a polynomial. The identical recursion for
the downlink bounds $G_t$. Every communicated state lies on
$h_0\mathbb Z^n$, so its scalar representation has $O(\log(np))$ bits.
The exponent specifying the quantization step size is $O(\log(np))$ and its
self-delimiting header has $O(\log\log(enp))$ bits. The public
dimension check bounds it by $O(n)$ on every executed instance;
on admissible sequences it is $O(\log n)$. The payload of each
upload and each recipient's copy of a downlink message has at most $C_\epsilon n$ bits.

A clipped proposal value has $O(\log n)$ bits and its index has
$O(\log p)$ bits. The local lists determine the exact global top-$m$
of the rounded proposals: an omitted local entry is preceded by at
least $m$ entries under the same ordering. The upload lists and the
selection announcements therefore cost
\begin{equation*}
 C Dm(\log n+\log p)\le CDn.
\end{equation*}
Indeed $m\log p\le c_m n$, while for $m\log n$ use $m\le p\le
\sqrt n$ if $p\le\sqrt n$ and $\log n\le2\log p$ otherwise.
List lengths are public on upload; the returned count for each \textcolor{black}{machine}
costs $O(\log(m+1))$ bits. Zero flags, quantization-step headers, count fields,
and fixed-schedule control fields contribute at most
$CD\{\log(m+1)+\log\log(enp)+1\}=O(Dn)$ per iteration. Routing and
iteration order are public, and no information is conveyed by timing.
Every one of the $D$ copies of the downlink is included. The server
needs a constant number of length-$n$ vectors, a streamed message and
an $m$-entry selection heap. A heap entry contains its value, coordinate
and owner indices, requiring $O(\log(np))$ bits. Selection announcements
can be made by scanning this heap in \textcolor{black}{machine} order, without a $D$-entry
table. Counters and norm accumulators also require $O(\log(np))$ bits. No
$D$ fitted-vector caches are stored at the server. The private rounding
probabilities are dyadic because the quantization step sizes are powers
of two times the base lattice spacing, and require finitely
many private bits; the receiver decodes their transmitted outcomes.
There is no shared seed. This proves the pathwise bit and memory bounds.

For accuracy, use the sparse covariance event of
Lemma~\ref{lem:supp_fdlasso_event}, and put
$w_*=W^{1/2}\widehat\beta$. On the additional score event
$\|X^\top\varepsilon/n\|_\infty\le\lambda/2$, Section~S1 gives
$|\operatorname{supp}(w_*)|\le Ck$, $\|w_*\|_2\le C\sqrt{k}$,
and uniqueness. If $m<p$, its support size divided by $m$ tends to
zero. The projection argument of
Lemma~\ref{lem:supp_fdlasso_projection} and the contraction argument
of Lemma~\ref{lem:supp_fdlasso_contraction}, applied to rounded
proposals, give
\begin{equation}
\label{s4:perturbed-estimation}
 E_{t+1}\le qE_t+C d_t+C\sqrt m\,n^{-8},
 \qquad E_t=\|w_t-w_*\|_2,\quad
 d_t=\|G_t-Zw_t\|_2/\sqrt n,
\end{equation}
for one fixed $q<1$. For completeness, if $S=\operatorname{supp}(w_*)$
has size $r<m$ and $J$ is the top-$m$ set of a proposal $v$, then
\[
 \|H_m(v)-w_*\|_2
 \le\left(1+\sqrt{\frac r{m-r}}\right)
                       \|(v-w_*)_{J\cup S}\|_2.
\]
This follows by comparing $v_{S\setminus J}$ with $v_{J\setminus S}$
and applying the triangle inequality. On the union of current,
selected and reference supports, the proposal map contracts by
$1-\kappa/\eta$, with $\eta$ chosen above the sparse upper eigenvalue.
The union has at most $3m$ coordinates. The fitted-vector perturbation
on such a set $U$ is bounded by
$\|Z_U^\top(G_t-Zw_t)/n\|_2\le C d_t$; hence no factor $\sqrt m$
multiplies $d_t$. The coefficient-rounding perturbation restricted to
the union is $O(\sqrt m\,n^{-8})$. When $m=p$, the projection is the
identity and the eigenvalue bounds for the full Gram matrix give the same inequality.

To control the fitted-vector reconstruction, define
\[
 a_{d,t}=\widehat f_{d,t}-f^0_{d,t},\quad
 A_t=\left(n^{-1}\sum_d\|a_{d,t}\|_2^2\right)^{1/2},\quad
 R_t=\left(n^{-1}\sum_d\|z_{d,t+1}\|_2^2\right)^{1/2}.
\]
Disjoint coefficient blocks and the upper sparse eigenvalue bound imply
\begin{equation*}
 R_t\le C(E_t+E_{t+1})+A_t+C\sqrt D\,h_0.
\end{equation*}
Indeed,
\[
 z_{d,t+1}=f^0_{d,t+1}-f^0_{d,t}-a_{d,t}.
\]
Apply Minkowski's inequality to the
direct sum over \textcolor{black}{machines}. The squared block fitted increments sum to
at most $Cn\|w_{t+1}-w_t\|_2^2$ on the sparse event. This is the
step that avoids a factor $\sqrt D$ in front of $E_t+E_{t+1}$.

Condition on the actual data, previous messages, and completed current
selection. The current upload errors are centered and independent over
\textcolor{black}{machines} and coordinates. Let $\ell_{d,t+1}$ be the
quantization step size, set to zero for an exact transmission. Then
\[
 \sum_d\ell_{d,t+1}^2\le\epsilon^2 R_t^2.
\]
Hoeffding's inequality makes each aggregate error coordinate
sub-Gaussian with this variance proxy. The coordinates are independent
under this conditioning, so the exponential moment bound for their
squares gives
\[
 \left\|\sum_da_{d,t+1}\right\|_2/\sqrt n
        \le C\epsilon R_t
\]
except with conditional probability $2e^{-cn}$. Exact transmissions
have zero error. The pathwise local relative bound also gives
$A_{t+1}\le\epsilon R_t$. Rounding to $h_0\mathbb Z^n$ contributes at most
$D h_0$ to the normalized aggregate error. The downlink is rounded
after the actual uploads, and its deterministic relative bound yields
\begin{align}
 A_{t+1}&\le C\epsilon(E_t+E_{t+1})+\epsilon A_t
                         +C\epsilon\sqrt D\,h_0,\nonumber\\
 d_{t+1}&\le C\epsilon(E_t+E_{t+1})+C\epsilon A_t
                         +\epsilon d_t+CDh_0.
 \label{s4:reconstruction-recurrence}
\end{align}
No independence between upload and downlink errors is used. Choose
$q<\rho<1$, then fixed positive weights $a,b$, and finally a sufficiently
small fixed $\epsilon$. Equations
\eqref{s4:perturbed-estimation}--\eqref{s4:reconstruction-recurrence}
imply
\begin{equation}
\label{s4:joint-estimation-contraction}
 E_{t+1}+a d_{t+1}+b A_{t+1}
 \le\rho(E_t+a d_t+b A_t)
                  +C(\sqrt m\,n^{-8}+Dh_0).
\end{equation}
One can first choose $a$ large enough to absorb the $C d_t$ term;
all other unwanted coefficients then tend to zero with $\epsilon$.
Initially $d_0=A_0=0$ and $E_0\le C\sqrt n$. The deterministic
error floor is $O(n^{-15/2}+n^{-12})$, so a common sufficiently
large $C_K$ gives $E_K\le Cn^{-4}$. A conditional union bound over
the prescribed iterations adds at most $C\log n\,e^{-cn}$ to the failure probability.

Clipping is inactive on this event. To see this without assuming a
bounded response, analyze the iteration before clipping and compare
each proposal with the exact fixed point $w_*$. The sparse operator
bound on the current and reference supports together with coordinate
$j$ gives
$|v_{t,j}|\le|w_{*,j}|+C(E_t+d_t)\le C\sqrt n$.
Induction using \eqref{s4:joint-estimation-contraction} therefore
identifies the unclipped and prescribed iterations. Since the weights
are bounded below, the final unweighted clipping is also inactive.
Final rounding contributes at most $\sqrt m\,n^{-8}$. Thus on this
joint good event
\begin{equation}
\label{s4:finite-estimation-good-error}
 \|T_{\rm bit}-\widehat\beta\|_2\le Cn^{-4},\quad
 \|T_{\rm bit}-\widehat\beta\|_1\le Cn^{-7/2},\quad
 \|X(T_{\rm bit}-\widehat\beta)\|_2/\sqrt n\le Cn^{-4}.
\end{equation}
The last two estimates use the sparse union of the output and lasso
supports. If $k=0$, the score event makes every proposal, cache and
output exactly zero; the null error requirements therefore also hold.
Lemma~\ref{lem:supp_fdlasso_event}, with a sufficiently large common
$A$, and \eqref{s4:finite-estimation-good-error} establish the required
$\ell_2$ and $\ell_1$ rates, together with the prediction rate, also for
bounded $p$ and the fixed failure probability.

We now bound the contribution of exceptional events to the mean squared error. For this purpose
use two dimension ranges, without changing the algorithm. If
$p\ge n^{1/16}$, conditional sub-Gaussianity given $\varepsilon$ gives
the score-event failure bound
\[
 C p^{-512}+C\exp(-c n^{1/3}).
\]
Indeed, truncate $\varepsilon_i$ at $n^{1/3}$ only for this probability
calculation. The truncation failure is at most
$2n\exp(-c n^{1/3})$; the truncated squares are bounded by $n^{2/3}$
and have uniformly bounded variance, so scalar Bernstein bounds their
sum exceeding $Cn$ by $C\exp(-c n^{1/3})$.
Conditionally on $\|\varepsilon\|_2^2\le Cn$, the scalar scores are
sub-Gaussian of scale $C/\sqrt n$. A sufficiently large fixed $A$
gives the stated polynomial power. The sparse eigenvalue event fails with
probability at most $Ce^{-cn}$, so the total failure probability, including rounding, is at most
$Cp^{-512}+C\exp(-c n^{1/3})+C\log n e^{-cn}$.
If $p<n^{1/16}$, then $m=p$ eventually. The eigenvalue bounds for the
full Gram matrix imply contraction for every response, without a score
event. On this eigenvalue event and
$\|\varepsilon\|_2^2\le Cn$, the KKT equations give
$\|w_*\|_2\le C\sqrt p$; the preceding reconstruction argument
therefore applies. In this case the failure probability is
stretched-exponentially small.

The final clipping and rounding in \eqref{s4:terminal-estimate} gives,
on every input and random tape,
$\|T_{\rm bit}\|_2^4\le m^2 n^8\le Cn^{10}$, with no factor $p$.
For any exact minimizer, comparison with zero gives
\[
 \lambda\|\widehat\beta\|_1\le\|Y\|_2^2/(2n).
\]
The model's eighth moments and $k\le n$ eventually imply
$\mathbb E\|\widehat\beta\|_2^4\le Cn^6$. Cauchy--Schwarz bounds
the contribution of the exceptional event to the mean squared discrepancy
by $Cn^5$ times the square root
of its probability. In the large-$p$ branch this is at most
$Cn^5n^{-16}+C\exp(-c n^{1/3})\le Cn^{-11}$; in the small-$p$
branch it is stretched-exponentially small. Combining with
\eqref{s4:finite-estimation-good-error} proves
\eqref{s4:finite-estimation-l2}. This calculation concerns statistical
accuracy averaged over data and private bits; only the resource bound
was claimed on every tape.
\end{pf}

\subsection{Variance guarantees and statistical precision}
\label{s4:lasso-positive-excess}

The finite-bit implementation above is already close to the exact lasso in mean square. To verify the selected coordinate variance requirement, we establish a stronger full covariance bound covering weak signals and every admissible sparsity. Specifically, we compare the empirical lasso with a surrogate estimator defined below using the population covariance and a Gaussian linear term, while keeping the original laws of the design and noise. This yields the covariance bound used in the proof of Theorem~4.

\begin{lemma}[Gaussian comparison on a deterministic coordinate set]
\label{s4:effective-score-coupling}
Let $b_0$ minimize
$\frac12(b-\beta^*)^\top\Sigma(b-\beta^*)+\lambda\|b\|_1$ and put
$e_0=b_0-\beta^*$. Let $T$ be a deterministic coordinate set containing
the supports of $\beta^*$ and $b_0$, with $d=|T|=o(n)$. Denote the
empirical lasso restricted to $T$ by $b_R$. Define
\[
 \xi_i=x_i\varepsilon_i-(x_ix_i^\top-\Sigma)e_0,
 \qquad \Gamma=n^{-1}\sum_i\mathbb E(\xi_i\xi_i^\top).
\]
Let $P_T$ embed $\mathbb R^d$ into the coordinates indexed by $T$.
For $q_{G,T}\sim N(0,\Gamma_{TT}/n)$, define
\[
 b_{GT}=P_T\argmin_{b\in\mathbb R^d}
 \left\{\frac12(b-\beta_T^*)^\top\Sigma_{TT}(b-\beta_T^*)
       -q_{G,T}^\top(b-\beta_T^*)+\lambda\|b\|_1\right\}.
\]
There is a coupling of $b_R$ and $b_{GT}$ such that
\begin{align}
 \sigma_\varepsilon^2\Sigma\preceq\Gamma
       &\preceq\sigma_\varepsilon^2\Sigma+C u_+I_p,
       \label{s4:effective-covariance}\\
 n\mathbb E\|b_R-b_{GT}\|_2^2
       &\le Cd^2/n+C e^{-cn},\qquad
 \mathbb E\|b_R-b_0\|_2^2\le Cd/n+C e^{-cn}.
       \label{s4:restricted-coupling}
\end{align}
Moreover,
\begin{equation}
\label{s4:restricted-gaussian-oracle}
 n\operatorname{Cov}(b_{GT})
 \preceq\sigma_\varepsilon^2P_T\Sigma_{TT}^{-1}P_T^\top
                                      +Cu_+P_TP_T^\top.
\end{equation}
The constants depend only on the fixed model constants in Assumption~1, including the positive lower bound on the noise variance.
\end{lemma}

\begin{pf}[Proof of Lemma~\ref{s4:effective-score-coupling}]
The population basic inequality gives
$\|e_0\|_2^2\le Ck\lambda^2\le Cu_+$ and
$\|\Sigma e_0\|_2^2\le Ck\lambda^2$.
Choose $z_0=-\Sigma e_0/\lambda\in\partial\|b_0\|_1$. The vectors
$\xi_i$ are independent and centered. The covariance between
$x_i\varepsilon_i$ and $(x_ix_i^\top-\Sigma)e_0$ is zero by independence
and the centered noise.
For every unit $v$, directional fourth-moment bounds give
$\operatorname{Var}\{v^\top(x_ix_i^\top-\Sigma)e_0\}
\le C\|e_0\|_2^2$, proving \eqref{s4:effective-covariance}.
All fixed directional moments of $\xi_i$ are bounded uniformly when
$u_+\le1$.

Write $C_T=\Sigma_{TT}$, $\widehat C_T=X_T^\top X_T/n$,
$a=\sqrt n\lambda$, $h_0'=\sqrt n b_{0,T}$ and
$Z_T=n^{-1/2}\sum_i\xi_{i,T}$. The function
\[
 \phi(v)=a\{\|h_0'+v\|_1-\|h_0'\|_1-z_{0,T}^\top v\}
\]
is convex and nonnegative, with $0\in\partial\phi(0)$. The normalized
empirical deviation $U=\sqrt n(b_{R,T}-b_{0,T})$ and the deterministic
map $V$ satisfy
\[
 \widehat C_TU-Z_T+\partial\phi(U)\ni0,\qquad
 V(z)=\argmin_v\{v^\top C_Tv/2-z^\top v+\phi(v)\}.
\]
In particular, $V(0)=0$ and $V$ is globally $c^{-1}$-Lipschitz.

Here is the dimension dependence of the Gaussian coupling explicitly.
Whiten $\xi_{i,T}$ by $\Gamma_{TT}^{-1/2}$ and call the resulting vector
$\zeta_i$. Its average covariance is $I_d$, individual covariance
operators are bounded, and
\[
 \sup_{\|v\|_2=1}\mathbb E|v^\top\zeta_i|^4\le C,
 \quad \mathbb E\|\zeta_i\|_2^4\le Cd^2,
 \quad \|\mathbb E\zeta_i\zeta_i^\top\|_{\rm HS}\le C\sqrt d.
\]
The matrix $M_i=\mathbb E[\zeta_i\zeta_i^\top\|\zeta_i\|_2^2]$
is positive semidefinite and, for unit $v$,
\[
 v^\top M_iv\le
 \{\mathbb E(v^\top\zeta_i)^4\}^{1/2}
 \{\mathbb E\|\zeta_i\|_2^4\}^{1/2}\le Cd.
\]
Thus $\|M_i\|_{\rm HS}\le Cd^{3/2}$. The $m=2$ case of
\citet[Theorem~11]{bonis2020stein}
applies to independent, not necessarily identically distributed,
centered vectors with average covariance $I_d$. Its moment quantities
satisfy $M(0)\le C\sqrt d$ and $M(2)\le Cd^{3/2}$ by the displayed
bounds. The three terms in that theorem are bounded, respectively, by
$Cd/\sqrt n$, $C\sqrt{d/n}$ and
$C\{M(0)M(2)/n\}^{1/2}\le Cd/\sqrt n$. After reversing the bounded
whitening transformation, it follows that
\begin{equation*}
 W_2\{\mathcal L(Z_T),N(0,\Gamma_{TT})\}\le Cd/\sqrt n.
\end{equation*}
Couple $Z_T$ with $Z_G\sim N(0,\Gamma_{TT})$ accordingly, extending
the coupling to the original data through the conditional law of
$Z_G$ given $Z_T$. Lipschitzness
gives $\mathbb E\|V(Z_T)-V(Z_G)\|_2^2\le Cd^2/n$. Direct fourth
moment expansion of the independent centered vectors $\xi_{i,T}$ gives
$\mathbb E\|Z_T\|_2^4\le Cd^2$, hence also
$\mathbb E\|V(Z_T)\|_2^4\le Cd^2$.

On $\lambda_{\min}(\widehat C_T)\ge c/2$, subtract the two optimality
conditions and use monotonicity to obtain
\[
 \|U-V(Z_T)\|_2
       \le C\|\widehat C_T-C_T\|_{\rm op}\|V(Z_T)\|_2.
\]
Sub-Gaussian covariance concentration on the fixed set $T$, integrated
over its tail, gives
$\mathbb E\|\widehat C_T-C_T\|_{\rm op}^4\le C(d/n)^2$ for
$d=o(n)$. Cauchy--Schwarz therefore bounds the squared discrepancy
by $Cd^2/n$, without assuming independence of the score and Gram
matrix. The event $\lambda_{\min}(\widehat C_T)<c/2$ has probability
at most $\exp(-cn+Cd)$. On that event,
the coercive bound $\lambda\|b_R\|_1\le\|Y\|_2^2/(2n)$ gives
polynomial fourth moments and bounds its contribution to the expectation by
$Ce^{-c'n}$. This proves the first part of
\eqref{s4:restricted-coupling} with
$b_{GT,T}=b_{0,T}+V(Z_G)/\sqrt n$. Comparing
$\frac12v^\top\widehat C_Tv-Z_T^\top v+\phi(v)$ at $v=U$ and $v=0$
on $\lambda_{\min}(\widehat C_T)\ge c/2$ yields
$\|U\|_2\le C\|Z_T\|_2$ and proves its separate centered risk bound.

The identity $\lambda z_{0,T}=-C_Te_{0,T}$ shows that
$b_{0,T}+V(Z_G)/\sqrt n$ solves the minimization problem defining
$b_{GT}$, with $q_{G,T}=Z_G/\sqrt n$. On each region where its active
set and signs are fixed, differentiation of the active KKT equations
shows that $J=DV(Z_G)$ is the inverse of the corresponding principal
submatrix of $C_T$, embedded into $\mathbb R^d$. Thus, almost everywhere,
\[
 0\preceq J\preceq C_T^{-1},\qquad
 JC_TJ^\top\preceq C_T^{-1},\qquad
 \|J\|_{\rm op}\le C.
\]
The map $V$ is globally Lipschitz, so the Gaussian Poincar\'e inequality
applies to each scalar function $a^\top V$, $a\in\mathbb R^d$.
Since $Z_G\sim N(0,\Gamma_{TT})$, it gives
\[
 \operatorname{Var}\{a^\top V(Z_G)\}
 \le\mathbb E\{a^\top J\Gamma_{TT}J^\top a\}.
\]
Consequently, \eqref{s4:effective-covariance} and the preceding bounds imply
\[
 \operatorname{Cov}\{V(Z_G)\}
 \preceq\mathbb E(J\Gamma_{TT}J^\top)
 \preceq\sigma_\varepsilon^2 C_T^{-1}+Cu_+I_d.
\]
Multiplying by $P_T$ and $P_T^\top$, and using
$b_{GT}=P_T\{b_{0,T}+V(Z_G)/\sqrt n\}$, proves
\eqref{s4:restricted-gaussian-oracle}.
\end{pf}

With the comparison on a deterministic coordinate set in hand, we next localize the full lasso sufficiently to transfer the Gaussian oracle covariance bound without introducing an ambient dimension factor.

\begin{prop}[Trace bounds for the lasso covariance]
\label{s4:ordinary-lasso-positive-excess}
Under Assumption 1, the ordinary lasso
with one sufficiently large fixed penalty multiplier satisfies
\begin{align}
 \operatorname{tr}\left[
   \{n\operatorname{Cov}(\widehat\beta)
                         -\sigma_\varepsilon^2\Omega\}_+\right]
       &\le C k_+ u_+^{1/3},\label{s4:ordinary-positive-trace}\\
 n\operatorname{tr}\operatorname{Cov}(\widehat\beta)
       &\le C k_+ .\label{s4:ordinary-total-trace}
\end{align}
These are unconditional covariance bounds under the original
sub-Gaussian design and sub-exponential noise assumptions.
\end{prop}

\begin{pf}[Proof of Proposition~\ref{s4:ordinary-lasso-positive-excess}]
We first record two dimension-free matrix facts. For symmetric matrices $M,E$,
\begin{equation}
\label{s4:positive-part-variational}
 \operatorname{tr}(M_+)=\sup_{0\preceq P\preceq I}\operatorname{tr}(PM),
 \qquad
 \operatorname{tr}\{(M+E)_+\}\le\operatorname{tr}(M_+)+\|E\|_*.
\end{equation}
Here $\|\cdot\|_*$ is the nuclear norm. If random vectors $U,V$ are
coupled, expanding their centered covariance difference gives
\begin{equation}
\label{s4:nuclear-covariance-transfer}
 \|n\operatorname{Cov}(U)-n\operatorname{Cov}(V)\|_*
 \le2\sqrt{\{n\operatorname{tr}\operatorname{Cov}(V)\}
                    \{n\mathbb E\|U-V\|_2^2\}}
       +n\mathbb E\|U-V\|_2^2.
\end{equation}
For the cross term, use that the nuclear norm of a rank-one matrix
$ab^\top$ is $\|a\|_2\|b\|_2$, then apply Cauchy--Schwarz. Centering
the discrepancy can only reduce its second moment. These facts do not
require simultaneous diagonalization and introduce no factor $p$.

Suppose first that $p\ge n^{1/6}$ and $k\ge1$, and put
$u=k\log p/n$. Let $b_0,e_0,\Gamma$ be as in
Lemma~\ref{s4:effective-score-coupling}. Let $q_G\sim N(0,\Gamma/n)$
and define
\[
 b_G=\argmin_b\left\{\frac12(b-\beta^*)^\top\Sigma(b-\beta^*)
                  -q_G^\top(b-\beta^*)+\lambda\|b\|_1\right\},
 \qquad r_G=\Sigma(b_G-\beta^*)-q_G.
\]
The population basic inequality on $\|q_G\|_\infty\le\lambda/2$
gives $\|b_G-\beta^*\|_2^2\le Ck\lambda^2$.
Globally, monotonicity gives $\|b_G-b_0\|_2\le C\|q_G\|_2$.
Since $\mathbb E\|q_G\|_2^4\le Cp^2/n^2$, Gaussian score tails
with a sufficiently large fixed power $B$ yield
$\mathbb E\|b_G-\beta^*\|_2^2\le Ck\lambda^2$.
The KKT equations for $b_0$ also give
$|\operatorname{supp}(b_0)|\le Ck$.
Define the deterministic set
\begin{equation*}
 T=\operatorname{supp}(\beta^*)\cup\operatorname{supp}(b_0)
   \cup\{j:|[\Sigma(\mathbb E b_G-\beta^*)]_j|\ge\lambda/2\}.
\end{equation*}
Jensen's inequality and the bounded spectrum show that $d=|T|\le Ck$.
Both $\beta^*$ and $e_0$ are supported on $T$. This set is used only
in the analysis.

To control $r_G$, put $\psi(v)=\lambda\|\Sigma^{-1/2}v\|_1$ and
$z_G=\Sigma^{1/2}\beta^*+\Sigma^{-1/2}q_G$. Completing the square in
the objective defining $b_G$ gives
\[
 \Sigma^{1/2}b_G=\operatorname{prox}_\psi(z_G),\qquad
 r_G=\Sigma^{1/2}\{\operatorname{prox}_\psi(z_G)-z_G\}.
\]
Here $\operatorname{prox}_\psi(z)=\argmin_v\{\|v-z\|_2^2/2+\psi(v)\}$.
Both $\operatorname{prox}_\psi$ and $I-\operatorname{prox}_\psi$ are
nonexpansive. Since the spectra of $\Sigma$ and $\Gamma$ are bounded,
each $r_{G,j}$, as a function of the standard Gaussian vector in
$q_G=\Gamma^{1/2}Z/\sqrt n$, is $C/\sqrt n$-Lipschitz.
Gaussian concentration and a union bound give, except with $Cp^{-B}$,
\begin{equation}
\label{s4:gaussian-core-margin}
 \|r_G-\mathbb E r_G\|_\infty\le\lambda/16,
 \quad \|q_G\|_\infty\le\lambda/16,
 \quad
 |[\Sigma(b_G-\beta^*)]_j|<5\lambda/8\quad(j\notin T).
\end{equation}
Indeed $|r_{G,j}|<9\lambda/16$ off $T$, so the strict KKT inequality
also forces $b_{G,j}=0$ there. Thus $b_G=b_{GT}$ on this event, where
$b_{GT}$ is the estimator defined in Lemma~\ref{s4:effective-score-coupling}
on its entire probability
space. Couple the actual data with $q_{G,T}$ as in
Lemma~\ref{s4:effective-score-coupling}, then sample the other Gaussian
coordinates from their Gaussian conditional law. This preserves the
full Gaussian marginal and therefore \eqref{s4:gaussian-core-margin}.

We give the approximate localization argument, because exact empirical
support containment in $T$ is not needed. Write
$\widehat\Sigma=X^\top X/n$, $\Delta=\widehat\Sigma-\Sigma$,
$g=X^\top\varepsilon/n$, and $h_R=b_R-b_0$. For any fixed sufficiently
large $B$, sparse covariance concentration gives, with failure $Cp^{-B}$,
\[
 \max_{|V|\le Mk}\|\Delta_{VV}\|_{\rm op}\le C_B\sqrt u,
\]
where $M$ is a fixed sufficiently large constant. On the same event
these submatrices of $\widehat\Sigma$ have spectra in a fixed positive
interval, eventually. To fix $M$ without circularity, first use a fixed
multiple of $k$ for the cone restricted-eigenvalue proof, obtain the
prediction-error constant, and then enlarge $M$ to cover the active-size
argument below and $T$. All these multiples are fixed.
The conditional-on-noise score argument gives
\[
 \mathbb P(\|g\|_\infty>\lambda/16)
       \le Cp^{-B}+C\exp(-c n^{1/3}).
\]
Since $e_0$ is deterministic, the coordinates of $\Delta e_0$ are
averages of centered sub-exponential products, with scale
$C\|e_0\|_2$. Scalar Bernstein and a union bound imply
\begin{equation*}
 \|\Delta e_0\|_\infty
 \le C_B\|e_0\|_2
       \{\sqrt{\log p/n}+\log p/n\}\le\lambda/16
\end{equation*}
eventually, with failure $Cp^{-B}$, since $u\to0$.

The ordinary lasso cone inequality on these events gives
$e^\top\widehat\Sigma e\le Ck\lambda^2$, where
$e=\widehat\beta-\beta^*$. Its active set has at most $Ck$ elements
without an a priori support assumption: for any subset $V$ of active
coordinates with $|V|\le Mk$, the KKT equalities and positive
semidefinite Cauchy--Schwarz give
\[
 |V|(15\lambda/16)^2
 \le\|\widehat\Sigma_{V,*}e\|_2^2
 \le\lambda_{\max}(\widehat\Sigma_{VV})
                                  e^\top\widehat\Sigma e
 \le Ck\lambda^2.
\]
Choosing a fixed multiple of $k$ larger than this bound rules out a
larger active set. Let $U=T\cup\operatorname{supp}(\widehat\beta)$;
then $|U|\le Ck$, $\|\Delta_{UT}\|_{\rm op}\le C_B\sqrt u$, and
$\lambda_{\min}(\widehat\Sigma_{UU})$ is bounded below.

Set $r_R=\widehat\Sigma(b_R-\beta^*)-g$. On $T$ choose the restricted
lasso subgradient $z_R$; off $T$, choose
$z_{R,j}=\operatorname{clip}(-r_{R,j}/\lambda,[-1,1])$.
This is a full valid subgradient at $b_R$. Its KKT residual
$v=r_R+\lambda z_R$ is zero on $T$ and has magnitude
$(|r_{R,j}|-\lambda)_+$ off $T$. Subtracting the full lasso KKT
equation, taking the inner product with $\widehat\beta-b_R$, and using
monotonicity of the $\ell_1$ subgradient gives
\[
 c\|\widehat\beta-b_R\|_2^2
 \le(\widehat\beta-b_R)^\top\widehat\Sigma(\widehat\beta-b_R)
 \le\big|(\widehat\beta-b_R)^\top v\big|
 \le\|\widehat\beta-b_R\|_2\|v_U\|_2.
\]
Hence
\begin{equation}
\label{s4:clipped-residual-localization}
 \|\widehat\beta-b_R\|_2\le C\|v_U\|_2.
\end{equation}
On \eqref{s4:gaussian-core-margin}, the exact decomposition off $T$ is
\[
 r_{R,j}=[\Sigma(b_G-\beta^*)]_j
        +[\Sigma_{*,T}(b_R-b_{GT})]_j
        +(\Delta e_0)_j+[\Delta_{*,T}h_R]_j-g_j.
\]
The first, third and fifth terms have total absolute value at most
$3\lambda/4$. Thus
\begin{equation}
\label{s4:localized-residual-budget}
 \|v_U\|_2\le C\|b_R-b_{GT}\|_2+C_B\sqrt u\|h_R\|_2.
\end{equation}
The bounds on $\Delta e_0$ are already included in the $3\lambda/4$
term. The remaining contribution involving $\Delta$ is bounded by
$\|\Delta_{U,T}\|_{\rm op}\|h_R\|_2\le C_B\sqrt u\|h_R\|_2$.
Combining \eqref{s4:restricted-coupling},
\eqref{s4:clipped-residual-localization} and
\eqref{s4:localized-residual-budget} gives
\[
 n\mathbb E\!\left[\|\widehat\beta-b_R\|_2^2\mathbf1_{\mathcal E}\right]
 \le C(k^2/n+ku),
\]
where $\mathcal E$ is the intersection of the preceding covariance,
score and Gaussian concentration events.

Both empirical fits satisfy the coercive objective bound, so their
fourth norm moments are at most $Cn^6$. The joint exceptional
probability is $Cp^{-B}+C\exp(-c n^{1/3})$. Consequently
\[
 n\mathbb E\|\widehat\beta-b_R\|_2^2
 \le C(k^2/n+ku)
       +Cn^4\{p^{-B/2}+\exp(-c n^{1/3})\}\le Cku
\]
when $p\ge n^{1/6}$ and, for example, $B\ge144$.
This bound on the exceptional-event contribution uses only empirical fits; it does not introduce
a $p$-dimensional Gaussian moment. By the restricted coupling,
\begin{equation}
\label{s4:global-proxy-coupling}
 n\mathbb E\|\widehat\beta-b_{GT}\|_2^2\le Cku.
\end{equation}
To compare the covariance benchmarks when $T\ne[p]$, order the
coordinates with $T$ first and define the positive definite Schur complement
\[
 \mathcal S=\Sigma_{T^cT^c}
       -\Sigma_{T^cT}\Sigma_{TT}^{-1}\Sigma_{TT^c}.
\]
The block inverse formula gives
\[
 \Sigma^{-1}-\begin{pmatrix}\Sigma_{TT}^{-1}&0\\0&0\end{pmatrix}
 =\begin{pmatrix}\Sigma_{TT}^{-1}\Sigma_{TT^c}\\-I\end{pmatrix}
    \mathcal S^{-1}
    \begin{pmatrix}\Sigma_{T^cT}\Sigma_{TT}^{-1}&-I\end{pmatrix}
 \succeq0.
\]
Thus $P_T\Sigma_{TT}^{-1}P_T^\top\preceq\Omega$. When $T=[p]$,
the two matrices are equal.
Equations \eqref{s4:restricted-gaussian-oracle} and
\eqref{s4:positive-part-variational} therefore give
\[
 \operatorname{tr}\{(n\operatorname{Cov}(b_{GT})
                    -\sigma_\varepsilon^2\Omega)_+\}\le Cku,
 \qquad n\operatorname{tr}\operatorname{Cov}(b_{GT})\le Ck.
\]
Applying \eqref{s4:nuclear-covariance-transfer} with
$U=\widehat\beta$, $V=b_{GT}$ and using
\eqref{s4:global-proxy-coupling} gives
\[
 \|n\operatorname{Cov}(\widehat\beta)-n\operatorname{Cov}(b_{GT})\|_*
 \le Ck\sqrt u+Cku.
\]
Together with \eqref{s4:positive-part-variational}, this bounds
$\operatorname{tr}\{(n\operatorname{Cov}(\widehat\beta)
-\sigma_\varepsilon^2\Omega)_+\}$ by $Ck\sqrt u$ and
$n\operatorname{tr}\operatorname{Cov}(\widehat\beta)$ by $Ck$.
At $k=0$, the population center and Gaussian mean are zero by symmetry,
and $T$ can be empty. On the actual score event the empirical lasso
is exactly zero. Applying the same fourth-moment bound on the
complement of that event makes its total covariance negligible
in this large-$p$ case, and its contribution is absorbed by
the bounds with $k_+=1$.

It remains to cover $p<n^{1/6}$, including bounded $p$. Take $T=[p]$
in Lemma~\ref{s4:effective-score-coupling}; no localization is required.
The estimator $b_G$ defined above has Jacobian with respect to $q_G$, at almost every
score value,
\[
 J=P_{A_G}\Sigma_{A_GA_G}^{-1}P_{A_G}^\top,
 \qquad A_G=\operatorname{supp}(b_G),
 \qquad J\Sigma J=J\preceq\Omega,
 \quad \operatorname{tr}(J^2)\le C|A_G|.
\]
The polyhedral boundaries have zero Gaussian measure because
$\Gamma$ is positive definite. On $\|q_G\|_\infty\le\lambda/16$,
the basic inequality gives $\|b_G-\beta^*\|_2^2\le Ck\lambda^2$;
the active KKT equalities then give
\[
 |A_G|(15\lambda/16)^2
 \le\|\Sigma(b_G-\beta^*)\|_2^2\le Ck\lambda^2.
\]
For $k=0$ the same event gives $b_G=0$. On its complement use
$|A_G|\le p$. Gaussian tails with a fixed sufficiently large $A$
therefore imply $\mathbb E|A_G|\le Ck+Cp^{1-B}\le Ck_+$.
Applying the Gaussian Poincar\'e inequality to $a^\top b_G$ for each
$a\in\mathbb R^p$, now with $\operatorname{Cov}(q_G)=\Gamma/n$, gives
\[
 n\operatorname{Cov}(b_G)
 \preceq\mathbb E(J\Gamma J^\top)
 \preceq\sigma_\varepsilon^2\mathbb E J+Cu_+\mathbb E(J^2).
\]
Since $\mathbb E J\preceq\Omega$, the positive-part variational
formula \eqref{s4:positive-part-variational} implies
\[
 \operatorname{tr}\{(n\operatorname{Cov}(b_G)
        -\sigma_\varepsilon^2\Omega)_+\}
 \le Cu_+\mathbb E\operatorname{tr}(J^2).
\]
The bounds $\operatorname{tr}(J),\operatorname{tr}(J^2)\le C|A_G|$
and $\mathbb E|A_G|\le Ck_+$ therefore yield
\[
 n\operatorname{tr}\operatorname{Cov}(b_G)\le Ck_+,\qquad
 \operatorname{tr}\{(n\operatorname{Cov}(b_G)
       -\sigma_\varepsilon^2\Omega)_+\}\le Ck_+u_+.
\]
This uses expected active-set size, rather than taking the trace of
a remainder proportional to $I_p$. The full-rank coupling has
$n\mathbb E\|\widehat\beta-b_G\|_2^2\le Cp^2/n+Ce^{-cn}$.
Applying \eqref{s4:nuclear-covariance-transfer} to this coupling and
then \eqref{s4:positive-part-variational} bounds
$\operatorname{tr}\{(n\operatorname{Cov}(\widehat\beta)
-\sigma_\varepsilon^2\Omega)_+\}$ by
\[
 C\{k_+u_++p\sqrt{k_+/n}+p^2/n\}+Ce^{-cn}.
\]
After division by $k_+$, the last two terms are at most
$n^{-1/3}/\sqrt{k_+}$ and $n^{-2/3}/k_+$, respectively. Since
$u_+\ge k_+\log(2)/n$, they are bounded by
$Cu_+^{1/3}$ and $Cu_+^{2/3}$. This proves
\eqref{s4:ordinary-positive-trace} in the small-$p$ branch; the
large-$p$ bound $Ck_+\sqrt{u_+}$ is stronger. The centered
$L_2$ triangle inequality and the same couplings prove
\eqref{s4:ordinary-total-trace}.

All tail powers used above are fixed before selecting $A$.
There is no circular choice through $\Gamma$: since $A$ is fixed
and $k\log p/n\to0$, $\|e_0\|_2^2\le CA^2k\log p/n\to0$,
so the eventual spectral bound on $\Gamma$ can first be chosen
from the original model bounds. Constants are uniform along the
admissible sequences, with their common model bounds.
\end{pf}

\subsection{Information bounds and proof of Theorem 4}
\label{subsec:proof-theorem4}
The preceding propositions supply the ingredients for the upper bound.
We next establish the information inequalities needed for the lower bound before applying them to regression in the proof of Theorem~4.
Mutual information and differential entropy use natural logarithms;
$H_2$ denotes entropy in bits, and communication lengths count transmitted
bits, including the control information specified above.

Protocols with finite expected communication may have unbounded
worst-case communication. We first bound the entropy of their
transcripts in terms of the expected number of transmitted bits.

\begin{lemma}[Entropy of a random length transcript]
\label{s4:expected-transcript-entropy}
Let $\Pi\in\bigcup_{l\ge0}\{0,1\}^l$ be the binary transcript of a
protocol execution through termination, including all counted framing
and control information. Write $L=|\Pi|$, and let $C$ be any auxiliary
random variable representing side information. If $\mu=\mathbb E L<\infty$, then
\begin{equation*}
 H_2(\Pi\mid C)\le\mu+g(\mu)\le2\mu+1,
 \qquad
 g(x)=(x+1)\log_2(x+1)-x\log_2x,
\end{equation*}
where $g(0)=0$. Moreover, $g(x)\le\log_2\{e(1+x)\}$.
\end{lemma}
\begin{pf}[Proof of Lemma~\ref{s4:expected-transcript-entropy}]
Conditionally on $L=l$ and $C$, the transcript has at most $2^l$ values.
The geometric distribution maximizes the entropy of a nonnegative
integer with a given mean. Applying this fact conditionally on $C$,
then using the concavity of $g$, gives
\[
 H_2(\Pi\mid C)
 \le \mathbb E L+H_2(L\mid C)
 \le \mu+\mathbb E g\{\mathbb E(L\mid C)\}
 \le \mu+g(\mu).
\]
The geometric entropy bound follows directly from nonnegativity of
relative entropy and extends to unbounded integer support by truncation.
The inequality $g(x)\le\log_2\{e(1+x)\}$ follows from
$x\log(1+1/x)\le1$. Concavity also gives
$g(x)\le g(1)+g'(1)(x-1)=x+1$. Alternatively, the prefix code consisting of
$L$ ones, one zero and the $L$ data bits has length $2L+1$, proving
the last entropy bound. This auxiliary encoding is used only to bound
entropy; it does not change the protocol or require a participant to
know its future communication length. If the messages on a link are
represented in binary with constant-factor overhead, the corresponding
expected-length bound changes only by that factor. Information conveyed
by timing, routing or message boundaries is included in the counted
transcript, as required by the communication model.
\end{pf}

With this length bound in hand, we relate mean communication on a
two-party cut to the accuracy of a Gaussian inner product. The result
is applied to each active machine once a common parameter is selected.

\begin{lemma}[Communication for estimating a Gaussian inner product]\label{lem:bits-inner-product}
Let $U,V$ be independent $N_n(0,I_n)$ vectors, independent of public
information $C$. An arbitrary interactive two-party binary protocol has
transcript $\Pi$, and the party holding $U$ returns $W=W(U,\Pi,C)$.
Let $\ell=|\Pi|$ be the total number of transmitted bits and put
$\mu=\mathbb E\ell$ and $d=\mathbb E(W-U^\top V/n)^2$. Then
\[
 \mu+g(\mu)\ge\frac n2\log_2\frac1{nd},\qquad
 g(x)=(x+1)\log_2(x+1)-x\log_2x,
\]
with $g(0)=0$. No maximum length assumption is required.
\end{lemma}
\begin{pf}[Proof of Lemma~\ref{lem:bits-inner-product}]
The claim is immediate if $\mu=\infty$. Assume $\mu<\infty$, so
Lemma~\ref{s4:expected-transcript-entropy} gives $H_2(\Pi\mid C)<\infty$.
For a fixed transcript $\pi$ and public information $c$, the rectangle
property of an interactive protocol gives the factorization
\[
 \mathbb P(\Pi=\pi\mid U=u,V=v,C=c)
       =a_\pi(u,c)b_\pi(v,c).
\]
Indeed, each transmitted bit restricts only its sender's input and
private randomness once the preceding messages are fixed; grouping
these factors by sender gives the displayed product. Since $U$ and $V$
are independent conditionally on $C$, their conditional distribution
given $(\Pi,C)$ is also a product. Write
$K_U=\operatorname{Cov}(U\mid\Pi,C)$ and
$K_V=\operatorname{Cov}(V\mid\Pi,C)$. Conditional least squares, even
when the decoder observes $U$, gives
\[
 \begin{split}
 n^2d&\ge\mathbb E\{U^\top K_VU\}\\
 &=\mathbb E\operatorname{tr}(K_UK_V)
   +\mathbb E\{\mathbb E(U\mid\Pi,C)^\top K_V
                         \mathbb E(U\mid\Pi,C)\}.
 \end{split}
\]
The last term is nonnegative. Applying the arithmetic--geometric mean
inequality to the eigenvalues of $K_U^{1/2}K_VK_U^{1/2}$ therefore yields
\[
 n^2d\ge\mathbb E\operatorname{tr}(K_UK_V)
 \ge n\mathbb E\{\det(K_U)\det(K_V)\}^{1/n}.
\]
For a random vector with covariance $K\succ0$, Gaussian maximal entropy
gives $h(Z)\le\frac12\log\{(2\pi e)^n\det K\}$. Applying this bound
conditionally to $U$ and $V$, and using their conditional independence,
we obtain
\[
 \mathbb E\log\{\det(K_U)\det(K_V)\}
 \ge 2h(U,V\mid\Pi,C)-2n\log(2\pi e)
 =-2I((U,V);\Pi\mid C).
\]
Here $h(U,V\mid C)=n\log(2\pi e)$. Jensen's inequality in the preceding
determinant bound now gives
\[
 nd\ge \exp\left\{-\frac2n I((U,V);\Pi\mid C)\right\}.
\]
Lemma~\ref{s4:expected-transcript-entropy} gives
\[
 I((U,V);\Pi\mid C)\le(\log2)H_2(\Pi\mid C)
       \le(\log2)\{\mu+g(\mu)\},
\]
which proves the result. The conditional laws of the Gaussian inputs,
given any transcript of positive conditional probability, have densities
and finite second moments; their covariance matrices are therefore
positive definite. The entropy inequalities extend to the countable
set of finite transcripts by truncation, with the displayed entropy
bound controlling the limit.
\end{pf}

Lemma~\ref{lem:bits-inner-product} bounds the communication needed to
estimate one inner product. The next lemma treats several independent
Gaussian directions and counts communication in both directions between
the source machines and the server.

\begin{lemma}[Independent Gaussian queries]\label{lem:bits-query-tradeoff}
There are $m$ source machines holding independent
$U_i\sim N_n(0,b_i^2I_n)$, where $0<b_-\le b_i\le b_+<\infty$.
The response $Y_0=\sum_iU_i+\varepsilon$, with independent
$\varepsilon\sim N_n(0,I_n)$, is public. The server initially knows
an independent standard Gaussian matrix $G\in\mathbb R^{n\times r}$.
Let $C$ contain independent public auxiliary variables and random tapes.
For an arbitrary interactive transcript $\Pi$, suppose
\begin{equation}\label{eq:bits-query-gain}
 \mathcal G:=\mathbb E\|G^\top
        \mathbb E(\varepsilon\mid G,Y_0,\Pi,C)\|_2^2
 \ge\gamma nr
\end{equation}
for fixed $\gamma>0$. If $\mu=\mathbb E\ell$ is the expected total
number of transmitted bits under this Gaussian experiment, then for all
sufficiently large $m$,
\[
 \mu+Cm\ge c_\gamma nm\min\{r,\log m\}.
\]
The constants depend only on $\gamma,b_-,b_+$ and the fixed convention
for counting communication. No worst-case communication bound is assumed.
\end{lemma}
\begin{pf}[Proof of Lemma~\ref{lem:bits-query-tradeoff}]
The claim is immediate if $\mu=\infty$. We first prove it for protocols
with a finite deterministic bound on the total number of transmitted
bits and then remove that restriction. Let $\Pi_i$ be the transcript
on the link between source $i$ and the server, and put
$R_i=U_i+\varepsilon$.
Define
\[
 J_{{\rm out},i}=I(U_i;\Pi\mid U_{-i},Y_0,G,C),\qquad
 J_{{\rm in},i}=I(G;\Pi_i\mid R_i,Y_0,C),
\]
and sum these quantities over $i$ to get $J_{\rm out}$ and $J_{\rm in}$.
For a fixed transcript, the likelihood factors as
\[
 a_0(G;Y_0,\Pi,C)\prod_i a_i(U_i;Y_0,\Pi_i,C).
\]
For the cut separating source $i$ from the remaining parties, write
$B_i=(R_i,Y_0,C)$ and $O_i=(U_{-i},G)$. Gaussian conditioning gives
\[
 U_i\mid B_i\sim N_n\!\left(\frac{b_i^2}{1+b_i^2}R_i,v_iI_n\right),
 \qquad v_i=\frac{b_i^2}{1+b_i^2},\qquad U_i\perp O_i\mid B_i.
\]
Conditionally on $B_i$, the likelihood of $\Pi_i$ is a product of a
function of $U_i$ and a function of $O_i$. Thus
$U_i\perp O_i\mid(B_i,\Pi_i)$. Moreover, given $O_i,C,Y_0$ and the
messages on link $i$, the merged outside party can reconstruct all its
internal messages. Hence $\Pi$ is determined by $(O_i,B_i,\Pi_i)$,
whereas $\Pi_i$ is a function of $\Pi$. Since $(O_i,Y_0)$ determines
$R_i$, the mutual-information chain rule gives
\[
 \begin{split}
 J_{{\rm out},i}
 &=I(U_i;\Pi\mid O_i,B_i)
  =I(U_i;\Pi_i\mid O_i,B_i)\\
 &=I(U_i;\Pi_i,O_i\mid B_i)
  =I(U_i;\Pi_i\mid B_i).
 \end{split}
\]
Let $L_i=|\Pi_i|$ be the number of transmitted bits on this link and
$\mu_i=\mathbb EL_i$, so $\sum_i\mu_i=\mu$. Each of
$J_{{\rm out},i}$ and $J_{{\rm in},i}$ is bounded by
$(\log2)H_2(\Pi_i\mid R_i,Y_0,C)$. Applying
Lemma~\ref{s4:expected-transcript-entropy} to $\Pi_i$ gives
\begin{equation}\label{eq:bits-directed-information}
 J_{\rm out}+J_{\rm in}
 \le2(\log2)\sum_i(2\mu_i+1)\le C(\mu+m).
\end{equation}
All expectations here are under the same joint distribution. Both
conditional mutual informations are bounded using the entropy of
$\Pi_i$, which accounts for the factor two. No separate bound on
the lengths of incoming and outgoing messages is used. Applying the
entropy lemma does not alter the protocol or require transmission of
its future length.

Introduce $W_i\sim N_n(0,I_n)$ independently of all original variables,
and, only for the proof, set $A_i(q)=U_i+\sqrt q\,W_i$ for $q>0$.
Define
\[
 \begin{split}
 K_i(q)&=\operatorname{Cov}(U_i\mid B_i,\Pi_i,A_i(q)),\\
 e_i(q)&=\mathbb E(U_i\mid B_i,\Pi_i,A_i(q))
                    -\mathbb E(U_i\mid B_i,A_i(q)),\\
 c_i(q)&=\frac{v_iq}{v_i+q},\qquad
 d_i(q)=nc_i(q)-\mathbb E\operatorname{tr}K_i(q),\\
 Q_i(q)&=\mathbb E\|G^\top e_i(q)\|_2^2.
 \end{split}
\]
Here $\operatorname{Cov}(U_i\mid B_i,A_i(q))=c_i(q)I_n$, so
\[
 \begin{split}
 d_i(q)
 &=\mathbb E\|U_i-\mathbb E(U_i\mid B_i,A_i(q))\|_2^2\\
 &\quad-\mathbb E\|U_i-\mathbb E(U_i\mid B_i,\Pi_i,A_i(q))\|_2^2
 =\mathbb E\|e_i(q)\|_2^2\ge0.
 \end{split}
\]
We use the conditional I--MMSE relation for the Gaussian observation
$A_i(q)$, obtained by applying the Gaussian-channel identity of
\citet{guo2005mutual} to the conditional input distributions. Specifically,
put
\[
 F_i(q)=I(U_i;\Pi_i\mid B_i,A_i(q)).
\]
The chain rule and conditional independence of $A_i(q)$ and $\Pi_i$
given $(U_i,B_i)$ give
\[
 F_i(q)=J_{{\rm out},i}
       +I(U_i;A_i(q)\mid B_i,\Pi_i)-I(U_i;A_i(q)\mid B_i).
\]
Differentiating in the noise variance $q$, rather than the
signal-to-noise ratio $1/q$, therefore yields
\[
 F_i'(q)=\frac{nc_i(q)-\mathbb E\operatorname{tr}K_i(q)}{2q^2}
        =\frac{d_i(q)}{2q^2}.
\]
As $q\downarrow0$, finite-alphabet conditional entropy satisfies
\[
 F_i(q)=(\log2)\{H_2(\Pi_i\mid B_i,A_i(q))-H_2(\Pi_i\mid B_i,U_i)\}
       \longrightarrow0.
\]
Conditionally on $B_i$, approximate the finitely many conditional
probabilities of $\Pi_i$ by functions continuous in $U_i$ and use the
vanishing Gaussian noise. Boundedness of finite-alphabet entropy then
allows averaging over $B_i$. As
$q\to\infty$,
\[
 0\le J_{{\rm out},i}-F_i(q)
      =I(\Pi_i;A_i(q)\mid B_i)
      \le I(U_i;A_i(q)\mid B_i)
      =\frac n2\log(1+v_i/q)\longrightarrow0.
\]
Integrating over a compact interval of positive $q$ and then taking
the endpoints to zero and infinity, using $d_i(q)\ge0$, proves
\begin{equation}\label{eq:bits-cap-information}
 d_i(q)\ge0,\qquad
 \int_0^\infty d_i(q)\frac{dq}{q^2}=2J_{{\rm out},i}.
\end{equation}
Next average over the additional observation and set
$\overline K_i(q)=\mathbb E\{K_i(q)\mid B_i,\Pi_i\}$. For every
deterministic vector $a$, conditional least squares gives
\[
 a^\top\overline K_i(q)a
 \le\mathbb E\{[a^\top(U_i-A_i(q))]^2\mid B_i,\Pi_i\}
 =q\|a\|_2^2,
\]
so $0\preceq\overline K_i(q)\preceq qI_n$. The rectangle property
continues to give $U_i\perp G\mid(B_i,\Pi_i,A_i(q))$ after multiplication
of the source factor by the Gaussian likelihood of $A_i(q)$. Hence
adding $G$ to the conditioning does not change either posterior mean
or covariance. Conditional least-squares orthogonality, followed by
averaging over $A_i(q)$, gives
\begin{equation}\label{eq:bits-cap-query-energy}
 Q_i(q)=nrc_i(q)-\mathbb E\operatorname{tr}
                  (G^\top\overline K_i(q)G).
\end{equation}
To bound the last term, consider a standard Gaussian matrix $G$
independent of a random variable $W$, and let $0\preceq K(W,V)\preceq I_n$.
Write $P$ for the joint law of $(G,W,V)$ and
$P_0=P_G\otimes P_{W,V}$, so $D(P\|P_0)=I(G;V\mid W)$.
For $a>0$, set
\[
 f(G,W,V)=-a\operatorname{tr}(G^\top K(W,V)G)
             +\frac r2\log\det\{I_n+2aK(W,V)\}.
\]
Under $P_0$, conditionally on $(W,V)$ the Gaussian integral is
\[
 \mathbb E_{P_0}\{\exp[-a\operatorname{tr}(G^\top KG)]\mid W,V\}
        =\det(I_n+2aK)^{-r/2},
\]
and hence $\mathbb E_{P_0}e^f=1$. The relative-entropy variational
inequality $\mathbb E_Pf\le D(P\|P_0)+\log\mathbb E_{P_0}e^f$ gives
\[
 \mathbb E\operatorname{tr}(G^\top KG)
 \ge\frac r{2a}\mathbb E\log\det(I_n+2aK)
       -\frac1a I(G;V\mid W).
\]
Apply this with $K=\overline K_i(q)/q$, $W=(R_i,Y_0,C)$,
$V=\Pi_i$ and $a=\tau/2$. The inequality
$\log(1+\tau x)\ge\tau x-\tau^2x^2/2$, $0\le x\le1$, yields
\begin{equation}\label{eq:bits-query-payment}
 Q_i(q)\le r d_i(q)+\frac\tau2 nrq
                         +\frac{2q}{\tau}J_{{\rm in},i},
 \qquad 0<\tau<1.
\end{equation}

We now relate $Q_i(q)$ to $\mathcal G$ in \eqref{eq:bits-query-gain}.
Fix $(Y_0,\Pi,C)=(y,\pi,c)$ with positive conditional transcript
probability, and suppress these values in the notation. Normalize the
source factors by
\[
 p_i=\int\phi_{b_i^2I_n}(u)a_i(u)\,du,\qquad
 q_i(u)=\phi_{b_i^2I_n}(u)a_i(u)/p_i,
\]
and define
\[
 Q=q_1*\cdots*q_m*\phi_{I_n},\qquad f_{i,t}=q_i*\phi_{tI_n}.
\]
The conditional density of $(U_1,\ldots,U_m)$ given
$(G,Y_0,\Pi,C)$ is proportional to
\[
 \prod_iq_i(u_i)\phi_{I_n}\Bigl(y-\sum_i u_i\Bigr),
\]
since the server factor is constant as a function of the source inputs.
In all derivatives below,
the functions $q_i$ are held fixed and only the argument of the
convolution is varied. For $0<t<1$, the conditional density of
\[
 Z_i(t)=U_i+t\varepsilon+\sqrt{t(1-t)}W_i
\]
is
\[
 \rho_{i,t}(z)=
 \frac{f_{i,t}(z)[(*_{l\ne i}q_l)*\phi_{(1-t)I_n}](Y_0-z)}{Q(Y_0)}.
\]
With $q=t/(1-t)$, the transformed observation
$(Z_i(t)-tR_i)/(1-t)$ equals $A_i(q)$. Differentiating the Gaussian
convolution and completing the square give
\[
 \mathbb E(U_i\mid G,Y_0,\Pi,C,Z_i(t))
       =Z_i(t)+t\nabla\log f_{i,t}(Z_i(t)),\qquad
 \mathbb E(U_i\mid B_i,Z_i(t))=\frac{b_i^2}{b_i^2+t}Z_i(t).
\]
The posterior source density given $(B_i,\Pi_i,Z_i(t))$ is also
proportional to $q_i(u)\phi_{tI_n}(Z_i(t)-u)$: the Gaussian residual
$U_i-b_i^2Z_i(t)/(b_i^2+t)$ is independent of $(B_i,Z_i(t))$, and
the source likelihood is $a_i(u)$. Thus both posterior means use the
same source factor, and subtracting their prior mean yields
\[
 \nabla\log f_{i,t}(Z_i(t))
       =e_i(q)/t-Z_i(t)/(b_i^2+t),\qquad
 c_i(q)=b_i^2t/(b_i^2+t).
\]
To justify the cross term after squaring, write
$H_i(t)=U_i-b_i^2Z_i(t)/(b_i^2+t)$. Gaussian covariance calculations
show that $H_i(t)$ is centered and independent of
$(Z_i(t),R_i,Y_0,U_{-i},G,C)$. The same conditional-density calculation
identifies $e_i(q)$ with
$\mathbb E\{H_i(t)\mid G,Y_0,\Pi,C,Z_i(t)\}$. Therefore
\[
 \mathbb E\{e_i(q)^\top GG^\top Z_i(t)\}
    =\mathbb E\{H_i(t)^\top GG^\top Z_i(t)\}=0.
\]
Since $Z_i(t)\sim N_n(0,(b_i^2+t)I_n)$ is independent of $G$ under
the original joint law, we obtain
\begin{equation}\label{eq:bits-bridge-energy}
 \mathbb E\|G^\top\nabla\log f_{i,t}(Z_i(t))\|_2^2
       =\frac{nr}{b_i^2+t}+\frac{Q_i(q)}{t^2}.
\end{equation}

Differentiating the Gaussian factor $\phi_{I_n}$ in $Q$ also gives
\begin{align*}
 \mathcal H&=-\nabla^2\log Q(Y_0)
       =I_n-\operatorname{Cov}(\varepsilon\mid G,Y_0,\Pi,C),\\
 \mathcal A&=-\frac{\nabla^2Q(Y_0)}{Q(Y_0)}
       =I_n-\mathbb E(\varepsilon\varepsilon^\top\mid G,Y_0,\Pi,C).
\end{align*}
For $1/m\le t\le1/2$, put $l=\lfloor1/t\rfloor$ and choose an
$l$-element subset $S$ of sources. Write
\[
 Q(x)=\int\!\left\{\prod_{i\in S}f_{i,t}(z_i)\right\}
       h_{S,t}\!\left(x-\sum_{i\in S}z_i\right)\,dz_S,
 \qquad
 h_{S,t}=\left(*_{i\notin S}q_i\right)*\phi_{(1-lt)I_n},
\]
with the zero-variance Gaussian interpreted as a point mass. Shifting
each selected variable by $h/l$ expresses $Q(y+h)$ with the remaining
factor fixed at $h_{S,t}(y-\sum_i z_i)$. If
$s_{i,t}=\nabla\log f_{i,t}$, differentiating twice at $h=0$ gives
\[
 l^2\nabla^2\log Q(y)
 =\sum_{i\in S}\mathbb E_\rho[\nabla^2\log f_{i,t}(Z_i)]
       +\operatorname{Cov}_\rho\!\left(\sum_{i\in S}s_{i,t}(Z_i)\right),
\]
where $\rho$ is the normalized conditional distribution of these
convolution variables at their total $y$. Each marginal is the density
$\rho_{i,t}$ above. The covariance term is positive semidefinite, so
\[
 \sum_{i\in S}\mathbb E_\rho[-\nabla^2\log f_{i,t}]
 \succeq l^2\mathcal H.
\]
Averaging all $l$-element subsets gives
$\sum_i\mathbb E_\rho[-\nabla^2\log f_{i,t}]\succeq ml\mathcal H$.
For each $i$, put $h_{i,t}=(*_{l\ne i}q_l)*\phi_{(1-t)I_n}$.
Since $Q=f_{i,t}*h_{i,t}$ and
$\nabla^2 f=f\nabla^2\log f+f(\nabla\log f)(\nabla\log f)^\top$,
the identity
\[
 \frac{\nabla^2Q(y)}{Q(y)}
  =\frac1{Q(y)}\int\nabla^2 f_{i,t}(z)h_{i,t}(y-z)\,dz
\]
implies
\[
 \mathbb E_\rho[-\nabla^2\log f_{i,t}]
 =\mathbb E_\rho[(\nabla\log f_{i,t})(\nabla\log f_{i,t})^\top]
       +\mathcal A.
\]
Now average over the original joint distribution, including the
transcript. Independence of $G$ and $\varepsilon$ gives
\[
 \begin{split}
 \mathbb E\operatorname{tr}(G^\top\mathcal A G)
   &=\mathbb E\|G\|_F^2-\mathbb E\|G^\top\varepsilon\|_2^2=0,\\
 \mathbb E\operatorname{tr}(G^\top\mathcal H G)
   &=\mathbb E\|G\|_F^2
       -\mathbb E\operatorname{tr}\{G^\top
           \operatorname{Cov}(\varepsilon\mid G,Y_0,\Pi,C)G\}
     =\mathcal G.
 \end{split}
\]
Applying these identities after the subset average yields
\begin{equation}\label{eq:bits-heat-curvature}
 \sum_i\mathbb E\|G^\top\nabla\log f_{i,t}(Z_i(t))\|_2^2
       \ge m\lfloor1/t\rfloor\mathcal G.
\end{equation}
No positive semidefiniteness of $\mathcal H$ is asserted; the exact floor
coefficient is retained until averaging.

Integrate \eqref{eq:bits-heat-curvature} over $t\in[1/m,1/2]$.
The substitution $q=t/(1-t)$ gives $dt/t^2=dq/q^2$,
$q\in[1/(m-1),1]$, and
\[
 \kappa_m:=\int_{1/m}^{1/2}\lfloor1/t\rfloor\,dt
       =\sum_{l=1}^m\frac1l-\frac32\sim\log m.
\]
By \eqref{eq:bits-cap-information}, \eqref{eq:bits-query-payment}, and
\eqref{eq:bits-bridge-energy}, with $L_m=\log(m-1)$,
\[
 m\kappa_m\mathcal G
 \le Cnmr+2rJ_{\rm out}
        +\frac\tau2 nmrL_m+\frac{2L_m}{\tau}J_{\rm in}.
\]
Choose a sufficiently small fixed $\tau$ depending on $\gamma$, then
take $m$ sufficiently large. Absorbing the first and third terms gives
\[
 rJ_{\rm out}+\log(m)J_{\rm in}\ge c_\gamma nmr\log m.
\]
The left side is at most
$\max\{r,\log m\}(J_{\rm out}+J_{\rm in})$. Together with
\eqref{eq:bits-directed-information}, this proves
$\mu+Cm\ge c_\gamma nm\min\{r,\log m\}$ for protocols with a
deterministic communication bound.
These convolution calculations apply even when the sets of inputs
producing a fixed transcript are only measurable. For each fixed
transcript and public value with $p_i>0$, the bound
$q_i(u)\le p_i^{-1}\phi_{b_i^2I_n}(u)$ gives finite moments of every
order. Convolution with $\phi_{tI_n}$ for $t>0$ makes $f_{i,t}$ smooth;
Gaussian derivative bounds justify differentiation under the integrals.
Equivalently, one may first restrict each integral to a ball and then
let its radius tend to infinity; the Gaussian bounds make the boundary
terms vanish. Averaging the nonnegative squared-gradient terms is
justified by Tonelli's theorem and
\eqref{eq:bits-bridge-energy}, since
$0\le Q_i(q)\le nrc_i(q)$ by \eqref{eq:bits-cap-query-energy}.
On $t\in[1/m,1/2]$ these quantities are integrable. The remaining
terms are integrable by
$\mathbb E\|G\|_F^2=\mathbb E\|G^\top\varepsilon\|_2^2=nr$ and
conditional least squares. No differentiability of the protocol's
decision rules is needed. The variables $A_i(q)$ are introduced only
in the proof and are not transmitted.

For a general terminating protocol with finite expected communication,
simulate its messages bit by bit, counting all framing and control
bits. If additional control messages are needed to authorize each
successive bit, their fixed size changes the communication by only a
constant factor. Stop the simulation after $T$ original transmitted
bits, or at its original termination if earlier. The server, which is
an endpoint of every link,
maintains the counter and sends a constant-size termination message to
each source, including these messages in the communication count. The
resulting interactive protocol has a deterministic communication bound
and expected communication at most $C\mu+Cm$. Its transcript likelihood
has the same product factorization across each cut, because the stopping
rule uses only the prefix already communicated. The truncation is applied
to the whole execution, not separately to individual links.

Let $\mathcal F_T$ contain $(G,Y_0,C)$ and the first $T$ bits of this
same original execution. The termination messages are deterministic functions
of the prefix and add no information. These sigma fields increase to
$\sigma(G,Y_0,\Pi,C)$. Since
$\mathbb E\|G^\top\varepsilon\|_2^2=nr<\infty$ and $G$ is
$\mathcal F_T$-measurable, the $L_2$ martingale convergence theorem gives
\[
 \mathbb E\|G^\top\mathbb E(\varepsilon\mid\mathcal F_T)\|_2^2
 =\mathbb E\|\mathbb E(G^\top\varepsilon\mid\mathcal F_T)\|_2^2
 \longrightarrow\mathcal G.
\]
Consequently some finite $T$ satisfies
\[
 \mathbb E\|G^\top\mathbb E(\varepsilon\mid\mathcal F_T)\|_2^2
       \ge\gamma nr/2.
\]
Apply the preceding result to this truncated protocol with $\gamma/2$
in place of $\gamma$ and expected communication at most $C\mu+Cm$.
Absorbing the constant factors proves the claim. This approximation
concerns the displayed conditional-mean square; it does not truncate
an estimation output or its unconditional covariance.
\end{pf}

We now combine the finite-bit construction, covariance comparison
and information bounds to prove Theorem~4.

\begin{pf}[Proof of Theorem 4]
We first verify that Algorithm~\ref{alg:supp-finite-fdlasso}, denoted by
$\mathcal A_{\rm F}$, satisfies the accuracy and variance requirements
of the estimation class and establishes the upper bound.

Apply \eqref{s4:nuclear-covariance-transfer} to
$U=T_{\rm bit}$ and $V=\widehat\beta$. Propositions
\ref{s4:finite-estimation-coupling} and
\ref{s4:ordinary-lasso-positive-excess} give
\[
 \|n\operatorname{Cov}(T_{\rm bit})
             -n\operatorname{Cov}(\widehat\beta)\|_*
 \le C\sqrt{k_+}\,n^{-7/2}+Cn^{-7}.
\]
{\color{black}This is absorbed by $Ck_+u_+^{1/3}$. For every realized output
support, the full covariance bound therefore gives
\begin{align*}
 \sum_{j\in\operatorname{supp}(T_{\rm bit})}
   \bigl(n\operatorname{Var}(T_{{\rm bit},j})
                    -\sigma_\varepsilon^2\Omega_{jj}\bigr)_+
 &\le \sum_{j=1}^p
   \bigl(n\operatorname{Var}(T_{{\rm bit},j})
                    -\sigma_\varepsilon^2\Omega_{jj}\bigr)_+\\
 &\le \operatorname{tr}\!\left[
       \{n\operatorname{Cov}(T_{\rm bit})
                          -\sigma_\varepsilon^2\Omega\}_+\right]\\
 &\le Ck_+u_+^{1/3}.
\end{align*}
The second inequality follows from
\eqref{s4:positive-part-variational} by taking the diagonal projection
onto the coordinates with positive diagonal entries. Thus the variance
condition holds for every output support. Together with the common
$\ell_2$ and $\ell_1$ success event and finite second moments, this proves
$\mathcal A_{\rm F}\in\mathcal C_{\rm E}$
for any sufficiently large common accuracy levels.} The communication
bound valid for every input and every realization of the random coins establishes the expected-communication
upper bound in Theorem~4 of the main paper, since the expectation under
every data-generating distribution is bounded by that same cost. The server working-memory
bound is an additional resource guarantee of this implementation. The local
clipping and rounding in \eqref{s4:terminal-estimate} define the final
output of the finite-bit implementation.

{\color{black}For the lower bound, the joint estimation and selected-coordinate variance requirements}
will imply that the centered estimator approximates the normalized
likelihood score. We obtain this approximation by differentiating
expectations with respect to the regression parameter and integrating
against a smooth prior. Lemma~\ref{lem:bits-inner-product} then bounds
the communication needed to attain the resulting mean squared error.

Fix a given public nonempty feature partition $\mathcal M$ and an
admissible estimation protocol $\mathcal A$. Throughout the lower
bound, $\mathcal M$ remains fixed before observing the data, and
$B_{\rm E}(\mathcal A;n,p,D,\mathcal M)$ is the supremum over
the finite-dimensional data-generating distributions with the specified
common bounds
of the expected total number of transmitted bits at
this partition. All expectations average the data and protocol coins.
The lower-bound experiment allows unlimited server memory and independent
public auxiliary variables supplied without communication. Revealing all independent random tapes
makes the protocol deterministic without changing its input law or
its mean communication.

At the fixed partition $\mathcal M$, select one coordinate in each
\textcolor{black}{machine} and denote their set by $S$, so $k=|S|=D$. Take independent standard
Gaussian design columns and standard Gaussian noise. Let the coefficients
in $S$ vary in a fixed positive box $(b_0,b_1)^k$, and set all other
coefficients to zero. Fixed rescaling handles any admissible fixed design
and noise scales. The box lies strictly inside the allowed coefficient bounds.
This family is admissible whenever $D\log p=o(n)$.

{\color{black}Put $u=k\log p/n$. On the joint success event in Section~3.3
of the main paper, the $\ell_2$ error is at most $K_0\sqrt u<b_0$
for all sufficiently large $n$, and hence
$S\subseteq\operatorname{supp}(\widetilde\beta)$. Since $\Omega=I_p$
and the noise variance is one in this family, that event implies
\[
 \sum_{j\in S}\bigl(n\operatorname{Var}(\widetilde\beta_j)-1\bigr)_+
 \le
 \sum_{j\in\operatorname{supp}(\widetilde\beta)}
       \bigl(n\operatorname{Var}(\widetilde\beta_j)-1\bigr)_+
 \le K_vku^{1/3}.
\]
For each fixed parameter, the left-hand side is deterministic because
the variances are unconditional. The joint success event has positive
probability eventually, so this deterministic bound must hold.
The admissibility requirement along every model sequence makes this conclusion
uniform over the parameter box for all sufficiently large $n$.

Coordinatewise clipping of the output to the allowed coefficient interval decreases
its squared distance to the true coefficient and each coordinate variance.
Indeed, for the clipping map $c$ and independent copies $Z,Z'$, its
$1$-Lipschitz property gives
\[
 \operatorname{Var}\{c(Z)\}
 =\tfrac12\mathbb E\{c(Z)-c(Z')\}^2
 \le\tfrac12\mathbb E(Z-Z')^2=\operatorname{Var}(Z).
\]
Write $T$ for the clipped output on $S$ and
$b(\beta)=\mathbb E_\beta T-\beta_S$. Consequently,
\begin{equation}\label{eq:bits-support-variance}
 n\operatorname{tr}\operatorname{Cov}_\beta(T)
 \le k+\sum_{j\in S}
             \bigl(n\operatorname{Var}(\widetilde\beta_j)-1\bigr)_+
 \le k+Cku^{1/3}.
\end{equation}}
The success probability in the $\ell_2$ rate
and \eqref{eq:bits-support-variance} imply
\begin{equation}\label{eq:bits-bias-bound}
 \sup_\beta\|b(\beta)\|_2\le C\sqrt{k\log p/n}.
\end{equation}
On the success event,
$\|T-\mathbb E_\beta T\|_2\ge(\|b(\beta)\|_2-K_0\sqrt{k\log p/n})_+$.
The event has probability at least $1-2\nu$ eventually, so
\[
 (1-2\nu)\bigl(\|b(\beta)\|_2-K_0\sqrt{k\log p/n}\bigr)_+^2
 \le\operatorname{tr}\operatorname{Cov}_\beta(T)\le Ck/n,
\]
which proves \eqref{eq:bits-bias-bound}. Both bounds hold uniformly on
the box eventually. Otherwise, choosing a violating parameter at each
of an infinite sequence of dimensions would contradict the admissibility
requirement along that model sequence.

Choose a smooth product prior $\pi(\beta_S)=\prod_{j\in S}\psi(\beta_j)$,
compactly supported inside the box, with
$\int(\psi')^2/\psi<\infty$. Its Fisher information is $Ck$.
The full-data likelihood score is $S_j=X_j^\top\varepsilon$, with
$\mathbb E_\beta S_j=0$ and $\mathbb E_\beta S_j^2=n$. Since $T$ is bounded
and the Gaussian likelihood is differentiable, differentiation under
the integral gives
\[
 \frac{\partial}{\partial\beta_j}\mathbb E_\beta T_j
 =\mathbb E_\beta(T_jS_j)
 =\mathbb E_\beta\{(T_j-\mathbb E_\beta T_j)S_j\}
 =1+\frac{\partial b_j(\beta)}{\partial\beta_j}.
\]
The bound on $T$ and integrability of the Gaussian score justify this
identity uniformly on compact subsets of the parameter box. Integrating
against $\pi$ and using its compact support to remove the boundary terms yields
\[
 \int\sum_{j\in S}\mathbb E_\beta
 [(T_j-\mathbb E_\beta T_j)S_j]\pi(\beta)\,d\beta
 =k-\int b(\beta)^\top\nabla\pi(\beta)\,d\beta.
\]
By Cauchy--Schwarz and \eqref{eq:bits-bias-bound},
\[
 \begin{aligned}
 \left|\int b(\beta)^\top\nabla\pi(\beta)\,d\beta\right|
 &\le
 \left\{\int\|b(\beta)\|_2^2\pi(\beta)\,d\beta\right\}^{1/2}
 \left\{\int\|\nabla\log\pi(\beta)\|_2^2\pi(\beta)\,d\beta\right\}^{1/2}\\
 &\le Ck\sqrt{\log p/n}.
 \end{aligned}
\]
Expanding the squared error and then applying
\eqref{eq:bits-support-variance} gives
\begin{align*}
 &\int\sum_{j\in S}\mathbb E_\beta
       (T_j-\mathbb E_\beta T_j-S_j/n)^2\pi(\beta)\,d\beta\\
 &\quad=\int\operatorname{tr}\operatorname{Cov}_\beta(T)\pi(\beta)\,d\beta
       -\frac{k}{n}
       +\frac{2}{n}\int b(\beta)^\top\nabla\pi(\beta)\,d\beta\\
 &\quad\le\frac{Ck}{n}\{u^{1/3}+\sqrt{\log p/n}\}.
\end{align*}
Consequently, there is a fixed parameter in the box satisfying
\begin{equation*}
 \sum_{j\in S}\mathbb E_\beta
 \left[T_j-\mathbb E_\beta T_j-S_j/n\right]^2
 \le \frac{Ck}{n}\delta_{\rm E},
 \qquad
 \delta_{\rm E}=u^{1/3}+\sqrt{\log p/n}.
\end{equation*}
Denote this selected parameter by $\beta$ and its original regression
distribution by $P_\beta$. Every cut below uses this same parameter and
distribution. The integration is over admissible fixed parameters; the prior
mixture need not itself belong to the model. For every parameter in the
box its original expected communication is bounded by
$B_{\rm E}(\mathcal A;n,p,D,\mathcal M)$, and hence the selected
distribution is also covered by that bound. If a parameter-prior average of cost
is used, the same assertion follows by integrating this pointwise bound.

For the cut separating the owner of coordinate $j$ from all other
parties, set
$a=\beta_j$, $r^2=\sum_{l\in S\setminus\{j\}}\beta_l^2$,
$Z=\sum_{l\ne j}\beta_lX_l$ and $v=1+a^2+r^2$.
Conditionally on $Y$, a row of $(X_j,Z)$ has covariance
\[
 M=\begin{pmatrix}
 1-a^2/v&-ar^2/v\\-ar^2/v&r^2(1+a^2)/v
 \end{pmatrix}.
\]
Here $\det M=r^2/v$ is bounded below and
$\operatorname{tr}M\le2+b_1^2$. Thus there is a fixed $c_*>0$, independent
of $D$, for which $M-c_*I_2$ is positive definite. Generate a public
Gaussian row matrix $W$ with covariance $M-c_*I_2$, independent of $Y$,
and independent private $U,V\sim N_n(0,I_n)$. The representation
\begin{equation*}
 X_j=\ell_x+\sqrt{c_*}U,\quad
 Z=\ell_z+\sqrt{c_*}V,\quad
 \ell_x=(a/v)Y+W_x,\quad \ell_z=(r^2/v)Y+W_z
\end{equation*}
has exactly the required joint law. The other selected columns can be
reconstructed from $Z\beta_{-j}^\top/r^2$ and an independent Gaussian
residual with row covariance $I-\beta_{-j}\beta_{-j}^\top/r^2$.
Reveal this residual, the columns outside $S$, $Y,W,\beta,\mathbb E_\beta T$
and the random tapes. The isolated \textcolor{black}{machine} can reconstruct its inputs
from $U$, and the merged complement can reconstruct its inputs from $V$.
By construction $U,V$ are independent of all these public auxiliary variables.
The generated original data have exactly law $P_\beta$. Simulating the
original protocol and deleting communication internal to the merged
complement leaves precisely the communication transcript on link $j$. Write
\[
 b_j=\mathbb E_{P_\beta,\mathcal A}\ell_j,\qquad
 b_\beta=\mathbb E_{P_\beta,\mathcal A}\ell_{\mathcal A}.
\]
Thus the expected communication across this cut is $b_j$, averaged over
the public auxiliary variables, data and random tapes. Since every
server--\textcolor{black}{machine} transmission belongs to exactly one link,
including each broadcast recipient's copy, $\sum_jb_j=b_\beta$. If
$b_\beta=\infty$, the desired lower bound is immediate; assume it is finite.

The normalized likelihood score decomposes as
\[
 \frac{S_j}{n}
 =K_j-\sqrt{c_*}\frac{\ell_x^\top V}{n}
       -c_*\frac{U^\top V}{n},\qquad
 K_j=\frac{X_j^\top(Y-aX_j-\ell_z)}n.
\]
The isolated \textcolor{black}{machine} knows $K_j$. The complement sends the scalar
$\ell_x^\top V/n$, clipped at a sufficiently large fixed constant and
rounded on mesh $n^{-2}$. Use a fixed-width encoding, padded if necessary to exactly
$a_n\le C\log n$ transmitted bits on every input, including its control
and framing fields. This is the only extra communication in this cut.
The scalar has exponentially small clipping loss, because
$\operatorname{Var}(\ell_{x,i})=1-c_*$ and $\ell_x$ is independent of $V$.
The same is true of $S_j/n$ under the original law. Clipping the estimate
$T_j-\mathbb E_\beta T_j$ to a fixed interval therefore adds only
$Ce^{-cn}$ to its squared error. The resulting local decoder of
$U^\top V/n$ has error
\[
 d_j\le C\mathbb E_\beta
 (T_j-\mathbb E_\beta T_j-S_j/n)^2+Cn^{-4}+Ce^{-cn}.
\]
Consequently $k^{-1}\sum_jnd_j\le C\delta_{\rm E}$. The augmented
two-party protocol has expected communication $\mu_j=b_j+a_n$.
With $\mu=\sum_j\mu_j$, all expectations under $P_\beta$ therefore satisfy
\begin{equation*}
 \mu=b_\beta+ka_n,\qquad
 b_\beta\le B_{\rm E}(\mathcal A;n,p,D,\mathcal M).
\end{equation*}
Apply Lemma~\ref{lem:bits-inner-product} on every cut. Jensen's inequality
for $-\log$ and the concavity of $g$ give
\[
 \frac{kn}{2}\log_2\frac1{C\delta_{\rm E}}
 \le\sum_{j\in S}\{\mu_j+g(\mu_j)\}
 \le\mu+kg(\mu/k)\le2\mu+k,
\]
where the last inequality is the coarser bound from
Lemma~\ref{s4:expected-transcript-entropy}. All $b_j$ are expectations
under the single selected distribution $P_\beta$. Different Gaussian
representations of the cuts do not change that distribution, so no sum of costs
under different parameters or different data-generating distributions is used.
Since $a_n\le C\log n$ and
$\delta_{\rm E}\le C(D\log p/n)^{1/3}$, this proves
\begin{equation}\label{eq:bits-fine-cut-lower}
 B_{\rm E}(\mathcal A;n,p,D,\mathcal M)
 \ge b_\beta
 \ge cDn\log\frac{n}{D\log p}-CDn.
\end{equation}

The lower bound in \eqref{eq:bits-fine-cut-lower} need not supply
the full logarithmic order when its logarithm grows slowly. We now
apply Lemma~\ref{lem:bits-query-tradeoff} using additional target
coordinates. Their likelihood scores will provide the required bound
on $\mathbb E\|G^\top\mathbb E(\varepsilon\mid G,Y_0,\Pi,C)\|_2^2$.

Keep the same given partition $\mathcal M$. For sufficiently large
$D$, put $q=\lfloor D/4\rfloor$. Select one coordinate in each of $q$
source \textcolor{black}{machines} and each of $q$ distinct target \textcolor{black}{machines}. Nonemptiness
of the given blocks is sufficient for this selection. Use independent standard Gaussian
columns and noise. The source coefficients are fixed positive constants
$b_i$, and the target coefficients $\vartheta\in\mathbb R^q$ vary in a
fixed positive box. The remaining coefficients are zero. The true
sparsity is $k=2q<D$, and $u=k\log p/n\to0$.

Merge all non-source \textcolor{black}{machines} with the server and reveal the
independent columns outside the selected coordinates and all random tapes.
Let $V$ be the $n\times q$ target design.
The merged server can reconstruct every original target output from
$Z_0=(V,Y,\Pi,C)$, where $\Pi$ records messages exchanged between the
source machines and the merged server. Thus no
communication to collect source outputs is assumed. Clip target outputs
to the allowed coefficient interval and call the resulting vector $T_T$.
{\color{black}On the joint success event, all target coordinates are selected
for sufficiently large $n$. The argument leading
to \eqref{eq:bits-support-variance}, which uses the unconditional
coordinate variances, therefore applies to this subset of the true support
with upper bound $Cku^{1/3}$ on their summed positive excess. Together with the bias
argument in \eqref{eq:bits-bias-bound}, it gives}
\[
 n\operatorname{tr}\operatorname{Cov}(T_T)\le q+Cku^{1/3},\qquad
 \|\mathbb E_\vartheta T_T-\vartheta\|_2
         \le C\sqrt{k\log p/n}.
\]
For $S_T=V^\top\varepsilon$, conditional least squares gives
\[
 L(\vartheta):=\mathbb E\|S_T-\mathbb E(S_T\mid Z_0)\|_2^2
 \le\mathbb E\|S_T-n(T_T-\mathbb E T_T)\|_2^2.
\]
Integrate over a fixed-width smooth product prior $\pi$ on the target box,
and put $b_T(\vartheta)=\mathbb E_\vartheta T_T-\vartheta$.
The likelihood-score identity and integration by parts used above give
\[
 \int\mathbb E_\vartheta
   \{(T_T-\mathbb E_\vartheta T_T)^\top S_T\}\pi(\vartheta)\,d\vartheta
 =q-\int b_T(\vartheta)^\top\nabla\pi(\vartheta)\,d\vartheta.
\]
Here $\mathbb E\|S_T\|_2^2=nq$, and the last integral has absolute
value at most $C\sqrt{kq\log p/n}$. Expanding
$\|S_T-n(T_T-\mathbb E T_T)\|_2^2$ and using the preceding covariance
bound consequently yields
\begin{equation}\label{eq:bits-target-fisher-loss}
 \int L(\vartheta)\pi(\vartheta)\,d\vartheta
 \le Cnku^{1/3}+Cn\sqrt{kq\log p/n}=o(nq).
\end{equation}
Choose a fixed $\vartheta_*$ attaining this bound and write
$P_{\vartheta_*}$ for its original regression distribution. Every deterministic
parameter in the prior support defines an admissible distribution at the fixed
$\mathcal M$, so the selected distribution satisfies
\[
 b_{\vartheta_*}:=
 \mathbb E_{P_{\vartheta_*},\mathcal A}\ell_{\mathcal A}
 \le B_{\rm E}(\mathcal A;n,p,D,\mathcal M).
\]
This uses the supremum over data-generating distributions directly. It
does not presume that the prior mixture is a single data-generating
distribution: if needed, its mean cost is bounded
by integrating the displayed pointwise bound. An infinite value of
$b_{\vartheta_*}$ already proves the desired lower bound.

Only after this selection reveal $\vartheta_*$ and
$A=V\vartheta_*$ to all parties. There is no parameter differentiation
in an experiment containing this parameter-dependent additional
information. For the remainder of the reduction write
$\vartheta=\vartheta_*$.

Let $Q_\vartheta$ have orthonormal columns spanning $\vartheta^\perp$.
Then $G=VQ_\vartheta$ is an $n\times(q-1)$ standard Gaussian matrix,
independent of $A$, the source columns, noise, remaining columns and random tapes. The
server can reconstruct
$V=A\vartheta^\top/\|\vartheta\|_2^2+GQ_\vartheta^\top$.
Subtracting $A$ from the public response gives
$Y_0=\sum_{i=1}^q b_iX_i+\varepsilon$. This is the experiment in
Lemma~\ref{lem:bits-query-tradeoff} with $m=q$, $r=q-1$ and independent
public auxiliary variable $A$ added to $C$. The original protocol ignores
this additional information and is simulated with the same messages and
outputs. Deleting messages internal to the merged party only reduces
its communication on each input and random tape. Hence the expected
communication between the source machines and the merged server satisfies
\begin{equation}\label{eq:bits-query-cost-law}
 \mu=\mathbb E_{P_{\vartheta_*},\mathcal A}\ell_{\rm cross}
 \le b_{\vartheta_*}
 \le B_{\rm E}(\mathcal A;n,p,D,\mathcal M).
\end{equation}
This expectation averages over $A$. Gaussian rotation and subtraction
preserve the original unconditional distribution $P_{\vartheta_*}$.
Adding information and taking orthogonal contrasts can only decrease
the conditional mean-square loss in \eqref{eq:bits-target-fisher-loss}.
Therefore
\[
 \mathbb E\|G^\top\mathbb E(\varepsilon\mid G,Y_0,\Pi,C,A)\|_2^2
       \ge n(q-1)-o(nq)\ge\tfrac12 n(q-1)
\]
eventually. Applying the expected-length query lemma and
\eqref{eq:bits-query-cost-law}, with $q$ proportional to $D$, gives
\begin{equation}\label{eq:bits-coarse-query-lower}
 B_{\rm E}(\mathcal A;n,p,D,\mathcal M)
 \ge cDn\log D-CDn.
\end{equation}
All target outputs can be reconstructed within the merged party, so
the reduction does not transmit source outputs or additional statistics.
The auxiliary public variables and the observations $A_i(q)$ introduced
in the proof of Lemma~\ref{lem:bits-query-tradeoff} add no messages to
the simulated protocol.

Both \eqref{eq:bits-fine-cut-lower} and
\eqref{eq:bits-coarse-query-lower} bound the same supremum over
data-generating distributions
$B_{\rm E}(\mathcal A;n,p,D,\mathcal M)$ at the given partition.
The distributions establishing these two bounds may differ. Taking the maximum of the
two bounds, and using $\max\{a,b\}\ge(a+b)/2$, gives for growing $D$
\[
 B_{\rm E}(\mathcal A;n,p,D,\mathcal M)
 \ge cDn\left[\log D+\log\frac{n}{D\log p}\right]-CDn
 =cDn\log\frac{n}{\log p}-CDn.
\]
This combines two lower bounds on the same supremum; it does not sum
link costs evaluated under different distributions. The inner-product argument
evaluates all link costs under the selected $P_\beta$, and the argument
using Lemma~\ref{lem:bits-query-tradeoff} evaluates them under the selected
$P_{\vartheta_*}$.

Assumption 1.a gives $\log(n/\log p)\ge\delta\log n$ for its fixed
$\delta>0$. The lower-bound constant may depend on $\delta$. For $D$
below the fixed threshold required by the query lemma,
\eqref{eq:bits-fine-cut-lower} alone gives the same order. Consequently,
for every admissible estimation protocol and every given public
nonempty partition sequence $\mathcal M_n$,
\[
 \liminf_{n\to\infty}
 \frac{B_{\rm E}(\mathcal A;n,p,D,\mathcal M_n)}
      {Dn\log n}\ge c_\delta>0
\]
along every admissible dimension sequence with
$2\le D\le p$ and $D\log p=o(n)$. The statistical guarantees are used
at the actual sparsity of each Gaussian distribution used above, with
the original common accuracy constants. The protocol is not supplied
with the sparsity or the support.
The starting index may depend on the protocol and the dimension and
partition sequences, while $c_\delta$ depends only on the common model,
accuracy and risk constants and $\delta$. Limits are taken for each
protocol before taking the infimum, as in the main paper; no interchange
with a pointwise finite-dimensional infimum or uniform starting index
over protocols is used. The finite-precision realization above has the
stronger pathwise upper bound $CDn\log n$, and hence the same expected
upper bound at this $\mathcal M$. This proves the expected-communication
version of Theorem~4 of the main paper.
\end{pf}

\subsection{Finite-bit implementation of the score algorithm}
\label{s4:score-upper}
We now turn to scores constructed from the design alone.
Algorithm~\ref{alg:supp-finite-score} implements the proximal gradient
iteration for the dual problem in \eqref{eq:supp_sum_score_iteration},
using the quantization and encoding scheme of
Lemma~\ref{s4:relative-codec}. The target $j$, the feature partition
and the update schedule are public. Write $N=np$, $H=\log p$ and
$A=X/\sqrt n$, and set
$\lambda=C_\lambda\sqrt{H/n}$ and $\gamma=C_\mu^{-1}n^{-1/2}$,
where $C_\mu>0$ is fixed. Choose the fixed dyadic step $\alpha$ sufficiently small, then $C_\lambda$ sufficiently
large, and finally a sufficiently small fixed dyadic relative error tolerance
$\varepsilon$ and a sufficiently large fixed $C_K$ as in the analysis below.
The local arithmetic uses the grid
\begin{equation*}
 h=2^{-\lceil64\log_2N\rceil},\qquad \zeta=h^2.
\end{equation*}
As in the preceding implementation, $Q_d$ uses private randomness
and $Q_{\mathrm{down}}$ is deterministic; both use the base lattice
$\zeta\mathbb Z^n$ and relative error tolerance $\varepsilon$.
Here $\mathcal T(\cdot,\tau)$ is the soft thresholding map applied coordinatewise and $e_{j,d}$ is
the restriction of $e_j$ to $\mathcal M_d$.

\begingroup
\renewcommand{\baselinestretch}{1}\small
\begin{breakablealgorithm}{Finite-bit implementation of the score algorithm}
\label{alg:supp-finite-score}
\begin{algorithmic}[1]
\setlength{\itemsep}{2pt}
\Require Local blocks $X_{\mathcal M_d}$, $d=1,\ldots,D$; public target
$j$, partition $\{\mathcal M_d\}_{d=1}^D$, dimensions $n,p$ and
constants $\alpha,\varepsilon,C_\lambda,C_\mu,C_K$ as specified above.
\Ensure The server's score vector $\widehat\theta_j$.
\State Round $\lambda$ and $\gamma$ to their nearest $h$-grid values
$\widetilde\lambda$ and $\widetilde\gamma$.
\If{$\log_2\log_2(4np)>n$ or $\min(\widetilde\lambda,\widetilde\gamma)\le0$}
  \State Return $\widehat\theta_j=0$ without communication and terminate.
\EndIf
\State Each machine clips $A_d$ entrywise to $[-N^2,N^2]$ and rounds to
the nearest $h$-grid values, obtaining $\widetilde A_d$.
\State Set $K=\lceil C_K\log n\rceil$. Each machine sets
$b_d=0$, $\widehat f_d=0$; the server sets $\widehat F=0$;
all nodes set $\overline G=0$.
\For{$k=0,\ldots,K-1$}
  \ForAll{machines $d=1,\ldots,D$ in parallel}
    \State Using the same preceding $\overline G$, compute the proposal
    \begin{equation}
     v_d=\mathcal T\!\left(
       (1-\alpha\widetilde\gamma)b_d
              -\alpha\widetilde A_d^\top\overline G+\alpha e_{j,d},\,
       \alpha\widetilde\lambda
     \right).
     \label{eq:s4-score-finite-proposal}
    \end{equation}
    \State Clip $v_d$ coordinatewise to $[-N^4,N^4]$ and round toward zero
    to the $h$-grid, obtaining $b_d^+$.
    \State Compute the local fitted vector exactly on the $h^2$ lattice
    \begin{equation*}
     f_d^+=\widetilde A_d b_d^+.
    \end{equation*}
  \EndFor
  \ForAll{machines $d=1,\ldots,D$ in the fixed public order}
    \State Send the encoded increment
    $\Delta_d=Q_d(f_d^+-\widehat f_d)$ to the server.
    \State Machine $d$ sets $\widehat f_d\leftarrow\widehat f_d+\Delta_d$
    and $b_d\leftarrow b_d^+$; the server sets
    $\widehat F\leftarrow\widehat F+\Delta_d$.
  \EndFor
  \State The server broadcasts the encoded increment
  $\Delta=Q_{\mathrm{down}}(\widehat F-\overline G)$;
  all nodes set $\overline G\leftarrow\overline G+\Delta$.
\EndFor
\State Return the server's final value $\widehat\theta_j=\overline G_K$.
\end{algorithmic}
\end{breakablealgorithm}
\endgroup

All proposals in an iteration are fixed before its uploads begin.
Each machine stores its own reconstructed vector $\widehat f_d$;
the server retains only $\widehat F=\sum_d\widehat f_d$ and
$\overline G$, processing one uploaded vector at a time.
Every recipient's copy of a broadcast is counted. All local products
and sums are finite rational operations requiring $\mathcal O(\log N)$ bits
per scalar. Rounding toward zero cannot enlarge support, and the
updates involve no support size test, support selection or
data dependent stopping rule. The initial zero output checks use
only public dimensions and are eventually inactive along every
sequence in the theorem.

For the accuracy analysis, let $q=q_n$ be the maximum support size
covered by the eigenvalue bounds in
Lemma~\ref{lem:supp_score_design}, and retain its constants
$\kappa,h_0,B$. On its stated event, the eigenvalues of
$A_I^\top A_I$ lie in $[\kappa,h_0]$ for $|I|\le q$.
The proof of Lemma~\ref{lem:supp_score_properties} gives, with
$B_b=B/\sqrt\kappa$,
\begin{equation}\label{s4:score-exact-bounds}
 \|b_j^\dagger\|_2\le B_b,\qquad
 \|\theta_j^\dagger\|_2\le B,\qquad
 \|A^\top\theta_j^\dagger-e_j\|_\infty
       \le\lambda+\gamma B_b.
\end{equation}
If $q<p$, its proof also gives
$\|b_j^\dagger\|_0\le\lfloor q/3\rfloor$; if $q=p$, the
eigenvalue bounds apply on the full space. These bounds depend only
on the common design bounds and the fixed tuning constants.
For sufficiently large $n$, $\widetilde\gamma>0$ and
$0\leq1-\alpha\widetilde\gamma\leq1$.
We first bound communication and memory for every input and every
realization of the private randomness, and then establish accuracy
using these properties of the exact optimizer.

\begin{lemma}[Worst-case communication and memory bounds]
\label{lem:s4-score-pathwise-resources}
For every input matrix and every realization of the private coins,
each complete update costs
\[
 \mathcal O\!\left(D\{n+\log\log(2N)\}\right)
\]
bits. The server uses $\mathcal O(n)$ words of $\mathcal O(\log N)$ bits. Under the stated
growth condition, the update cost is $\mathcal O(Dn)$. These bounds hold without
any statistical event or data dependent stopping rule.
\end{lemma}

\begin{pf}[Proof of Lemma~\ref{lem:s4-score-pathwise-resources}]
On every input, the clipping bounds give
\[
 |f_{d,i}|\leq p_dN^6,\qquad
 \|f_d\|_2\leq M_d:=\sqrt n\,p_dN^6,
 \qquad p_d=|\mathcal M_d|.
\]
By \eqref{s4:relative-error},
\[
 \|\widehat f_d^+\|_2
 \leq(1+\varepsilon)M_d+\varepsilon\|\widehat f_d\|_2.
\]
Starting from zero, both $\widehat f_d$ and $z_d=f_d^+-\widehat f_d$
have norm at most $C_\varepsilon M_d$.
Every partial streamed aggregate is consequently
bounded by $C\sqrt n\,pN^6$, a fixed polynomial in $N$. The analogous
recursion
\[
 \|\overline G^+\|_2
 \leq(1+\varepsilon)\|\widehat F^+\|_2
                  +\varepsilon\|\overline G\|_2
\]
bounds both $\overline G$ and $u=\widehat F^+-\overline G$ by
another fixed polynomial in $N$.

All these vectors lie on $h^2\mathbb Z^n$. Their range and denominator
require $O(\log N)$ bits per scalar. The exponent specifying the
quantization step size is bounded by $C\log N$, so its encoding
costs $O(\log\log(2N))$ bits. Apply
Lemma~\ref{s4:relative-codec} to the $D$ uploads and $D$ copies of
the downlink. Since $H=\log p\le n^{1-\delta}$ under
Assumption 1.a, $\log\log(2N)=O(\log n)=O(n)$.

The server stores $\widehat F$, $\overline G$, one streaming vector,
and a constant number of counters and norm accumulators. Norm
accumulation and integer comparisons also use a fixed multiple of
$\log N$ bits. No per-\textcolor{black}{machine} table, feature-dimensional vector,
support heap, Gram matrix, or shared random matrix is stored.
If the target index is not part of the public problem specification,
its initial $O(D\log p)$ transmission cost is absorbed by $O(Dn)$.
\end{pf}

We analyze the numerical protocol relative to the original exact
optimizer $b_j^\dagger$, not merely the optimizer of a quantized
objective. Suppress $j$ below. In the branch $q<p$ put
$m=\lfloor q/3\rfloor$; when $q=p$, put $m=p$.
Let
\[
 E=\|b-b^\dagger\|_2,\qquad
 d=\|\overline G-\widetilde A b\|_2,\qquad
 F=\left(\sum_d\|\widehat f_d-f_d\|_2^2\right)^{1/2}.
\]
The symbol $d$ in this display denotes a nonnegative error magnitude;
machine subscripts in sums continue to denote machine indices.

The resource bound is independent of accuracy. We now show that the
numerical perturbations preserve the bound on support size and the
contraction of the coefficient error.

\begin{lemma}[Sparsity preservation and coefficient error contraction]
\label{lem:s4-score-perturbed-prox}
Work on the event of Lemma~\ref{lem:supp_score_design} and suppose the
input clipping is inactive. Choose
$0<\alpha\leq(h_0+1)^{-1}$, put $R_0=B_b+1$, and suppose
$E\leq R_0$, $d\leq R_0$.
In the branch $q<p$, also suppose $\|b\|_0\leq m$.
For sufficiently large fixed $C_\lambda$, the proposal $v$ in
\eqref{eq:s4-score-finite-proposal} and its rounded output $b^+$
satisfy $\|v\|_0\le m$ and $\|b^+\|_0\le m$.
Coefficient clipping is inactive, and
\begin{equation}
 E^+\leq\rho E+C_e d+r_N,\qquad
 \rho=1-\alpha\kappa\in(0,1),\qquad r_N=C N h.
 \label{eq:s4-score-perturbed-contraction}
\end{equation}
In the branch $q=p$, the same inequality holds without any support
restriction on the iterates.
\end{lemma}

\begin{pf}[Proof of Lemma~\ref{lem:s4-score-perturbed-prox}]
Since the input clipping is inactive,
\[
 \nu:=\|\widetilde A-A\|_{\mathrm{op}}
 \leq\sqrt N h.
\]
The one-column upper bound gives $\|A\|_{\mathrm{op}}\leq\sqrt{ph_0}$.
Thus
\begin{equation}
 \|\widetilde A^\top\widetilde A-A^\top A\|_{\mathrm{op}}
 \leq2\sqrt{ph_0}\nu+\nu^2\leq C N h.
 \label{eq:s4-score-input-perturbation}
\end{equation}
For large $n$, the eigenvalue perturbation bound gives
\[
 \lambda_{\max}(\widetilde A_I^\top\widetilde A_I)
 \le h_0+CNh\le h_1:=2h_0,\qquad |I|\le q.
\]
Also $\|b\|_2\leq B_b+R_0=2B_b+1$.

In the sparse branch, write $u$ for the unthresholded proposal in
\eqref{eq:s4-score-finite-proposal}. For any $m$-coordinate set $I$, the
union of $I$ and the old support has size at most $2m$. Hence
\begin{align}
 \|u_I\|_2
 &\leq(1+\alpha h_1)\|b\|_2
                     +\alpha+\alpha\sqrt{h_1}\,d \notag\\
 &\leq(1+\alpha h_1)(2B_b+1)
                     +\alpha+\alpha\sqrt{h_1}R_0.
 \label{eq:s4-score-candidate-support-count}
\end{align}
Choose $C_\lambda$ with a strict fixed margin so that
\begin{equation}
 \alpha\widetilde\lambda\sqrt m
 >(1+\alpha h_1)(2B_b+1)+\alpha+\alpha\sqrt{h_1}R_0
 \label{eq:s4-score-support-margin}
\end{equation}
eventually. This is possible because
$m\lambda^2\to(c_0/3)C_\lambda^2$ and
$h/\lambda\to0$. If $v=\mathcal T(u,\alpha\widetilde\lambda)$ had at least
$m$ nonzero coordinates, selecting $m$ of them would contradict
\eqref{eq:s4-score-candidate-support-count}--\eqref{eq:s4-score-support-margin}.
Local clipping and rounding toward zero cannot enlarge this support.
Thus $\|v\|_0\le m$ and $\|b^+\|_0\le m$ are established
before the contraction argument is applied.

Let $T=\operatorname{supp}(v)\cup\operatorname{supp}(b^\dagger)$,
and let $U$ also include the old support. Then $|U|\leq3m\leq q$.
Restrict nonexpansiveness of soft thresholding first to the two output
supports $T$, and then enlarge to $U$. The original fixed point uses
threshold $\alpha\lambda$; changing it to
$\alpha\widetilde\lambda$ costs at most $\alpha\sqrt{2m}\,h$ on $T$.
The matrix and ridge perturbations cost at most $C N h$ by
\eqref{eq:s4-score-input-perturbation}, and the fitted-vector error costs at
most $\alpha\sqrt{h_1}\,d$. The remaining linear map is
\[
 I_U-\alpha(A_U^\top A_U+\gamma I_U),
\]
whose norm is at most $1-\alpha\kappa$ by the choice of $\alpha$.
Consequently,
\[
 \|v-b^\dagger\|_2
 \leq(1-\alpha\kappa)E+C_e d+C N h.
\]
The individual proposals have bounded magnitude on the assumed radius:
the one-column bound and
$\|\overline G\|_2\leq\sqrt{h_1}\|b\|_2+d$
bound each entry of $u$ by a fixed constant. Thus the $N^4$ clipping is
inactive. Rounding toward zero costs at most $\sqrt m\,h$, which is
absorbed by $C N h$.

When $q=p$, the same calculation uses the eigenvalue bounds for
$A^\top A$ and nonexpansiveness on $\mathbb R^p$. The threshold and
coefficient-rounding errors are at most $C\sqrt p\,h\leq C N h$.
No support counting is required.
\end{pf}

Coefficient contraction still depends on the reconstructed score,
whose error is coupled to the local caches. We therefore control these
three quantities together so that communication errors do not accumulate.

\begin{lemma}[Joint contraction of the three error quantities]
\label{lem:s4-score-three-state}
Under the conditions of Lemma~\ref{lem:s4-score-perturbed-prox}, choose
$\tau\in(\rho,1)$. There are fixed constants $w\geq1$ and
$\varepsilon\in(0,1/4)$ such that, for
\[
 V=E+F+w d,
\]
one update with quantized communication satisfies
\begin{equation}
 V^+\leq\tau V+C_w r_N
 \label{eq:s4-score-three-state-contraction}
\end{equation}
except on an event of conditional probability at most $2e^{-cn}$,
given the data and the state before the current uploads.
Moreover, the local cache error bound established in the proof holds on every realization of the private randomness.
\end{lemma}

\begin{pf}[Proof of Lemma~\ref{lem:s4-score-three-state}]
Let $a_d=\widehat f_d-f_d$ and, after computing the new coefficients,
put
\[
 z_d=f_d^+-\widehat f_d
     =\widetilde A_d(b_d^+-b_d)-a_d,\qquad
 U_z=\left(\sum_d\|z_d\|_2^2\right)^{1/2}.
\]
The upper eigenvalue bound on the disjoint \textcolor{black}{machine} blocks gives
$\sum_d\|\widetilde A_d(b_d^+-b_d)\|_2^2
\le h_1\|b^+-b\|_2^2$. The triangle inequality therefore yields
\begin{equation}
 U_z\leq\sqrt{h_1}\|b^+-b\|_2+F
      \leq C(E+E^+)+F.
 \label{eq:s4-score-upload-energy}
\end{equation}
When $q=p$, the full matrix eigenvalue bound gives the same inequality.
The updated reconstruction satisfies
$\widehat f_d^+=\widehat f_d+Q_d(z_d)$, so
$a_d^+=\widehat f_d^+-f_d^+=Q_d(z_d)-z_d$. Hence
\begin{equation}
 F^+\leq\varepsilon U_z
 \label{eq:s4-score-local-cache-error}
\end{equation}
on every realization.

Condition on the complete data and pre-upload state, including the
new coefficients and all chosen quantization step sizes $\ell_d$. The current
upload errors are centered and independent over coordinates and
\textcolor{black}{machines}. Exactly transmitted vectors have zero error, and
\[
 \sum_d\ell_d^2\leq\frac{\varepsilon^2U_z^2}{n}.
\]
Each row sum $\sum_d a_{d,i}^+$ is consequently sub-Gaussian with
parameter at most $C\varepsilon U_z/\sqrt n$. The row sums are
conditionally independent. Exponential moments of their squares and
Markov's inequality give, for a fixed sufficiently large $C_A$,
\begin{equation}
 \Pr\!\left\{
  \left\|\sum_d a_d^+\right\|_2>C_A\varepsilon U_z
      \,\middle|\,X,\text{pre-upload state}
 \right\}\leq2e^{-cn}.
 \label{eq:s4-score-aggregate-upload}
\end{equation}
The assertion is automatic if $U_z=0$. The constants are independent
of $D$; no union bound over \textcolor{black}{machines} is taken.

Since $\widehat F^+=\widetilde A b^++\sum_d a_d^+$, the vector
$u=\widehat F^+-\overline G$ satisfies
\[
 u=\widetilde A(b^+-b)+\sum_d a_d^+
                       -(\overline G-\widetilde A b).
\]
On the complement of \eqref{eq:s4-score-aggregate-upload}'s failure event,
the deterministic downlink relative bound gives
\begin{align}
 d^+
 &\leq(1+\varepsilon)\left\|\sum_d a_d^+\right\|_2
       +\varepsilon\sqrt{h_1}\|b^+-b\|_2+\varepsilon d \notag\\
 &\leq C\varepsilon(E+E^++F+d).
 \label{eq:s4-score-downlink-error}
\end{align}
The downlink is treated conditionally on the actual uploads; no
independence between uplink and downlink errors is asserted.

Substituting \eqref{eq:s4-score-perturbed-contraction} into
\eqref{eq:s4-score-upload-energy}--\eqref{eq:s4-score-downlink-error} yields
\[
 E^+\leq\rho E+C_e d+r_N,\qquad
 F^+\leq C_0\varepsilon(E+F+d+r_N),\qquad
 d^+\leq C_0\varepsilon(E+F+d+r_N).
\]
First choose $w\geq1$ with $C_e<\tau w/2$. Then choose the fixed
dyadic $\varepsilon>0$ small enough that
\[
 C_0(1+w)\varepsilon
 \leq\frac12\min\{\tau-\rho,\tau,\tau w-C_e\}.
\]
Writing $\delta_\varepsilon=C_0(1+w)\varepsilon$, the three
recursions give
\[
 \begin{split}
 E^++F^++wd^+
 &\le (\rho+\delta_\varepsilon)E
       +\delta_\varepsilon F
       +(C_e+\delta_\varepsilon)d
       +(1+\delta_\varepsilon)r_N\\
 &\le \tau(E+F+wd)+C_wr_N.
 \end{split}
\]
This proves \eqref{eq:s4-score-three-state-contraction}.
\end{pf}

Iterating \eqref{eq:s4-score-three-state-contraction} over the
prescribed schedule gives a bound on $E_K+F_K+wd_K$. We combine it
with Lemma~\ref{lem:s4-score-pathwise-resources} and the properties
of $\theta_j^\dagger$ to obtain the following result.

\begin{prop}[Finite-bit score construction by the dual proximal gradient method]
\label{thm:s4-score-dual-total-bits}
Under Assumptions~1.b and 1.d and the dimension bound
$\log p\le n^{1-\delta}$ in Assumption 1.a, choose fixed $\alpha$
sufficiently small, then fixed $C_\lambda$ sufficiently large and fixed relative error
tolerance $\varepsilon$ as above. There is a fixed $C_K$ such that the
implementation in Algorithm~\ref{alg:supp-finite-score} executes
$K=\lceil C_K\log n\rceil$ proximal gradient updates and returns the
actual server score $\widehat\theta_j=\overline G_K$ with
\begin{equation}
 \|\widehat\theta_j-\theta_j^\dagger\|_2\leq Cn^{-4}
 \label{eq:s4-score-decoded-score-distance}
\end{equation}
on an event with probability tending to one.
For every input and every realization of its private coins, its total
communication is at most $C Dn\log n$ bits per target and its
server working memory is $\mathcal O(n)$ words of $\mathcal O(\log(np))$ bits.

The computed scores satisfy
\begin{align}
 \|A^\top\widehat\theta_j-e_j\|_\infty
     &\leq\lambda+Cn^{-1/2},
       \label{eq:s4-score-final-calibration}\\
 \big(\|\widehat\theta_j\|_2^2-\Omega_{jj}\big)_+
     &=o_p(n^{-1/2}),\qquad p\to\infty,
       \label{eq:s4-score-final-positive-variance}\\
 \|\widehat\theta_j\|_\infty
     &=O_p\!\left(\sqrt{\frac{\log n}n}\right).
       \label{eq:s4-score-final-row}
\end{align}
The first inequality holds on an event with probability tending to one.
For bounded $p$, the right side of
\eqref{eq:s4-score-final-positive-variance} is $O_p(n^{-1/2})$.
For a target set $G$, the same statements hold uniformly over $j\in G$,
with $\log n$ replaced by $\log(n|G|)$ in the row bound. Processing
targets sequentially multiplies communication by $|G|$ and preserves
the $\mathcal O(n)$ server memory bound.
\end{prop}

\begin{pf}[Proof of Proposition~\ref{thm:s4-score-dual-total-bits}]
Input clipping is inactive with probability tending to one, as the
coordinate sub-Gaussian bound gives
\[
 \Pr\{\max_{i,k}|A_{ik}|>N^2\}
 \leq2N\exp(-c nN^4)=o(1).
\]
Intersect its complement with the event in
Lemma~\ref{lem:supp_score_design}. Initially $b=0$, all caches vanish, and
$V_0=\|b^\dagger\|_2\leq B_b$.
Lemma~\ref{lem:s4-score-perturbed-prox} establishes the bound on each new support size before
Lemma~\ref{lem:s4-score-three-state} is applied. Since
$r_N=CNh\leq CN^{-63}$, the radius $V\leq R_0=B_b+1$ is invariant
for sufficiently large $n$ whenever the current upload event succeeds.
This proves, by induction, support control and the inactivity of
coefficient clipping on the same event.

The conditional bound \eqref{eq:s4-score-aggregate-upload} is valid for
every pre-upload state. A sequential union bound over the prescribed
$K$ updates therefore adds at most $2Ke^{-cn}$ to the failure
probability. On the resulting event,
\[
 V_K\leq\tau^K B_b+\frac{C_w r_N}{1-\tau}.
\]
Choose fixed $C_K$ sufficiently large that $\tau^K\leq n^{-4}$.
Then $E_K+d_K\leq Cn^{-4}$. As
$\|\widetilde A-A\|_{\mathrm{op}}\leq\sqrt N h$,
\[
 \begin{split}
 \|\overline G_K-Ab^\dagger\|_2
 &\leq d_K+\|A(b_K-b^\dagger)\|_2
                   +\|(\widetilde A-A)b_K\|_2\\
 &\leq d_K+\sqrt{h_0}E_K
                   +\sqrt N h(2B_b+1)
 \leq Cn^{-4}.
 \end{split}
\]
This proves \eqref{eq:s4-score-decoded-score-distance} for the actual decoded
server output. The protocol still executes all $K$ updates when any of
these statistical events fail.

Each column of $A$ has norm at most $\sqrt{h_0}$ on the common event.
Thus \eqref{eq:s4-score-decoded-score-distance} and
\eqref{s4:score-exact-bounds} imply
\eqref{eq:s4-score-final-calibration}; the exact optimizer's row bound
\eqref{eq:supp_score_loo_optimizer} gives \eqref{eq:s4-score-final-row}.
For $p\to\infty$, \eqref{eq:supp_score_optimizer_variance} and
\eqref{eq:s4-score-decoded-score-distance} give
\[
 \begin{split}
 \|\widehat\theta_j\|_2^2
 &\le \|\theta_j^\dagger\|_2^2
       +2\|\theta_j^\dagger\|_2
          \|\widehat\theta_j-\theta_j^\dagger\|_2
       +\|\widehat\theta_j-\theta_j^\dagger\|_2^2\\
 &\le \Omega_{jj}-\frac{\lambda}{4C_\Sigma}+Cn^{-4}
 \le \Omega_{jj}
 \end{split}
\]
eventually, because $\lambda\ge C/\sqrt n$. Thus
$(\|\widehat\theta_j\|_2^2-\Omega_{jj})_+=0$ on an event whose
probability tends to one, which proves
\eqref{eq:s4-score-final-positive-variance}. For bounded $p$, transfer the
$O_p(n^{-1/2})$ statement of Lemma~\ref{lem:supp_score_properties} directly.

For several targets, the additional upload failure probability is at
most $2|G|Ke^{-cn}=o(1)$ since $\log|G|\leq\log p=o(n)$.
All exact-optimizer events and bounds above are already uniform over
the targets. No independence across target-specific runs is required
for this union bound.

Finally, Lemma~\ref{lem:s4-score-pathwise-resources} gives $O(Dn)$ transmitted
bits for every update, independent of the statistical events. Summing
over the deterministic $K=O(\log n)$ schedule proves the claimed
communication bound for every input and every realization of the
private randomness, together with the server-memory bound.
\end{pf}

\subsection{Noise recovery and proof of Theorem 5}
\label{subsec:proof-theorem5}
The finite-bit score construction gives the upper bound. For the lower
bound, we first control the probability of reconstructing Gaussian
noise when the total communication is bounded by a fixed number of
bits. In the proof of Theorem~5, we truncate a protocol with bounded
expected communication and include the control and termination
messages in the cost of the resulting protocol.

The following inequality counts the entire transcript and allows
arbitrary interaction. Its recipient has no private source vector,
a condition that remains essential even with a single source.

\begin{lemma}[Noisy sum with a designated recipient]
\label{s4:sharp-young-sum}
Let $U_1,\ldots,U_K$ and $z$ be independent, with
$U_i\sim N_n(0,vI_n)$, $z\sim N_n(0,I_n)$, $v=\kappa_0/K>0$,
and let
\[
 Y_0=\sum_{i=1}^K U_i+z
\]
be public. Source $i$ initially knows $U_i$.
A designated server reconstructs $\widehat z$ using an interactive
binary protocol that terminates and transmits at most $B$ bits on
every input and every realization of its randomness.
Independent public auxiliary variables and independent
private coins are permitted. All message boundaries, routing and
termination information are charged. Then, for every $\epsilon>0$,
\begin{equation}\label{s4:sum-small-ball}
 \mathbb P\{\|z-\widehat z\|_2^2\le n\epsilon\}
 \le
 2^{(B+1)/K}
 \left\{\frac{A_K(1+\kappa_0)\epsilon}{\kappa_0}\right\}^{n/2},
\end{equation}
where $A_1=e$ and
$A_K=e\{K/(K-1)\}^{K-1}\le e^2$ for $K\ge2$.
The bound is valid without a bound on server memory or local
computation.
\end{lemma}

\begin{pf}[Proof of Lemma~\ref{s4:sharp-young-sum}]
Reveal all independent random bits and auxiliary variables for this proof, and fix
their realization $c$ and the public value $Y_0=y$. The resulting
protocol is deterministic. Every complete transcript $t$ defines
a rectangle
\[
 R_t(y,c)=\prod_{i=1}^K R_{it}(y,c)
\]
in the source inputs. Indeed, once $y,c,t$ are fixed, every sent
bit imposes a restriction only on its sender's private input;
all its preceding received messages are fixed by $t$.
The protocol terminates on every input, so its rectangles partition
the product input space. There are at most $2^{B+1}$ complete
transcripts; using the usual prefix-free framing improves this
to $2^B$. For each fixed transcript $t$, the server's decoded vector
$\widehat z_t(y,c)$ is determined by $(y,c,t)$.

Put $m(y)=vy/(1+\kappa_0)$ and let
\[
 Q_y=\bigotimes_{i=1}^K N_n(m(y),vI_n).
\]
Write $\phi_s$ for the $N_n(0,sI_n)$ density. The conditional density
of the source vectors is
\[
 p(u_1,\ldots,u_K\mid Y_0=y)
 =\frac{\prod_{i=1}^K\phi_v(u_i)\,
              \phi_1(y-\sum_i u_i)}{\phi_{1+\kappa_0}(y)}.
\]
Dividing by the density $\prod_i\phi_v(u_i-m(y))$ of $Q_y$
and completing the square gives
\begin{equation}\label{s4:posterior-product-domination}
 \frac{dP(U_1,\ldots,U_K\mid Y_0=y)}{dQ_y}(u)
 =(1+\kappa_0)^{n/2}
   \exp\!\left\{-\frac12
        \left\|\sum_{i=1}^K(u_i-m(y))\right\|_2^2\right\}
 \le (1+\kappa_0)^{n/2}.
\end{equation}
The comparison measure $Q_y$ is a product measure. The conditional
source distribution itself need not have independent coordinates.

Suppose $K\ge2$, put $q=K/(K-1)$, and write
\[
 \mu_{it}(u)=\phi_v(u-m(y))\,\mathbf1_{R_{it}}(u),\qquad
 p_{it}=\int\mu_{it},\qquad
 p_t=\prod_i p_{it}=Q_y(R_t).
\]
For
$C_a=\{a^{1/a}/(a')^{1/a'}\}^{1/2}$, where $a'$ is the conjugate
exponent and $C_1=C_\infty=1$, the sharp Young inequality gives
\[
 \|f*g\|_r\le
   (C_aC_b/C_r)^n\|f\|_a\|g\|_b,\qquad
   1+1/r=1/a+1/b.
\]
This is the sharp convolution inequality of
\citet[Theorem~3]{beckner1975inequalities}.
Apply it successively with intermediate exponents
$K/(K-\ell)$, $\ell=1,\ldots,K$.
The constants telescope, yielding
\[
 \|\mu_{1t}*\cdots*\mu_{Kt}\|_\infty
 \le C_q^{nK}\prod_i\|\mu_{it}\|_q.
\]
Since $0\le\mu_{it}\le(2\pi v)^{-n/2}$,
\[
 \|\mu_{it}\|_q
 \le (2\pi v)^{-n/(2K)}p_{it}^{\,1-1/K}.
\]
The identity $C_q^{2K}=q^{K-1}/K$ therefore gives
\begin{equation*}
 \|\mu_{1t}*\cdots*\mu_{Kt}\|_\infty
 \le
 \left\{\frac{q^{K-1}}{2\pi Kv}\right\}^{n/2}
 p_t^{\,1-1/K}
 =
 \left\{\frac{q^{K-1}}{2\pi\kappa_0}\right\}^{n/2}
 p_t^{\,1-1/K}.
\end{equation*}
In particular, no factor $K$ remains in the Gaussian scale.

For a fixed transcript $t$, successful reconstruction means that the source sum
belongs to a ball centered at $y-\widehat z_t(y,c)$ with radius
$\sqrt{n\epsilon}$. This ball has volume at most
$(2\pi e\epsilon)^{n/2}$: for
$a=1/(2\epsilon)$, bound its indicator by
$e^{an\epsilon}e^{-a\|u\|_2^2}$ and integrate.
Consequently,
\[
 Q_y(R_t\cap\{\text{success}\})
 \le \left\{\frac{e q^{K-1}\epsilon}{\kappa_0}\right\}^{n/2}
       p_t^{\,1-1/K}.
\]
As the rectangles partition the space, $\sum_t p_t=1$.
Hölder's inequality now gives
\[
 \sum_t p_t^{\,1-1/K}
 \le (\#\{t\})^{1/K}\le 2^{(B+1)/K}.
\]
Summation and \eqref{s4:posterior-product-domination} prove the
claim conditionally on every $y,c$, hence after integration.

For $K=1$, the conditional law of $U_1$ given $Y_0=y$ is Gaussian
with covariance $\kappa_0(1+\kappa_0)^{-1}I_n$.
For each fixed transcript $t$, its contribution to the conditional
success probability is at most
\[
 \begin{split}
 &\mathbb P\!\left\{U_1\in R_{1t}(y,c),\,
    \|U_1-(y-\widehat z_t(y,c))\|_2^2\le n\epsilon
    \,\middle|\,Y_0=y\right\}\\
 &\qquad\le
 \left\{\frac{e(1+\kappa_0)\epsilon}{\kappa_0}\right\}^{n/2},
 \end{split}
\]
by the maximum conditional density times the same ball volume.
Summing over at most $2^{B+1}$ transcripts gives
\eqref{s4:sum-small-ball} with $A_1=e$.
The estimate is at the server: revealing $U_1$ to that recipient
would invalidate this last argument and is not done.
\end{pf}

We now combine the finite-bit score construction and the
noise recovery bound to prove Theorem~5.

\begin{pf}[Proof of Theorem 5]
We first verify that Algorithm~\ref{alg:supp-finite-score}, denoted by
$\mathcal A_{\rm S}$, satisfies the score requirements at the fixed
failure level of the comparison class, establishing the upper bound.
Fix the failure level $\nu$ in Section 3.3 of the main paper.
All probability constants in the preceding construction are common
over the design distributions and partitions. Choose the fixed $C_\lambda$
large enough that the failure probabilities of the two inequalities in
\eqref{eq:supp_score_oracle_margin} have sum at most $\nu/4$
for every $p\ge2$. These probabilities are bounded by
$C\exp\{C'H-c C_\lambda^2H\}$; here $H\ge\log2$.
The same choice gives this probability bound when $p$ is bounded.
The probability that the eigenvalue and comparison-vector bounds
in Lemma~\ref{lem:supp_score_design} fail, that input clipping is
active, or that an update violates
\eqref{eq:s4-score-aggregate-upload} adds $o(1)$.
The leave-one-row-out bound in
\eqref{eq:supp_score_loo_optimizer} gives, with $\mathcal E_{\rm del}$
denoting the intersection of the events in
Lemma~\ref{lem:supp_score_design} for $A^{(-1)},\ldots,A^{(-n)}$,
\[
 \mathbb P\!\left\{
 \|\theta_j^\dagger\|_\infty>
       (L_r/2)\sqrt{\log n/n},\ \mathcal E_{\rm del}\right\}
 \le 2n\exp\{-c(L_r/2)^2\log n\}.
\]
Choose $L_r$ sufficiently large. Since
$\|\widehat\theta_j-\theta_j^\dagger\|_\infty
\le\|\widehat\theta_j-\theta_j^\dagger\|_2\le Cn^{-4}$,
the remaining half of $L_r\sqrt{\log n/n}$ bounds the numerical
error for sufficiently large $n$. On the event in
\eqref{eq:supp_score_oracle_margin},
\eqref{eq:supp_score_optimizer_variance} gives
$\|\theta_j^\dagger\|_2^2\le\Omega_{jj}-\lambda/(4C_\Sigma)$.
Consequently
$\|\widehat\theta_j\|_2^2\le\Omega_{jj}-\lambda/(4C_\Sigma)
+Cn^{-4}\le\Omega_{jj}$ eventually.
A fixed sufficiently large $L_c$ gives the
required calibration bound. Thus the actual server output obeys
all three score requirements in Section 3.3 of the main paper with
probability at least $1-\nu$, eventually along every allowed
sequence, uniformly over partitions and the entire common design
class. In particular it belongs to $\mathcal C_{\rm S}$. Its
communication bound for every input and every realization of the
private randomness implies
$B_{\rm S}(\mathcal A_{\rm S};n,p,D,\mathcal M,j)
\le CDn\log n$ at each given partition.

The public dimension and tuning-parameter checks in
Algorithm~\ref{alg:supp-finite-score} are eventually inactive along
every sequence in the theorem. Whenever its updates are executed,
the dimension check bounds each quantization-step header by $Cn$ bits.
Thus the same total communication bound holds at every dimension.

We now apply \eqref{s4:sum-small-ball} to Gaussian score construction.
We compare the expected communication under the same design distribution
throughout the reduction, including all messages required for truncation.

Fix an admissible dimension sequence, a given known nonempty feature
partition $\mathcal M=\mathcal M_n$, a public target $j=j_n$, and a
protocol $\mathcal A\in\mathcal C_{\rm S}$.
Throughout this proof the expected communication budget
\[
 B_{\rm S}(\mathcal A;n,p,D,\mathcal M,j)
 =\sup_{P}\mathbb E_{P,\mathcal A}
       \ell_{\mathcal A}((X,\mathcal M,j),u)
\]
takes the supremum only over the allowed design distributions $P$ at this
given partition and target. The random variable $\ell_{\mathcal A}$
counts all transmitted bits, including preprocessing, headers, routing,
control, every recipient's copy of a broadcast, shared-randomness
generation, and assembly of the score at the designated server.
The expectation averages both the data and all protocol coins.
The original protocol terminates on every input and every random
tape, but no finite worst-case communication bound is assumed.

Let $K=D-1$. Choose one feature from each \textcolor{black}{machine} other than the
\textcolor{black}{machine} containing $j$. Write their columns as $Z_1,\ldots,Z_K$.
For a fixed sufficiently small $r\in(0,1)$, let
\begin{equation}\label{s4:star-design}
 a=\frac r{\sqrt K}\sum_{i=1}^K Z_i+\sigma_0 z,\qquad
 \sigma_0^2=1-r^2,
\end{equation}
where $Z_1,\ldots,Z_K,z$ are independent $N_n(0,I_n)$, and let
the target column be $a$. All remaining columns are independent
standard Gaussian columns. The covariance matrix of each row of
$(a,Z_1,\ldots,Z_K)$ is
\[
 \begin{pmatrix}
  1&r\mathbf 1_K^\top/\sqrt K\\
  r\mathbf 1_K/\sqrt K&I_K
 \end{pmatrix},
\]
whose eigenvalues are $1-r$, $1+r$, and $1$ with multiplicity $K-1$.
Its inverse satisfies
\begin{equation*}
 \Omega_{jj}=\sigma_0^{-2},\qquad
 (\Omega e_j)_{Z_i}=-\frac{r}{\sigma_0^2\sqrt K}.
\end{equation*}
Fixed rescaling, if needed to satisfy the common covariance eigenvalue bounds,
changes only the constants in the argument.
The design is uniformly directionally sub-Gaussian and has
uniformly bounded positive covariance spectrum, so this sequence of
Gaussian design distributions belongs to the common design class.
Protocol admissibility implies that the score failure probability along
this sequence is at most $2\nu$
eventually. The starting index may depend on the protocol
and on the given admissible sequences.

Write $b_n$ for the original protocol's expected communication under
\eqref{s4:star-design}, with the given partition and target. Then
\[
 b_n\le
 B_{\rm S}(\mathcal A;n,p,D,\mathcal M,j).
\]
If $b_n=\infty$, the desired lower bound at that size is immediate;
otherwise the following finite-dimensional argument applies.
Merge the target \textcolor{black}{machine} with the server, and reveal the target
column $a$ and all remaining independent design columns to all participants for free.
Each of the $K$ other \textcolor{black}{machines} still holds its private $Z_i$. Put
\[
 U_i=\frac{rZ_i}{\sigma_0\sqrt K},\qquad
 Y_0=\frac a{\sigma_0}=\sum_i U_i+z,\qquad
 \kappa_0=\frac{r^2}{\sigma_0^2}.
\]
This is exactly the experiment of
Lemma~\ref{s4:sharp-young-sum}. The original protocol can be
simulated in this stronger experiment, with the same output law
and with communication no greater than its original number of
transmitted bits on each run, because messages internal to the merged
party may be omitted. In particular its mean simulated length is at
most $b_n$. The score is still reconstructed at a designated server
with no private source vector $U_i$.

To apply \eqref{s4:sum-small-ball}, we construct a protocol with
a deterministic communication bound. Set the public integer cutoff
\[
 R_n=\lceil8(b_n+1)\rceil.
\]
Simulate only the first $R_n$ bits counted in the original protocol's cost.
If the simulated protocol has not completed by that prefix, abort
and return the zero score at the server; otherwise return its
original score. The counter and the decision to continue depend only
on the already simulated bits and the original framing; they do not
use the future transcript length. The cost includes the existing
message boundaries, routing, and completion information. If the
simulation requires sequential bit transmission, constant-size
control messages authorize each next transmitted bit, increasing
the cost by at most a universal factor. The server is an endpoint
of every link and maintains the counter. Upon truncation it sends
a stop message to every source, including all of these messages in
the bit count. The auxiliary protocol therefore terminates on every
input and every random tape, with a worst-case communication bound
\begin{equation}\label{s4:score-paid-cutoff}
 B'_n\le C_{\rm frame}R_n+C_{\rm stop}D
       \le C(b_n+1)+CD.
\end{equation}
This deterministic bound applies to the auxiliary truncated protocol.
The original protocol is still required to have only bounded expected
communication under the chosen distribution.
The cutoff is a deterministic constant for this lower-bound
experiment; it need not be computable from the minimax budget or
be an input supplied to the original protocol. No extra random
coins are used. The lemma permits arbitrary server memory and
local computation, so the auxiliary counter introduces no
additional hypothesis on the original protocol. Markov's inequality
gives
\begin{equation*}
 \mathbb P\{\text{cutoff}\}
 \le\mathbb P\{\ell_{\mathcal A}>R_n\}
 \le b_n/R_n\le1/8.
\end{equation*}

Write $\lambda_n=\sqrt{\log p/n}$. On the original score success
event, calibration of the target and all $K$ source columns gives
\[
 \frac{z^\top\widetilde\theta_j}{\sqrt n}
 =\frac1{\sigma_0}
   \left\{\frac{a^\top\widetilde\theta_j}{\sqrt n}
    -\frac r{\sqrt K}
       \sum_i\frac{Z_i^\top\widetilde\theta_j}{\sqrt n}\right\}
 \ge\frac{1-L_c(1+r\sqrt K)\lambda_n}{\sigma_0}.
\]
On runs without a cutoff, set
$\widehat z=\sigma_0\sqrt n\,\widetilde\theta_j$, using the original
score returned by the simulation; on aborted runs set
$\widehat z=0$. Using only the one-sided variance upper bound,
on the score success event without a cutoff,
\begin{align}
 \frac{\|z-\widehat z\|_2^2}{n}
 &=
 \frac{\|z\|_2^2}{n}
 +\sigma_0^2\|\widetilde\theta_j\|_2^2
 -2\sigma_0\frac{z^\top\widetilde\theta_j}{\sqrt n}
 \notag\\
 &\le
 \left(\frac{\|z\|_2^2}{n}-1\right)
 +\sigma_0^2L_vn^{-1/2}
 +2L_c(1+r\sqrt K)\lambda_n .
 \label{s4:star-reconstruction}
\end{align}
This retains the calibration loss and does not impose a Euclidean
oracle-approximation requirement on the original protocol.

Put $x_0=\log8$. The Gaussian exponential-moment bound gives
\[
 \mathbb P\left\{\frac{\|z\|_2^2}{n}>
       1+2\sqrt{x_0/n}+2x_0/n\right\}\le1/8.
\]
Indeed, $\log\mathbb E e^{t(\|z\|_2^2-n)}
\le nt^2/(1-2t)$ for $0<t<1/2$, followed by Chernoff's
inequality, gives this bound. Intersecting the Gaussian-norm event,
the original score success event, and the event of no cutoff yields
probability at least
\begin{equation}\label{s4:score-cutoff-success}
 q_0=1-2\nu-1/8-1/8=3/4-2\nu>1/2.
\end{equation}
No independence between these events is used. On their intersection,
\eqref{s4:star-reconstruction} gives distortion at most
\begin{align*}
 \epsilon_n
 &=\sigma_0^2L_vn^{-1/2}
   +2L_c(1+r\sqrt K)\sqrt{\frac{\log p}{n}}
   +2\sqrt{x_0/n}+2x_0/n\\
 &\le C\left\{n^{-1/2}
                  +\sqrt{\frac{D\log p}{n}}\right\}
 \le Cn^{-\eta/2}.
\end{align*}
The last inequality uses the same fixed $\eta\in(0,1)$ and range of
$D$ as the theorem. We do not assert that the truncated protocol
belongs to the original score precision class with failure level
$\nu$; the constant reconstruction probability
\eqref{s4:score-cutoff-success} is sufficient for the following
application of the small-ball inequality.

Apply \eqref{s4:sum-small-ball} to the auxiliary protocol, whose
worst-case communication is at most $B'_n$, and take base-two logarithms:
\begin{equation*}
 B'_n
 \ge \frac{nK}{2}
       \log_2\!\left\{\frac{\kappa_0}
               {A_K(1+\kappa_0)\epsilon_n}\right\}
       +K\log_2 q_0-1
 \ge \frac{\eta}{4}nK\log_2 n-CnK-K-1.
\end{equation*}
Here $A_K\le e^2$ uniformly, including $A_1=e$ when $D=2$.
Since $K=D-1\ge D/2$, eventually
$B'_n\ge c_\eta Dn\log n$. Together with
\eqref{s4:score-paid-cutoff}, this yields
\[
 b_n\ge c_\eta Dn\log n-CD-C
       \ge c'_\eta Dn\log n
\]
eventually, with constants common over admissible protocols and the
given nonempty partitions. The same conclusion is automatic at
sizes for which $b_n=\infty$. The framing and termination costs are
absorbed because $n\log n\to\infty$. Only calibration and the
one-sided variance requirement have been used; the additional row
bound therefore does not weaken the result. The additional public
information makes the reconstruction task easier, and no server
memory or computation restriction was
used in the lower bound.

For each admissible protocol and each given admissible
dimension, target, and known nonempty partition sequence, the design
distributions in \eqref{s4:star-design} form one allowed sequence in $\mathcal P_{\rm S}$.
Their expected costs are bounded above by the supremum over design
distributions at that same partition.
Consequently,
\[
 \liminf_{n\to\infty}
 \frac{B_{\rm S}
       (\mathcal A;n,p,D,\mathcal M_n,j)}
      {Dn\log n}
 \ge c'_\eta.
\]
The constant is common over protocols and the given sequences,
although their starting indices may differ. The auxiliary truncated
protocols establish the lower bound at each fixed dimension; they
need not satisfy the asymptotic risk requirement imposed
on the original protocol. Taking the infimum over the original admissible
protocols
\emph{after} the limit therefore preserves the bound. The finite-bit
construction in Section~\ref{s4:score-upper} transmits at most
$CDn\log n$ bits for every input and every realization of its randomness,
hence has the same expected upper bound.
For every such given partition sequence, this proves
\[
 \begin{split}
 c'_\eta
 &\le
 \inf_{\mathcal A\in\mathcal C_{\rm S}}
 \liminf_{n\to\infty}
 \frac{B_{\rm S}
       (\mathcal A;n,p,D,\mathcal M_n,j)}{Dn\log n}\\
 &\le
 \inf_{\mathcal A\in\mathcal C_{\rm S}}
 \limsup_{n\to\infty}
 \frac{B_{\rm S}
       (\mathcal A;n,p,D,\mathcal M_n,j)}{Dn\log n}
 \le C,
 \end{split}
\]
which gives both inequalities and the order of the limits in
Theorem~5 of the main paper.
\end{pf}

\par\endgroup

\section{Construction of pseudobulk $\log(\mathrm{CPM})$ responses}
\label{sec:supp_sct_logcpm}

For the CD4 T-cell eQTL analysis, we construct donor level expression responses from the SCTransform (SCT) count matrix using a pseudobulk normalization procedure. Here SCT counts refer to the corrected expression counts produced by SCTransform and stored in the SCT assay. Each cell type is processed separately. Let $C^{\mathrm{SCT}}\in\mathbb R^{G\times N_c}$ denote the gene by cell SCT count matrix for a fixed cell type, where $G$ is the number of genes and $N_c$ is the number of cells. For donor $i$, let $\mathcal C_i$ denote the set of cells from that donor. We first sum the SCT counts across cells within each donor to form the pseudobulk count matrix
\[
C_{gi}^{\mathrm{PB}}
=
\sum_{\ell\in\mathcal C_i} C^{\mathrm{SCT}}_{g\ell},
\qquad
g=1,\ldots,G .
\]
This aggregation restores a bulk count scale at the donor level. Before normalization, we exclude donors with fewer than 10 cells in the given cell type and remove genes expressed in only a small fraction of donors.

For each retained donor $i$, define the pseudobulk library size
\[
L_i=\sum_{g=1}^G C_{gi}^{\mathrm{PB}} .
\]
The counts per million (CPM) normalized expression value is
\[
\mathrm{CPM}_{gi}
=
\frac{C_{gi}^{\mathrm{PB}}}{L_i}\times 10^6 ,
\]
and the regression response is the log transformed value
\[
Y_{gi}
=
\log_2\{\mathrm{CPM}_{gi}+1\}.
\]
For each gene $g$, the response vector in the eQTL regression is therefore
\[
Y_g=(Y_{g1},\ldots,Y_{gn})^\top,
\]
where $n$ is the number of retained donors. When standardization is applied, the $\log(\mathrm{CPM})$ values are centered and scaled across donors for each gene before fitting the regression model.

\clearpage
\bibliographystyle{plainnat}
\begingroup
\normalem
\bibliography{ref}
\endgroup

\end{document}